\documentclass[aps,pra,reprint,amsmath,amssymb,superscriptaddress,onecolumn,longbibliography,nofootinbib,notitlepage]{revtex4-2}
\usepackage{mathtools}
\usepackage{siunitx}
\usepackage[hidelinks]{hyperref}
\usepackage{svg}
\usepackage{float}
\usepackage[braket, qm]{qcircuit}
\usepackage{bbm}
\usepackage{bm}
\usepackage{lipsum}
\usepackage{tocloft}
\usepackage{titletoc}
\usepackage{multirow}
\usepackage{adjustbox}
\usepackage{xspace}
\usepackage[normalem]{ulem}
\usepackage{enumitem}
\usepackage{amsthm}

\newtheorem{theorem}{Theorem}

\newtheorem{definition}{Definition}

\newcommand{\nocontentsline}[3]{}
\let\origcontentsline\addcontentsline
\newcommand\stoptoc{\let\addcontentsline\nocontentsline}
\newcommand\resumetoc{\let\addcontentsline\origcontentsline}

\newcommand{\nth}{n_{\mathrm{th}}}
\newcommand{\avg}[1]{\langle #1 \rangle}
\newcommand{\Utms}{\mathcal{U}_{\rm TMS}}

\usepackage{xcolor}

\begin{document}
\title{Quantum displacement sensing with a superconducting microwave cavity \\ containing more than 1000 thermal photons}

\author{Sridhar~Prabhu}
\thanks{Equal contribution.}
\affiliation{School of Applied and Engineering Physics, Cornell University, Ithaca, NY 14853, USA}
\affiliation{Department of Physics, Cornell University, Ithaca, NY 14853, USA}

\author{Saeed~A.~Khan}
\thanks{Equal contribution.}
\affiliation{School of Applied and Engineering Physics, Cornell University, Ithaca, NY 14853, USA}

\author{Mandar~M.~Sohoni}
\affiliation{School of Applied and Engineering Physics, Cornell University, Ithaca, NY 14853, USA}

\author{Ishaan~Kannan}
\affiliation{Harvard Quantum Initiative, Harvard University, Cambridge, MA 02138, USA}
\affiliation{Department of Physics, Harvard University, Cambridge, MA 02138, USA}

\author{Xingrui~Song}
\affiliation{School of Applied and Engineering Physics, Cornell University, Ithaca, NY 14853, USA}

\author{Mathieu~Ouellet}
\affiliation{School of Applied and Engineering Physics, Cornell University, Ithaca, NY 14853, USA}

\author{Ryotatsu~Yanagimoto}
\affiliation{School of Applied and Engineering Physics, Cornell University, Ithaca, NY 14853, USA}
\affiliation{Physics \& Informatics Laboratories, NTT Research, Inc., Sunnyvale, CA 94085, USA}

\author{Saswata~Roy}
\affiliation{School of Applied and Engineering Physics, Cornell University, Ithaca, NY 14853, USA}
\affiliation{Department of Physics, Cornell University, Ithaca, NY 14853, USA}

\author{Alen~Senanian}
\thanks{Present address: Diraq, Chicago, IL 60617, USA}
\affiliation{School of Applied and Engineering Physics, Cornell University, Ithaca, NY 14853, USA}
\affiliation{Department of Physics, Cornell University, Ithaca, NY 14853, USA}

\author{Jordan~Cotler}
\affiliation{Harvard Quantum Initiative, Harvard University, Cambridge, MA 02138, USA}
\affiliation{Department of Physics, Harvard University, Cambridge, MA 02138, USA}

\author{Valla~Fatemi}
\affiliation{School of Applied and Engineering Physics, Cornell University, Ithaca, NY 14853, USA}

\author{Peter~L.~McMahon}
\thanks{Contact: svp36@cornell.edu, sk3239@cornell.edu, pmcmahon@cornell.edu}
\affiliation{School of Applied and Engineering Physics, Cornell University, Ithaca, NY 14853, USA}
\affiliation{Kavli Institute at Cornell for Nanoscale Science, Cornell University, Ithaca, NY 14853, USA}

\begin{abstract}

At thermal equilibrium, a bosonic mode coupled to a bath is in a mixed thermal state whose average photon number $\nth$ is determined by the bath temperature. Even at cryogenic temperatures, $\nth$ can be large for low-frequency modes, posing a fundamental challenge for many quantum sensing protocols that assume the sensor is initialized in a pure state and is not coupled to a thermal bath during sensing. In this work, we consider a family of quantum sensing protocols that address this challenge by using a single ancilla qubit initialized in its ground state. We report experimental demonstrations of these protocols, in which we sensed coherent displacements of a thermal bosonic mode in a superconducting microwave cavity coupled to a bath, with a transmon serving as the ancilla qubit. Our protocols are robust to the initial thermal state of the bosonic sensing mode and remained effective in experiment for $\nth$ up to approximately $1400$, corresponding to a noise temperature larger than $300$~K, while the bosonic mode was continuously coupled to a bath. We demonstrated three distinct displacement-sensing tasks; for each, our protocol achieves a substantial advantage over a conventional baseline protocol. First, for single-quadrature estimation, we achieved a sensitivity equivalent to that of ideal homodyne measurement that has access to $130$ times more sensing rounds. Second, for intensity estimation, we achieved a sensitivity equivalent to that of ideal heterodyne measurement that has access to $200$ times more sensing rounds. Finally, for single-shot intensity threshold detection, we achieved an accuracy equivalent to that of ideal heterodyne measurement but at a signal strength $5$ times weaker. Our work provides a path for quantum displacement sensing to be performed in settings where isolating the sensor from thermal baths is impractical or even infeasible.

\end{abstract}

\maketitle

\section{Introduction}
\label{sec:intro}

Even at cryogenic temperatures, thermal occupation of bosonic modes can remain large, particularly for low-frequency modes \cite{nielsen_quantum_2010}, making it challenging to realize quantum phenomena~\cite{clerk2010introduction, lecocq2015resolving, teufel2011sideband, fink2010quantum, zuo2024cavity}. Although substantial effort has been devoted to cooling bosonic modes~\cite{aspelmeyer2014cavity, marquardt2008quantum, liu2013review}, reaching the vacuum state remains challenging across several experimental platforms~\cite{corbitt2007all, arcizet2006radiation, thompson2008strong, groblacher2009demonstration, ernzer2023optical, mercier2021quantum, gigan2006self}. This poses a fundamental challenge for quantum sensing, as many protocols rely on a sensor that is initialized in a pure state, such as the ground state of a qubit or the vacuum state of a bosonic mode. This challenge can be compounded by a sensor’s continued coupling to a thermal bath, which induces decoherence throughout the sensing protocol~\cite{degen2017quantum, giovannetti2004quantum, giovannetti2006quantum, duivenvoorden2017single}. Consequently, thermal occupation and decoherence induced by the environment limit the achievable quantum enhancement while increasing the experimental overhead required for cooling and state preparation. For example, in a homodyne displacement measurement using a bosonic mode with an average thermal occupation of $\nth = 100$, achieving the same sensitivity as a mode initially in the vacuum state requires approximately 23 dB of squeezing (see Appendix \ref{app:baseline:homodyne_heterodyne}), which is a challenging experimental regime to reach~\cite{clerk2010introduction}.

\begin{figure}[t]
    \centering
    \includegraphics[width=\textwidth]{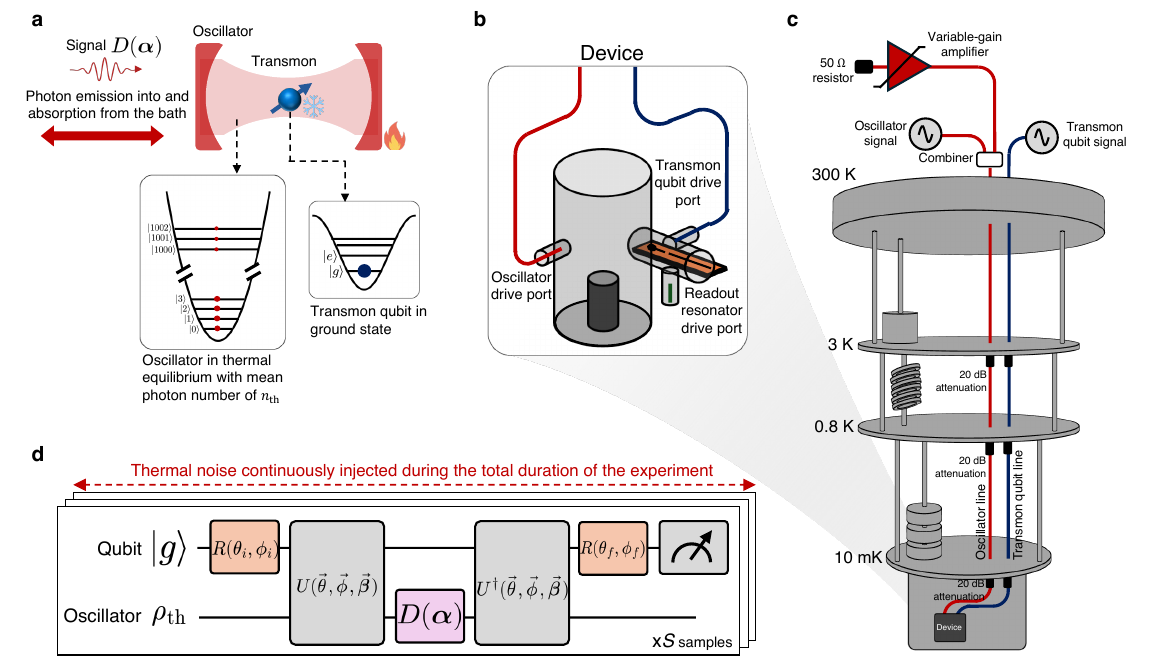}
    \caption{\textbf{Overview of the experimental setup and protocols for sensing displacements of an oscillator containing a large number of thermal photons.} \textbf{a.} Schematic illustration of the oscillator and qubit setup along with initial state energy levels of the oscillator mode and the ancilla transmon qubit. At the highest noise temperatures considered, Fock levels of the oscillator mode beyond $1000$ have significant occupation. On the other hand, the transmon qubit remains in the ground state. \textbf{b.} Device diagram. The transmission lines carrying the signals to the qubit and oscillator (along with the thermal noise to the oscillator) are coupled capacitively. For clarity, we do not show the connections to the readout resonator (see Appendix~\ref{app:experiment_setup} for full details). \textbf{c.} Wiring diagram. The room-temperature variable-gain amplifier allows us to tune the temperature of the environment the oscillator mode is coupled to. In thermal equilibrium, the oscillator mode is in a thermal state $\rho_{\rm th}$, containing on average $\nth$ photons. By changing the gain of the amplifier, we can vary $\nth$ over several orders of magnitude. This noise source is always present during the experiment, corresponding to the oscillator being continuously coupled to the thermal environment. \textbf{d.} Circuit diagram of the general displacement sensing protocols we realize experimentally. By entangling the oscillator with a weakly interacting transmon qubit initialized in its ground state, we construct protocols that are robust to the oscillator's initial thermal state while remaining sensitive to the sensed displacement.}
    \label{fig:main1}
\end{figure}

In this work, we experimentally demonstrate a family of displacement sensing protocols that are robust to thermal occupation of a bosonic sensor mode. The sensed displacement is represented by $D(\alpha) = \exp(\alpha \hat{a}^\dagger - \alpha^* \hat{a})$, where $\hat{a}$ is the annihilation operator of the mode and $\alpha = \alpha_x + i\alpha_p$ is the displacement. Our protocols are inspired by the deterministic quantum computing with one clean qubit (DQC1) framework, which shows how a single qubit initialized in a pure state can, with controlled operations, be used to estimate the trace of an arbitrary unitary acting on a quantum system in a completely mixed state~\cite{knill1998power, cable2016power}. We consider a hybrid qubit-cavity platform where a transmon qubit initialized in a pure state (here, its ground state) interacts with a thermal bosonic mode of a superconducting cavity (see Fig.~\ref{fig:main1}a). The bosonic mode is thermalized via coupling to a bath, and contains on average $\nth$ thermal photons in equilibrium. By applying encoding and decoding control unitaries before and after the sensed displacement, information about the displacement is mapped onto the state of the qubit. At the end of the protocol, the qubit is measured in the computational basis. Our control unitaries are composed of single-qubit rotations and echoed conditional displacement gates, which together generate highly non-Gaussian entangled states when acting on the vacuum~\cite{eickbusch2022fast}. The interferometric design of our protocols and pulse-level optimization of the control unitaries make the qubit measurement statistics robust to the initial thermal state of the oscillator. Under ideal conditions of no decoherence during the sensing protocol, the measurement outcome retains sensitivity for arbitrarily large $\nth$. 

To controllably engineer thermal noise, we continuously inject broadband noise into the transmission line coupled to the oscillator, effectively emulating a bosonic mode coupled to a thermal environment~\cite{yan2018distinguishing, yang2025hot, schuster2007resolving, fink2009thermal, fink2010quantum, sears2012photon, yan2016flux}. The noise temperature of this environment is set by the injected noise power. We demonstrate the robustness of our protocol by tuning up to $\nth = 1400 \pm 100$, corresponding to a noise temperature exceeding $300$~K at the resonance frequency of the cavity of approximately $6$~GHz.

The structure of this paper is as follows. We begin with an overview of the experimental setup and theoretical model of the system. We then present three representative displacement sensing tasks that highlight different operational functionalities of the protocol. For each task, we compare the experimental performance of our protocol with the simulated performance of a conventional sensing strategy under ideal conditions. The first task is estimating a single quadrature of the displacement (without loss of generality, we consider the momentum quadrature $\alpha_p$) using cat-qubit states. Our experiment achieves a larger sensitivity than that achievable with an idealized homodyne detection protocol with access to $130 \times$ more sensing rounds at $\nth \approx 300$, and $10\times$ more sensing rounds at $\nth \approx 1000$. The second task addresses estimating the intensity $|\alpha|^2$ of a displacement along an unknown axis, where our experiment achieves a larger sensitivity than that achievable with an idealized photon-number-resolving detection protocol with access to $ 200 \times$ more sensing rounds at $\nth \approx 70$. Finally, we consider a single-shot sensing task with the goal of predicting whether the displacement sensed was weak ($|\alpha| < \epsilon$) or not. Our experiment achieves the same classification accuracy as that achievable with an ideal heterodyne detection protocol, but for a dataset of displacements $5 \times$ smaller in amplitude at $\nth \approx 70$. Together, our results provide a noise-robust approach to quantum sensing in regimes where cooling bosonic modes (e.g., via sideband cooling or measurement-based feedback~\cite{aspelmeyer2014cavity}) to the vacuum state is challenging. Furthermore, by operating at effective noise temperatures beyond $300$~K, our experiment demonstrates the ability of superconducting-circuit quantum systems to effectively sense despite being continuously coupled to a hot thermal bath.

To place our results in context, in Appendix~\ref{app:baseline} we consider the displacement sensitivities of several conventional displacement sensing protocols, which decrease with increasing $\nth$ even under ideal conditions. Relatedly, in Appendix~\ref{app:bounds}, we show how Gaussian protocols that squeeze the initial state of the bosonic mode have a sensitivity that at best scales as $1/\nth$, independent of the measurement implemented. For these protocols, the amount of squeezing has to increase with $\nth$ to maintain sensitivity. However, we note that our approach of using an ancilla qubit is not the only approach to building protocols robust to the initial thermal state of the sensor. In Appendix~\ref{app:baseline:su11}, we discuss the theory of SU(1,1) interferometry (with a pure bosonic ancilla mode)~\cite{yurke19862, flurin_generating_2012, caves_reframing_2020}. Similar to our protocol, ideal SU(1,1) interferometry retains a finite displacement sensitivity that is independent of the initial $\nth$. In this case, the sensitivity is limited by quantum resources such as the probe state photon number $n$ (excluding the initial thermal population) prior to sensing. For all the tasks considered, our protocol achieves a higher sensitivity than SU(1,1) interferometry at the same $n$. Finally, Ref.~\cite{grochowski2026cool} also introduced other theoretical protocols that prepare non-Gaussian single-mode probe states and also allow sensing in the presence of large initial $\nth$. Together, these theoretical protocols and our experimental demonstration highlight the ability to perform robust operations in thermal environments with large $\nth$. Such protocols can enable novel quantum metrology applications, especially those involving low-frequency modes where the thermal occupation remains large even at cryogenic temperatures.

\section{Experimental displacement sensing protocol}
\label{sec:protocol}

Fig.~\ref{fig:main1} illustrates the experimental setup and the general form of the quantum sensing protocol. The device (Fig.~\ref{fig:main1}b) consists of a high-purity superconducting aluminum cavity supporting a microwave oscillator mode that is dispersively coupled to a transmon qubit. The transmon is in turn coupled to an on-chip readout resonator for projective measurement (see Appendix~\ref{app:experiment_setup} for additional experimental details). Our objective is to engineer a controllable thermal environment for the oscillator. To achieve this, we continuously inject broadband microwave noise through the transmission line coupled to the oscillator. The noise is generated by amplifying the Johnson noise of a $50~\Omega$ termination (Fig.~\ref{fig:main1}c). By varying the gain of the amplification chain, we tune the effective temperature of the engineered environment, thereby controlling the equilibrium thermal occupation $\nth$ of the oscillator state. Because the injected noise bandwidth is much larger than the linewidth of the oscillator, the system experiences an effectively Markovian thermal reservoir. Under these conditions, the dynamics of the system are well described by the Lindblad master equation:
\begin{equation}
    \dot{\rho} = -\frac{i}{\hbar}[H, \rho] + \kappa(\nth + 1)\mathcal{D}[\hat{a}]\rho + \kappa \nth \mathcal{D}[\hat{a}^\dagger]\rho,
\end{equation}
where $\rho$ is the density matrix of the system, $H$ represents the Hamiltonian, and $\mathcal{D}[\hat{L}]\rho = \hat{L} \rho \hat{L}^\dagger - \frac{1}{2}\{\hat{L}^\dagger \hat{L}, \rho\}$ is the standard Lindblad dissipator~\cite{carmichael2013statistical}. We model the oscillator's interaction with its dissipative environment as coupling to a thermal bath with occupation $\nth$ at a rate $\kappa$, which also sets the oscillator linewidth. In Appendix~\ref{app:theory}, we show that in the high-temperature regime, $\nth \gg 1$, where photon absorption and emission occur at nearly equal rates, the dissipative dynamics are equivalently described by a random displacement channel acting on the oscillator. Consequently, any displacement signal must be extracted while the oscillator undergoes continuous stochastic fluctuations. In the absence of coherent interactions, the oscillator state relaxes to the thermal state $\rho_{\rm th}$, with mean occupation $\nth$. We now introduce the interaction Hamiltonian that forms the basis of our sensing protocol:
\begin{equation}
    H/\hbar = -\frac{\chi}{2} \hat{a}^\dagger \hat{a} \hat{\sigma}_z + \varepsilon(t)\hat{a}^{\dagger} + \Omega(t)\hat{\sigma}_+ + h.c.,
\end{equation}
where $\hat{\sigma}_z$ is the Pauli-Z operator acting on the transmon qubit, $\chi$ is the bare dispersive coupling strength, and $\varepsilon(t)$ and $\Omega(t)$ are time-dependent microwave drives applied to the hot cavity mode and cold qubit mode respectively. We intentionally operate in the weak-dispersive regime to preserve the coherence of the transmon despite the large thermal occupation of the cavity (see Appendix~\ref{app:system_hamiltonian_and_parameters}). At sufficiently large photon numbers or for stronger dispersive couplings, the transmon can be driven out of its computational subspace (``ionization")~\cite{krantz2019quantum}, while the dispersive interaction also causes the qubit transition frequency to fluctuate with the instantaneous cavity photon number~\cite{clerk2007using}. Because the cavity coherence time is long compared to the duration of the sensing protocol, these fluctuations are effectively quasi-static on the timescale of a single experiment. We suppress the resulting dephasing by incorporating a Hahn echo ($\pi$-pulse) within each entangling operation (see Appendix~\ref{app:theory} for more details). This enables the transmon to remain a coherent ancilla while interacting with a thermal bosonic mode for $\nth > 10^3$.

We calibrate the equilibrium thermal occupation $\nth$ using the ancilla qubit. To establish an accurate mapping between the injected room-temperature noise power and the resulting thermal occupation of the oscillator, we perform Ramsey, Ramsey-echo, and qubit-rotation fidelity measurements. The experimental data are compared with numerical simulations performed using QuTiP~\cite{qutip5}, allowing us to extract the value of $\nth$ that best reproduces the observed dynamics. As an independent validation, we also measure the characteristic function of the cavity state, which directly determines $\nth$ without relying on numerical simulations while simultaneously confirming that the cavity has reached the expected thermal steady state. The agreement between these independent methods establishes a consistent calibration between the injected noise power and the equilibrium thermal occupation of the bosonic mode. Details of the calibration procedure are provided in Appendix~\ref{app:characterization}.

In the weak-dispersive limit, we implement echoed conditional displacement operations, $\mathrm{ECD}(\beta) = D(\beta/2)\ket{g}\!\bra{e} + D(-\beta/2)\ket{e}\!\bra{g}$ in the joint qubit-oscillator Hilbert space, which serve as the primitive entangling operations between the qubit and the oscillator in our experiment. Interleaved with arbitrary single-qubit rotations, $R(\theta, \phi) = \exp [i(\theta/2)( \hat{\sigma}_x \cos \phi + \hat{\sigma}_y \sin \phi)]$, these operations realize universal control over the joint qubit-oscillator Hilbert space~\cite{eickbusch2022fast}. The protocol, illustrated in Fig.~\ref{fig:main1}d, begins with the qubit in its ground state $\ket{g}$ and the oscillator in the thermal state $\rho_{\rm th}$. After a single-qubit rotation $R(\theta_i, \phi_i)$, a programmable unitary $U(\vec{\theta}, \vec{\phi}, \vec{\beta})$ composed of alternating echoed conditional operations and single-qubit rotation gates of depth $N$ is applied to the state. The oscillator then senses the displacement $D(\alpha)$, after which we apply $U(\vec{\theta}, \vec{\phi}, \vec{\beta})^\dagger$. Following a final single-qubit rotation $R(\theta_f, \phi_f)$, the qubit is measured in the computational basis. The interferometric structure of the protocol makes the qubit measurement sensitive to the applied displacement while retaining a finite sensitivity which is independent of the initial thermal state of the oscillator. For specific choices of protocol parameters, the performance can even be entirely independent of the initial thermal state (see Appendix~\ref{app:theory}). Different choices of the parameters $(\vec{\theta}, \vec{\phi}, \vec{\beta})$ estimate different functions of the displacement, allowing the same experimental framework to be adapted to a broad range of sensing tasks~\cite{prabhu2026quantum, sinanan-singh_single-shot_2024, khan2025quantum, khan2025quantum_novel}. In the following sections, we present three such parameterizations.

\section{Single-quadrature displacement estimation}
\label{sec:single-qaudrature}

\begin{figure}[h!]
    \centering
    \includegraphics[width=\textwidth]{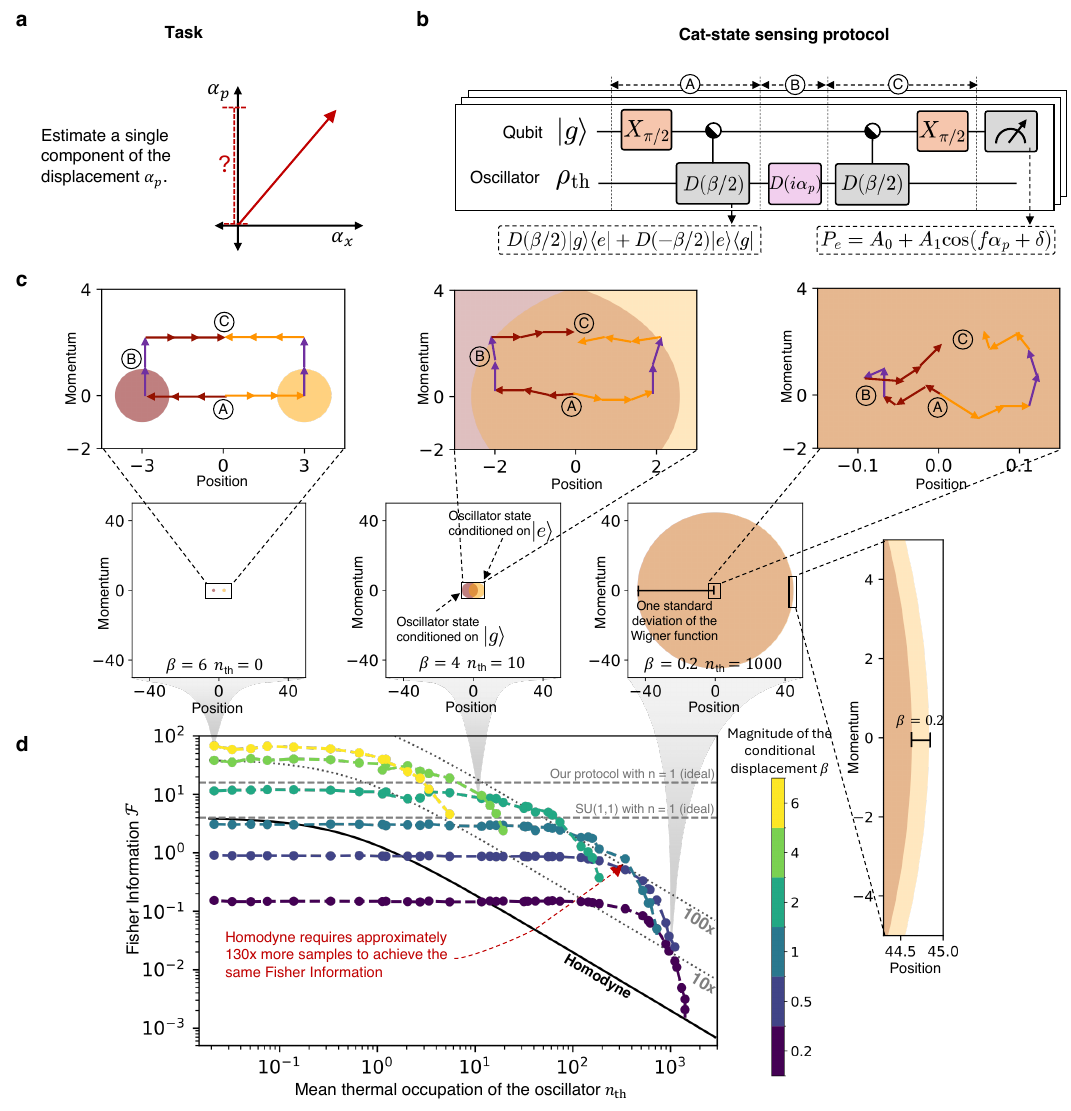}
    \caption{\textbf{Sensing displacements along a specific quadrature axis.} \textbf{a.} The task is to estimate the component of a weak displacement along a particular quadrature. \textbf{b.} The experimental cat-state sensing protocol entangles the oscillator with the qubit through an echoed conditional displacement and is naturally robust to the oscillator's initial state. \textbf{c.} Schematic Wigner functions of the oscillator, conditioned on the ground and excited states of the qubit, at various stages of the protocol and experimental parameters. Both trajectories start out at the same phase space location. In the absence of decoherence, the trajectories of the two qubit-conditioned states at the end of the protocol coincide exactly, perfectly enclosing an area in phase space. Decoherence prevents the trajectories from perfectly overlapping at the end of the protocol, reducing the sensitivity. \textbf{d.} Experimental Fisher information as a function of the mean thermal occupation $\nth$ of the oscillator for different cat sizes $\beta$. The smallest cat states considered remain sensitive to displacements for $\nth$ beyond $10^3$. As a baseline, we include the Fisher information for ideal homodyne measurement. We also plot the Fisher information at multiple samples $S$, for $S=10$ and $S=100$. Additionally, we plot the Fisher information for the idealized version of our protocol and SU(1,1) interferometry, at $n = 1$, which achieve a sensitivity independent of $\nth$.}
    \label{fig:main2}
\end{figure}

A canonical displacement sensing task is estimating a displacement along a known phase-space direction (Fig.~\ref{fig:main2}a). A standard approach is to perform homodyne detection on the bosonic sensor, which provides an unbiased estimate of the displacement. However, the variance of the measurement outcome scales with the thermal occupation $\nth$ of the initial state. Consequently, more repetitions of the sensing protocol are required to recover the sensitivity achievable with a vacuum-state sensor. We use this protocol as a baseline to benchmark the performance of our protocol (see Appendix~\ref{app:baseline:homodyne_heterodyne} for full details).

Our protocol, illustrated in Fig.~\ref{fig:main2}b, consists of $U$ comprising a single $\mathrm{ECD}(\beta)$, where the conditional displacement $\beta$ is orthogonal to the displacement to be sensed. To illustrate the sensing mechanism, we consider an oscillator initially prepared in the vacuum state. Applying $U$ prepares the entangled cat-qubit state $\ket{\psi} = \frac{1}{\sqrt{2}}(\ket{\beta/2, g} + \ket{-\beta/2, e})$. After the sensing displacement $D(i\alpha_p)$, the state is $\ket{\psi(\alpha_p)} = \frac{1}{\sqrt{2}}(e^{i\alpha_p \beta/2}\ket{\beta/2 + i\alpha_p, g} + e^{-i\alpha_p \beta/2}\ket{-\beta/2 + i\alpha_p, e})$, where the two qubit-conditioned oscillator states pick up a relative phase proportional to the sensed displacement and $\beta$. Finally, implementing $\mathrm{ECD}(\beta)$ disentangles the qubit from the oscillator. The phase on the qubit can be measured by applying an $X_{\pi/2}$ gate and measuring in the computational basis~\cite{senanian2024microwave}. The left panel of Fig.~\ref{fig:main2}c illustrates the various stages of this protocol (see labels A, B and C) using Wigner functions of the oscillator mode conditioned on the two qubit states. The phase accrued is proportional to the area enclosed in phase space, resulting in a sensitivity, characterized by the Fisher information, which increases with $\beta$ in the absence of decoherence. A similar sensing protocol has been demonstrated in a trapped-ion experiment to sense displacements of the center-of-mass vibrational mode for $\nth \approx 5$~\cite{gilmore2021quantum}. 

Notably, it can be shown that for this cat state sensing protocol using an ideal conditional displacement gate, the accrued phase during the protocol is entirely independent of the initial state of the cavity (see Appendix~\ref{app:theory:cat}). To understand this intuitively for the case of a thermal state, one can consider the action of the protocol on an initial coherent state $\ket{\gamma}$. This just changes the initial position of the oscillator in phase space: the geometric phase depends only on the area enclosed by the phase-space trajectories, and not on their absolute position, so the accumulated phase remains independent of $\gamma$. Since a thermal state can be constructed using a mixture of coherent states via the Glauber-Sudarshan $P$ representation~\cite{carmichael2013statistical}, the protocol outcome can be shown to be independent of the initial thermal occupation as well. To achieve this robustness in experiment, our ${\rm ECD}(\beta)$ implementation must be carefully designed so that no initial-state-dependent phase is accrued and an ideal conditional displacement can be realized; this is ensured via careful choice of drive waveform and phase (see Appendix~\ref{app:theory:initial_state} for a complete derivation). 

This insensitivity to the initial state does not, however, imply immunity to thermal fluctuations during the protocol. In our experiment, the sensing mode remains coupled to a thermal bath throughout the evolution. In addition to determining the initial thermal state, this coupling produces stochastic displacements during the protocol. The middle and right panels of Fig.~\ref{fig:main2}c illustrate these fluctuations, which can be modeled as random displacements occurring during the protocol (see Appendix~\ref{app:theory:decoherence}). As a result, the two qubit-conditioned oscillator trajectories generally fail to recombine perfectly at the end of the protocol. Tracing out the oscillator therefore leaves the qubit in a mixed state, reducing the interference contrast and thus the Fisher information. Importantly, while the dephasing induced by stochastic displacements during the protocol depends on the thermal bath occupation $\nth$, it does so via terms of the form $\sim \nth |\beta|^2 \tau / \mathrm{T}_{\mathrm{1, cav}}$~\cite{goetsch_microscopic_1996, grochowski2026cool}, where $\tau$ is the protocol duration and $\mathrm{T}_{\mathrm{1, cav}}$ is the cavity lifetime. Since our protocol can be made much shorter than the cavity lifetime, the impact of thermal fluctuations during the protocol is suppressed, allowing high displacement sensitivity even for thermal occupations $\nth$ exceeding $10^3$ for appropriate cat sizes $|\beta|^2$.

We experimentally benchmark the sensitivity of the protocol by measuring the Fisher information as a function of both the cat-state separation $\beta$ and the thermal occupation $\nth$. We measure the excited-state probability of the qubit as a function of the sensed displacement $D(i\alpha_p)$, fit the resulting dependence to a sinusoidal function, and extract the Fisher information from the fitted parameters (see Appendix~\ref{app:experimental_protocol:single_quadrature} for details). The results are illustrated in Fig.~\ref{fig:main2}d. At low thermal occupations, increasing the cat-state separation $\beta$ enhances the geometric phase accumulated per unit displacement, yielding a larger Fisher information. However, larger cat states are also more susceptible to thermal fluctuations during the protocol, causing their sensitivity to degrade more rapidly as $\nth$ increases. In contrast, the smallest cat state investigated retains significant sensitivity up to thermal occupations of $\nth \approx 1400$.

We compare the Fisher information for our protocol with that attainable using ideal homodyne detection of a bosonic receiver that is in its initial thermal state prior to sensing; this defines the standard quantum limit (SQL). The sensitivity of the homodyne detection baseline decreases considerably with increasing thermal occupation. The dashed curves indicate the Fisher information at more samples (the Fisher information scales linearly with samples). At $\nth \approx 300$, reproducing the sensitivity of our experimental protocol with $\beta = 1$ would require ideal homodyne measurement access to more than $130$ more sensing rounds. Equivalently, a single-mode squeezed state protocol would need to squeeze the initial state by more than $20$~dB to achieve the same Fisher information (see Appendix~\ref{app:baseline:single_mode_squeezing}). In Fig.~\ref{fig:main2}d, we also include the Fisher information of the idealized version of our protocol and SU(1,1) interferometry with two-mode squeezing which would result in a photon number of $n = 1$ when acting on the vacuum state. Here, we ignore the role of decoherence during the sensing protocol. SU(1,1) interferometry obtains a Fisher information of $\mathcal{F} = 4n$, when considering measurements only on the idler mode (the Fisher information from measurement of the sensing mode reduces with $\nth$). For additional details, see Appendix~\ref{app:baseline:su11:single_quadrature}. Our cat-qubit protocol is more efficient, obtaining a Fisher information which scales as $\mathcal{F} = 4\beta^2 = 16n$ (since $n = (\beta/2)^2$). Our experimental results demonstrate that entangling a thermal bosonic mode with a single pure qubit enables displacement sensing at sensitivities that would otherwise require many samples at the standard quantum limit of homodyne.

\section{Displacement intensity estimation}
\label{sec:random-qaudrature}

\begin{figure}[h!]
    \centering
    \includegraphics[width=\textwidth]{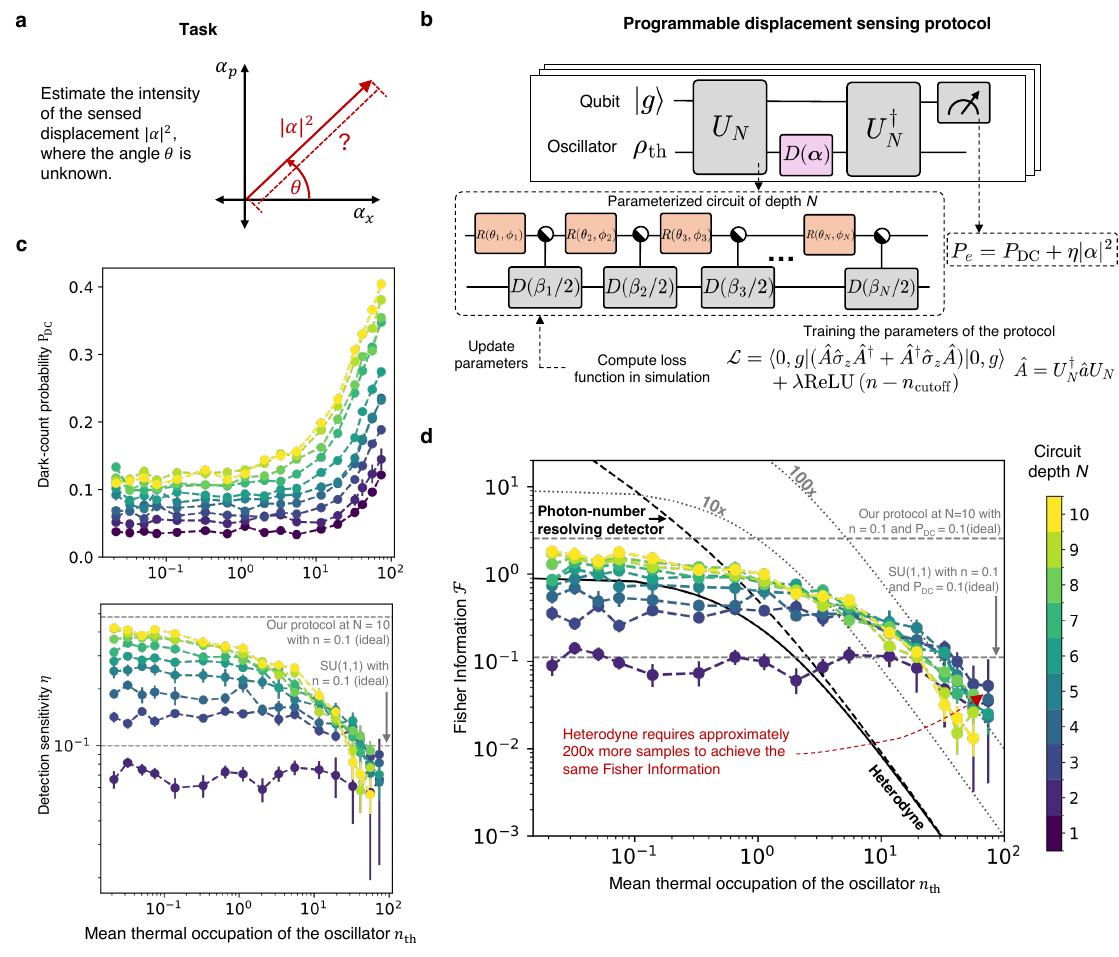}
    \caption{\textbf{Sensing displacements along an unknown quadrature.} \textbf{a.} The task is to estimate the intensity of a weak displacement with an unknown phase $\theta$. \textbf{b.} The experimental programmable sensing protocol constructs an entangling unitary $U_N$ from a depth-$N$ sequence of qubit rotations and echoed conditional displacements. In the absence of decoherence, the protocol returns the qubit to its ground state when the oscillator experiences no displacement. The parameters are optimized to increase the sensitivity in detecting a weak displacement signal, subject to the constraint of a maximum mean probe-state photon number $n_{\mathrm{cutoff}}$, a measure of quantum resource. \textbf{c.} Experimental dark-count probability $P_{\mathrm{DC}}$, defined as the probability of detecting the qubit in its excited state in the absence of a sensed displacement, and detection sensitivity $\eta$, defined through $P_e=P_{\mathrm{DC}}+\eta|\alpha|^2$, as functions of $\nth$ for circuit depths up to 10 at $n_{\mathrm{cutoff}}=0.1$. \textbf{d.} From these results, we can estimate the Fisher information as a function of $\nth$. As a benchmark, we plot the Fisher information of photon-number-resolving detection and heterodyne detection protocols under ideal conditions. Similar to the previous plot, we also include the Fisher information for heterodyne detection at $S$ samples, for $S = 10$ and $S = 100$. In addition, we include the sensitivity $\eta$ and Fisher information for the idealized version of our protocol at $N = 10$ and SU(1,1) interferometry at $n = n_{\mathrm{cutoff}} = 0.1$ and $P_{\mathrm{DC}} = 0.1$.}
    \label{fig:main3}
\end{figure}

In the second example, we consider the related task of estimating the displacement intensity $|\alpha|^2$, where the phase of the displacement is unknown and may vary between experimental runs (Fig.~\ref{fig:main3}a). A natural phase-agnostic benchmark is a photon-number-resolving (PNR) detection scheme, which measures the state of the oscillator in the Fock basis (see Appendix~\ref{app:baseline:photon_number_resolving} for full details)~\cite{schuster2007resolving}. In the weak displacement and the small $\nth$ limit, most measurement outcomes will be either no photon detected or a single photon detected. In this limit, the performance of the PNR detector will be similar to that of a single-photon detector~\cite{dixit2021searching} (see Appendix~\ref{app:baseline:single_photon_detection}). In the large $\nth$ regime, the performance of the PNR detector will be similar to that of heterodyne measurement.    

Our programmable quantum sensing protocol~\cite{marciniak2022optimal, kaubruegger2021quantum, kaubruegger2019variational} instead employs a sequence of $N$ single-qubit rotations interleaved with echoed conditional displacements to implement a trainable unitary $U_N$. The oscillator then undergoes the unknown displacement $D(\alpha)$, after which the inverse operation $U^\dagger_N$ is applied and the qubit is measured (see Fig.~\ref{fig:main3}b). The protocol parameters are optimized via gradient descent on a classical simulation of the full dynamics, with the objective of shaping the final qubit excitation probability into the form $P_e = P_{\mathrm{DC}} + \eta|\alpha|^2$ for small displacements. $P_{\mathrm{DC}}$ represents the dark-count probability, which is the probability of measuring the qubit in the excited state (i.e., a ``click") when the oscillator is not displaced. Here $\eta$ represents the sensitivity of the qubit-excitation probability to a weak displacement of an arbitrary phase. To understand how this response emerges, consider the case of zero displacement. In the ideal, noiseless limit, the sequence satisfies $U^\dagger_N U_N = I$, and the qubit is returned to its ground state, implying $P_{\mathrm{DC}} = 0$. This is true irrespective of the initial oscillator state, owing to the interferometric nature of our protocol. Finite excitation probability in the absence of signal arises only from experimental imperfections and fluctuations during the protocol, which determine the dark-count probability. For a small signal intensity $|\alpha|^2$, and assuming an initial vacuum oscillator state, we show (see Appendix~\ref{app:experimental_protocol:random_quadrature} for a full derivation) that the sensitivity takes the form $\eta = 2n+1 - \langle 0,g| (\hat{A} \hat{\sigma}_z \hat{A}^{\dagger} + \hat{A}^{\dagger} \hat{\sigma}_z \hat{A}) |0,g\rangle$, where $\hat{A} = U_N^{\dagger}\hat{a}U_N$ and $n = \bra{0,g} \hat{A}^{\dagger}\hat{A} \ket{0,g}$ is the probe state occupation number when the cavity is initialized in vacuum. We see that the sensitivity can be enhanced by increasing the probe-state photon number, as has been analyzed before~\cite{grochowski2025optimal}. However, increasing the photon number generally leads to protocols more sensitive to decoherence. Therefore, we optimize $\eta$ under the constraint of a maximum photon number of $n_{\mathrm{cutoff}}$, which we can ensure by choosing an appropriate loss function $\mathcal{L}$ to be minimized:
\begin{equation}
    \mathcal{L} = \bra{0,g} ( \hat{A} \hat{\sigma}_z \hat{A}^{\dagger} +  \hat{A}^{\dagger} \hat{\sigma}_z \hat{A} )\ket{0,g} + \lambda \mathrm{ReLU}\left( n - n_{\mathrm{cutoff}} \right),
    \label{eq:loss-random-quadrature}
\end{equation}
Minimizing the first term maximizes $\eta$ for a given $n_{\mathrm{cutoff}}$. The second term using the rectified linear unit $\mathrm{ReLU}(x) = \mathrm{max}(0, x)$ introduces a penalty for protocols that generate probe states with photon number exceeding a prescribed $n_{\mathrm{cutoff}}$, serving as a constraint on the quantum resources used during state preparation. We consider values of $n_{\mathrm{cutoff}}$ up to $1$ and circuit depths $N$ up to $10$.

We train the parameters of the protocol assuming the oscillator initialized in the vacuum state. For an arbitrary trainable unitary $U_N$, it is no longer generally true that the final qubit probability is independent of the initial oscillator state (see Appendix~\ref{app:theory:gen_initial}); the response includes terms that are independent of the initial state and terms that are not. However, we further show that when the oscillator starts out in a thermal state, any initial-state-dependent contributions will be exponentially suppressed by a factor proportional $\nth$. In the large $\nth$ limit, the protocol response will then again be entirely determined by contributions that are independent of the initial oscillator state. Training on $\ket{0,g}$ faithfully captures these contributions, but also allows some initial-state-dependent terms. Our training procedure can potentially be modified to maximize the role of initial-state-independent terms, which are all that survive at large $\nth$, boosting the performance of our protocol further; we leave this for future work.

In Fig.~\ref{fig:main3}c, we present experimental results for protocols trained with the constraint $n_{\mathrm{cutoff}} = 0.1$ at different circuit depths $N$. The top panel shows $P_{\mathrm{DC}}$ as a function of thermal occupation $\nth$. As $N$ increases, the protocol duration increases by $880$~ns per layer, introducing additional decoherence and therefore a higher dark-count probability. Despite this, the interferometric structure of the protocol renders the dark-count probability robust to thermal noise up to $\nth \approx 10$, beyond which it increases more noticeably. The bottom panel shows $\eta$ as a function of $\nth$. Increasing circuit depth enhances the expressivity of the protocol and therefore improves $\eta$. Over the full range of thermal occupations considered, the sensitivity reduces with $\nth$, but still remains greater than $0$ (indicating that the experiment is still sensitive to displacements). Using these two experimentally extracted parameters, we compute the experimental Fisher information as a function of $\nth$, as illustrated in Fig.~\ref{fig:main3}d. At low $\nth$, ideal PNR detection achieves a greater sensitivity. As $\nth$ increases, we observe a crossover, with our experiment achieving a larger Fisher information. At $\nth \approx 70$, the PNR protocol requires a factor of $200$ more samples to match the experiment's sensitivity. In Appendix~\ref{app:experimental_protocol:random_quadrature}, we plot the sample advantage for a range of $n_{\rm cutoff}$. The sample advantage tends to increase with $n_{\rm cutoff}$, exceeding $500$ at $n_{\rm cutoff}=1$. We also include the ideal performance of SU(1,1) interferometry and our variational protocol at depth $N = 10$, both at the equivalent constraint of $n_{\mathrm{cutoff}} = 0.1$. While SU(1,1) achieves a sensitivity $\eta = n_{\mathrm{cutoff}}$, our variational protocol achieves a sensitivity which increases with $N$, converging to the theoretical upper bound of $\eta = 2n_{\mathrm{cutoff}} + 1$ (see Appendices~\ref{app:baseline:su11:random_quadrature} and~\ref{app:experimental_protocol:random_quadrature})~\cite{grochowski2025optimal, gorecki2022quantum}. 

\section{Single-shot displacement classification}
\label{sec:classification}

\begin{figure}[h!]
    \centering
    \includegraphics[width=\textwidth]{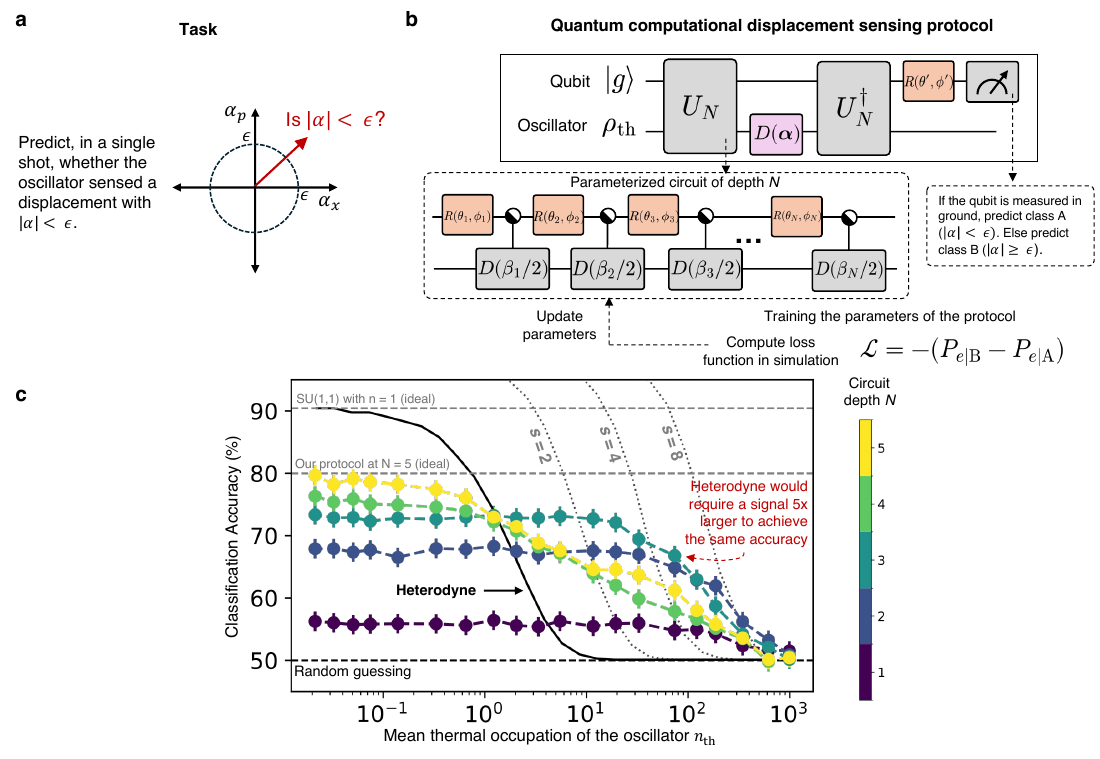}
    \caption{\textbf{Single-shot prediction of whether the oscillator experienced a weak or strong displacement.} \textbf{a.} The task is to predict, after sensing once, whether the displacement was weak ($|\alpha| < \epsilon$) or strong ($\epsilon \leq |\alpha| < \alpha_{\rm max}$). We choose $\epsilon = 0.1$ and $\alpha_{\rm max} = 3.6$. \textbf{b.} The experimental protocol, based on quantum computational displacement sensing, performs the prediction directly in the quantum domain. The final qubit-measurement outcome forms the basis of the prediction. We optimize the protocol parameters to maximize the single-shot classification accuracy. \textbf{c.} Over a wide range of mean thermal occupations $\nth$, our protocol achieves a higher classification accuracy than that achievable with ideal heterodyne detection. We also include the expected classification accuracy obtained via heterodyne detection when access to a signal which causes a displacement of $D(s\alpha)$, for $s=2$, $s=4$ and $s=8$. Furthermore, we also plot the simulated accuracy that our protocol at depth $N = 5$ and ideal SU(1,1) interferometry at $n = 1$ would achieve at large $\nth$.}
    \label{fig:main4}
\end{figure}

In the final example, we consider a single-shot classification task in which the oscillator undergoes a single displacement, and the goal is to determine which of two possible classes the displacement originated from (Fig.~\ref{fig:main4}a). A conventional approach is to first estimate the displacement $\alpha$, producing a noisy estimate $\widetilde{\alpha}$, and then feed this estimate into a classical postprocessor for classification. We use this two-step strategy as the baseline, where the quantum sensing protocol involves a heterodyne measurement. This choice is motivated by the fact that such a protocol provides simultaneous estimates of both quadratures of $\alpha$. 

Instead of first estimating the displacement, we implement a quantum computational-sensing protocol~\cite{khan2025quantum, khan2025quantum_novel} in which the measurement outcome of the qubit directly encodes the class label. This is achieved by training the parameters of the protocol such that a single final qubit measurement directly outputs the predicted class label~\cite{prabhu2026quantum} (see Fig.~\ref{fig:main4}b). We assign the ground-state outcome to one class, and the excited-state outcome to the other class. We train the protocol for circuit depths up to $N = 5$, beyond which no further improvement in experimental performance is observed. The training procedure follows that of the previous section, with the loss function $\mathcal{L}$ chosen to directly maximize classification accuracy.

Motivated by anomaly detection, we consider a binary classification task with the goal of determining whether the sensed displacement $\alpha$ was weak ($|\alpha| < \epsilon$) or strong ($\epsilon \leq |\alpha| < \alpha_{\rm max}$); for the experimental demonstration we choose $\epsilon = 0.1$ and $\alpha_{\rm max} = 3.6$. As illustrated in Fig.~\ref{fig:main4}c, at these values of $\epsilon$ and $\alpha_{\rm max}$, increasing the circuit depth improves the classification accuracy by enabling more expressive sensing protocols at low $\nth$. As $\nth$ increases, however, deeper circuits become more sensitive to thermal fluctuations and consequently shallower circuits achieve the highest classification accuracy. This behavior mirrors the trade-off between expressivity and robustness observed in the previous sensing task. 

We compare the performance of our protocol against ideal heterodyne detection. For sufficiently large $\nth$, the heterodyne performance rapidly degrades to random guessing, while our protocol provides an advantage of 20 percentage points for $\nth \approx 10$. For $\nth$ up to $1000$ a smaller improvement that is still statistically above random guessing is observed. The advantage provided by our protocol can be better contextualized by comparing with heterodyne performance on an easier version of the same task: we allow the heterodyne baseline to sense and classify a stronger displacement $D(s\alpha)$, where $\epsilon, \alpha_{\rm max} \to s\epsilon, s\alpha_{\rm max}$ and $s>1$. As $s$ increases, heterodyne measurement can estimate the received displacement with a higher signal-to-noise ratio, reducing task difficulty and increasing classification accuracy achievable by the optimal classical postprocessor; this is shown by heterodyne performance for various values of $s$ in Fig.~\ref{fig:main4}c. At $\nth \approx 70$, our $N = 3$ protocol achieves the same classification accuracy as ideal heterodyne measurement would for $s=5$; in other words, our protocol is able to classify a signal $5\times$ weaker with the same accuracy. At $\nth \approx 300$, our protocol achieves the same accuracy at a signal strength $8\times$ weaker. We also include the performance of ideal SU(1,1) interferometry at $n = 1$ (see Appendix~\ref{app:baseline:su11:single_shot}). We present additional experimental results for other datasets in Appendix~\ref{app:experimental_protocol:single_shot}, demonstrating that the protocol generalizes beyond this particular classification task.

\stoptoc

\section{Discussion and outlook}
\label{sec:discussion}

A quantum mode of frequency $f$ in  thermal equilibrium with a bath at temperature $T$ contains on average many thermal photons when $k_BT \gg hf$. These circumstances are encountered across several domains in quantum science, such as simulation~\cite{schuetz2019quantum, sun2025quantum}, communication~\cite{xiang2017intracity, habraken2012continuous, yam2026quantum, assouly2023quantum}, computation~\cite{poyatos1998quantum, sorensen1999quantum, kirchmair2009deterministic, lau2017universal}, sensing~\cite{wang2021quantum, yan2018distinguishing, clerk2007using, park2023quantum, gilmore2021quantum}, and fundamental quantum research~\cite{yang2025hot, schuster2007resolving, fink2009thermal, fink2010quantum, sears2012photon, patel2021room, rossnagel2016single}. In many scenarios, it can be experimentally impractical to cool the quantum mode to its ground state.

We experimentally demonstrated three related sensing protocols that sense displacements of an oscillator in thermal equilibrium with a bath, and remain effective even for large values of thermal photon number $\nth$. Our protocols rely on an ancilla qubit that we can initialize in a pure state, which for our protocol is the qubit ground state. Via entangling unitaries before and after the sensing operation, our protocols map information about the displacement onto the phase of the qubit, which can be estimated by measuring the qubit in its computational basis. Under ideal conditions with no decoherence during the protocol, the qubit measurement outcomes are largely robust to $\nth$. In experiment, where decoherence is present, our protocol remained effective for $\nth$ up to $1400 \pm 100$. To highlight the benefits of our protocols, we compared the performance of each protocol in experiment with the performance of a conventional displacement sensing protocol under ideal conditions of unit efficiency and no decoherence. For sensing single-quadrature displacements, ideal homodyne detection required $130$ times as many samples to achieve equivalent sensitivity. For estimating the intensity of weak displacements, our protocol achieved the same sensitivity as an ideal photon-number-resolving detector would with access to a factor of $200$ times as many sensing rounds. For performing binary classification of displacements in a single shot, the classification accuracy of our experiment was equivalent to that of an ideal heterodyne measurement protocol sensing at a signal strength $5$ times stronger. In applications that rely on sensing with thermal modes, our approach demonstrates the possibility of significantly reducing the sensing time measured in terms of number of sensing instances, at the cost of a modest increase in system complexity. 

Our protocol relies on a cross-Kerr interaction between the thermal sensing mode and the cold ancilla qubit. A natural situation where this exact configuration arises is one where a low frequency mode is coupled to a higher frequency ancilla qubit; this setting has been explored in superconducting circuits~\cite{gely_observation_2019}. The off-resonant coupling between the two modes yields a dispersive interaction that is precisely as required by our protocol. Additionally, our protocol does not require a strong interaction strength, making it more experimentally feasible for other quantum technologies. The performance of our experiment is mainly limited by the duration of the protocol and the coherence of the modes. Consequently, improvements in these parameters can increase the advantage obtainable over conventional sensing techniques and increase the range of $\nth$ where the protocol obtains a sensing advantage.

A natural potential application of our work is low-frequency dark-matter search. Detecting dark-matter particles is experimentally challenging because its mass is unknown and can span many orders of magnitude. Since the mass sets the resonant photon frequency for conversion, a search must scan a broad range of electromagnetic frequencies~\cite{sikivie1983experimental}. In the microwave range, one of the leading sensing strategies is to use a superconducting cavity. Protocols using quantum resources, such as squeezing, have been experimentally demonstrated to improve sensitivity, enabling a faster frequency scan rate~\cite{backes2021quantum}. As in the setting considered in this work, thermal noise at low frequencies can degrade the sensitivity of current approaches~\cite{lamoreaux2013analysis}. Our protocols can enhance sensitivity at low frequencies, which would substantially increase the scan rate. Low-frequency modes can also be realized in other quantum platforms such as the phonon modes of mechanical and acoustic resonators~\cite{aspelmeyer2014cavity}, which can couple to superconducting circuit qubits. Our protocol can also be naturally extended to these systems.

Finally, our experimental platform may have applications beyond sensing. Schemes have been proposed that allow thermally-robust multi-qubit gates between qubits coupled to a common hot cavity mode~\cite{zheng_quantum-information_2002, schuetz_high-fidelity_2017}. Typically, these schemes assume a native longitudinal coupling between the qubits and the cavity~\cite{royer_fast_2017}. Our protocol using a weak dispersive qubit-cavity coupling could be extended to the case where two qubits are dispersively coupled to a common hot cavity mode, potentially enabling a realization of high-fidelity gates between the qubits in the presence of thermal fluctuations.

\section*{Data and code availability}

All experiment and simulation data and code used in this work are available at \url{https://doi.org/10.5281/zenodo.24617925}.

\section*{Acknowledgements}

The authors would like to thank Fernanda H\"uller, Erich Mueller, Purnendu Sen, Shyam Shankar, Hakan T\"ureci, Wayne Wang, and Logan Wright for helpful discussions and comments. The authors would also like to thank Bradley Cole, Clayton Larson, Britton Plourde, Eric Yelton, and Luojia Zhang for the fabrication of the transmon and on-chip resonator, Chris Wang for the design of the transmon, the on-chip resonator and the 3D superconducting cavity, and Nord Quantique for the fabrication of the 3D superconducting cavity. We gratefully acknowledge MIT Lincoln Laboratory for supplying the Josephson traveling-wave parametric amplifier (TWPA)~\cite{macklin2015near} used in our experiments. This paper is based upon work supported by the Army Research Office under award numbers W911NF-25-1-0261. We gratefully acknowledge a DURIP award with AFOSR award number FA9550-22-1-0080 for equipment used in this work. M.O. acknowledges support from the \href{https://ror.org/00w3qhf76}{Fonds de recherche du Québec (FRQ)} Postdoctoral Research Scholarship, \href{https://doi.org/10.69777/366727} {Grant No.~366727}. I.K. is supported by DoD NDSEG Fellowship through the Air Force Office of Scientific Research under award number FA9550-25-C-B010 in the amount of $\$134600$. The authors wish to thank NTT Research for their financial and technical support.

\section*{Author contributions}

S.P., S.A.K. and P.L.M. conceived the project. S.P. carried out the experiments. S.P. and S.A.K. designed the protocol, with contributions from X.S., M.O. and R.Y.. S.A.K. and S.P. analyzed the sensing baselines. M.M.S. contributed to Appendix~\ref{app:baseline:su11}. I.K. derived the theoretical bounds presented in Appendix~\ref{app:bounds}, with guidance from J.C.. V.F. oversaw the design and fabrication of the superconducting devices by S.R. and others, which were characterized by S.P., S.R. and A.S.. S.P., S.A.K. and P.L.M. wrote the manuscript with input from all authors. P.L.M. supervised the project.

\bibliographystyle{mcmahonlab}
\bibliography{references}

\resumetoc

\appendix
\startcontents[Appendices]
\addtocontents{toc}{\protect\setcounter{tocdepth}{0}} % Temporarily suppress ToC entries
\section*{Appendices} % Title appears in the document but not in the ToC
\addtocontents{toc}{\protect\setcounter{tocdepth}{2}} % Restore ToC depth for subsections
\printcontents[Appendices]{l}{1}{}

\makeatletter
\let\toc@pre\relax
\let\toc@post\relax
\makeatother

\newpage

\section{Experiment setup}
\label{app:experiment_setup}

\begin{figure}[h!]
    \centering
    \includegraphics[width=\textwidth]{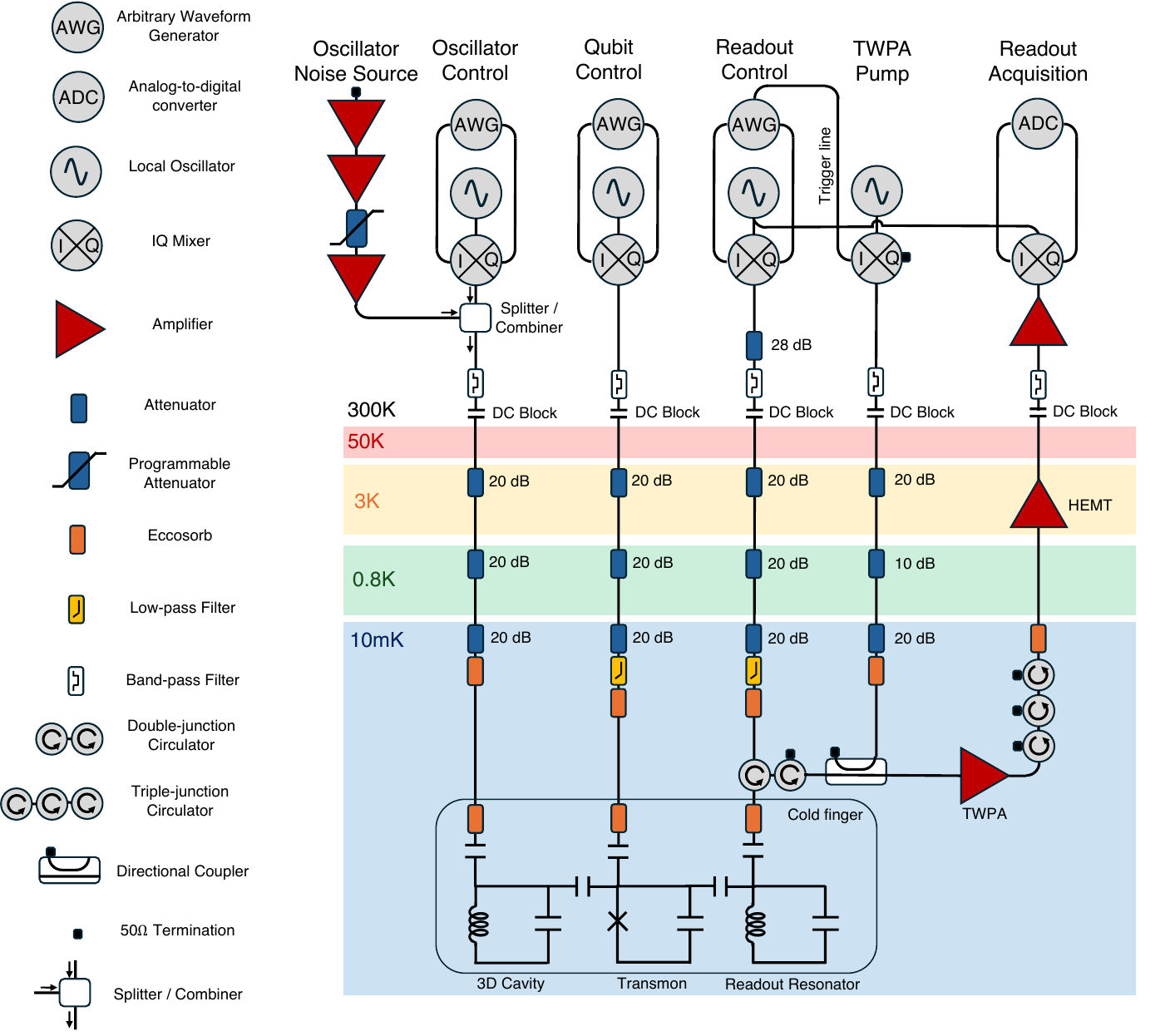}
    \caption{\textbf{Wiring Diagram of the experiment.} Experiment setup for microwave hardware and cabling for the device used in this work.}
    \label{fig:wiring}
\end{figure}

\begin{figure}[h!]
    \centering
    \includegraphics[width=\textwidth]{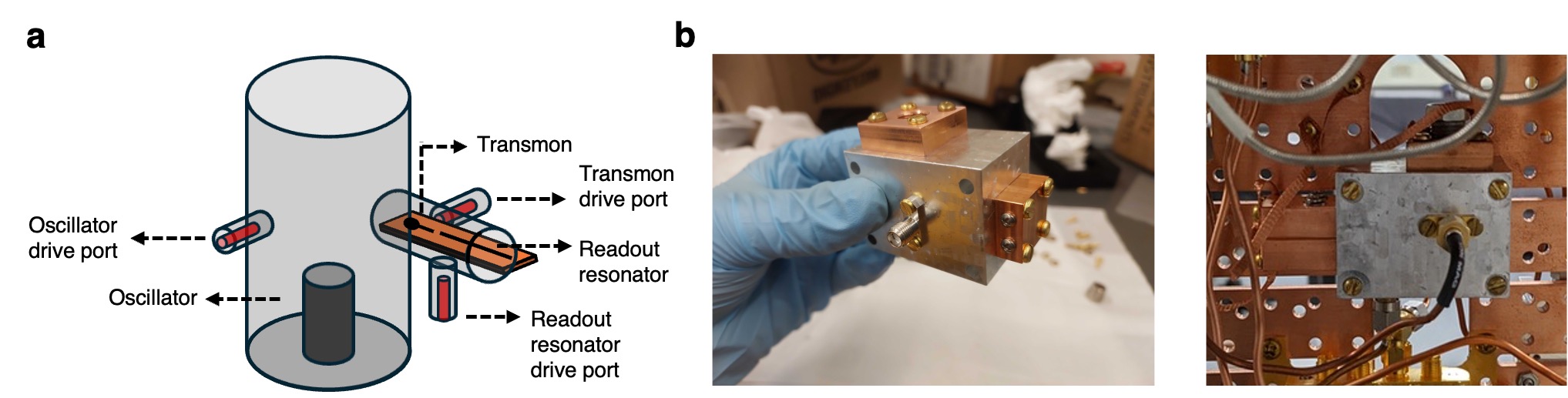}
    \caption{\textbf{Schematic illustration and photographs.} \textbf{a.} Schematic illustration of the superconducting device, showing the 3D oscillator, the transmon qubit, and the transmon's readout resonator (along with their corresponding drive ports). \textbf{b.} Photographs of the device and the cold finger it is mounted on.}
    \label{fig:image}
\end{figure}

The experiment involves a transmon qubit with an on-chip readout resonator. The device is fabricated on resistive silicon chip with niobium, and on aluminum - aluminum oxide Josephson junction. The chip is inserted into a 3D stub-post cavity made of high-purity 4N aluminum such that the transmon qubit is weakly coupled to the fundamental mode of the electromagnetic field residing in the cavity. The chip is held by a copper clamp connected to the cavity, which is thermalized to the cold finger via copper braids. The cold finger is made of oxygen-free high conductivity (OFHC) copper (see Fig.~\ref{fig:image}) and is enclosed in a Berkeley black coated copper shield and an aluminum shield. The cold finger is mounted on the base plate of a dilution fridge and is cooled down to $10~\rm mK$. Details of the cryogenic setup are shown in Fig.~\ref{fig:wiring}.

Microwave pulses are generated using Zurich Instruments (ZI) HDAWG at baseband. Microwave pulses from the device are received by ZI UHFQA. All upconversions and downconversions are performed using Rohde \& Schwarz SGS100A, with built-in IQ mixers. The readout pulse generation and acquisition use the same SGS100A local oscillator (using a splitter). This is done with external Marki IQ mixers (MMIQ-0416LSM-2). The pump for the traveling-wave parametric amplifier (TWPA) is gated with a marker line from the ZI HDAWG which is sent to the corresponding SGS100A which produces the pump signal. The readout signal, after amplification by the TWPA, is further amplified by a high-electron mobility transistor (HEMT) at the $4\rm K$ stage (LNF-LNC$0.3\_14$B from Low Noise Factory), and finally at room temperature outside the fridge with a high-gain amplifier (ZVA-1W-10 3+ from Mini Circuits). The microwave lines into and out of the fridge are filtered with a series of DC blocks and Mini Circuits bandpass filters centered around the frequency of the tones. For qubit readout, a constant pulse of $0.5~\rm \mu\text{s}$ duration is sent, and the signal is measured for $1~\rm \mu\text{s}$. The TWPA is gated for $2~\rm \mu\text{s}$. We wait for $1~\rm ms$ between runs of the protocol to provide plenty of time for the qubit to cool to the ground state, and the oscillator to the thermal state in equilibrium with the always-on thermal noise injected into the system. This can be seen by considering the dynamics of the average photon number $n(t)$ of the oscillator:
\begin{equation}
    \frac{dn}{dt} = - \kappa (n - \nth),
\end{equation}
where $\kappa = 1/T_{\rm 1c}$ is the linewidth of the cavity mode, resulting in $n(t) = \nth + (n(t=0) - \nth)e^{-\kappa t}$. At $t = 1~\rm ms$, $\kappa t \approx 4$ (see Appendix~\ref{app:system_hamiltonian_and_parameters}). Therefore, to a reasonable approximation, the oscillator is in thermal equilibrium with the environment at the start of every experimental run. The thermal noise is generated and controlled through a sequence of amplifiers and a programmable attenuator. A $50~\Omega$ termination cap, connected to an amplifier, is the source of broadband noise. This noise is amplified by two broadband high-gain amplifiers (ZVA-1W-10 3+ from Mini Circuits). The noise then passes through a programmable attenuator (RUDAT-13G-60 from Mini Circuits). The attenuation of this element can be controlled by a computer in a range of approximately $60$~dB. The resulting output then passes through a final amplifier (ZX60-123LN-S+ from Mini Circuits) before being combined via a splitter with the signals for the oscillator.

\clearpage
\section{System Hamiltonian and parameters}
\label{app:system_hamiltonian_and_parameters}

In this section, we present the results of the characterization of the system Hamiltonian and other relevant parameters. Our experiment operates in a similar regime to that of the experiment in Ref.~\cite{eickbusch2022fast}, where the strength characterizing the interaction between the transmon qubit mode and the oscillator mode is less than the linewidth of the transmon mode. In this regime, higher-order spurious interaction terms, although present, play an insignificant role in our experiments. Hence they can be safely ignored. For a more detailed description, see Refs.~\cite{prabhu2026quantum, senanian2024microwave}. The Hamiltonian of our device is well described by
\begin{equation}
    \hat{H}/\hbar = \omega_q \hat{q}^\dagger \hat{q} + \omega_a \hat{a}^\dagger \hat{a} - K_q \hat{q}^{\dagger 2} \hat{q}^2 -  \chi \hat{q}^\dagger \hat{q} \hat{a}^\dagger \hat{a} + \Omega(t)\hat{q}^\dagger + \varepsilon(t)\hat{a}^\dagger + h.c.,
    \label{appeq:hsysq}
\end{equation}
where $\hat{q}$ is the annihilation operator in the transmon Hilbert space, while $\hat{a}$ is the annihilation operator in the oscillator Hilbert space. The corresponding mode frequencies are $\omega_q$ and $\omega_a$. The transmon anharmonicity $K_q$ is large relative to its drive bandwidth, allowing the transmon mode to be approximated as a two-level qubit system, with spin-$Z$ operator $\hat{\sigma}_z = 1- 2\hat{q}^\dagger \hat{q}$. The interaction between the transmon and the oscillator is described by the cross-Kerr interaction $\chi$, which has a strength of $O(10)~$kHz; the precise value is measured via a specific calibration procedure detailed below. The term $\Omega(t)$ describes a time-dependent pulse on the transmon, while $\varepsilon(t)$ describes a time-dependent pulse on the oscillator. In Table~\ref{table:system_parameters}, we list the measured values of the relevant terms of the Hamiltonian, alongside other parameters.

\begin{table}[h!]
    \centering  
    \setlength{\tabcolsep}{8pt}            % horizontal cell padding (default ≈ 6pt)
    \renewcommand{\arraystretch}{1.2}      % vertical padding (default 1.0)

    \begin{tabular}{|l|l|}
    \hline
    \textbf{Parameter} & \textbf{Value} \\ 
    \hline\hline % ← double line between header and content

    Transmon g--e transition frequency & $\omega_q = 2\pi \times 7.332~\rm GHz$ \\ 
    \hline
    
    Transmon self-Kerr & $K = 2K_q = 2\pi \times 350~\rm MHz$ \\ 
    \hline

    Transmon relaxation time & $T_1 = 30~\rm \mu\text{s}$ \\
    \hline

    Transmon Ramsey coherence time & $T_{2R} = 30~\rm \mu\text{s}$ \\
    \hline

    Transmon echo coherence time & $T_{2E} = 40~\rm \mu\text{s}$ \\
    \hline

    Transmon readout fidelity for $\ket{g}$ & $95\%$ \\
    \hline

    Transmon readout fidelity for $\ket{e}$ & $95\%$ \\
    \hline

    Readout frequency & $\omega_r = 2\pi \times 8.920~\rm GHz$ \\
    \hline

    Readout-Transmon dispersive shift & $\chi_{rq} \sim 2\pi \times 1 \rm~MHz$ \\
    \hline

    TWPA pump frequency & $\omega_{\rm pump} = 2\pi \times 8.550~\rm GHz$ \\
    \hline

    Oscillator frequency & $\omega_a = 2\pi \times 6.072~\rm GHz$ \\
    \hline

    Oscillator-Transmon dispersive shift  & $\chi = 2\pi \times (15.2 \pm 0.3)~\rm kHz$\\
    \hline

    Oscillator relaxation time & $T_{1c} = 250 \pm 10 ~\rm \mu\text{s}$ \\
    \hline
    
    \end{tabular}
    
    \caption{\textbf{Measured experimental parameters and readout fidelity.} These parameters are obtained using standard spectroscopic and time-resolved measurements following~\cite{chou2018teleported, eickbusch2022fast}.}
    \label{table:system_parameters}
\end{table}

\clearpage
\section{Characterization of thermal photon number in the oscillator}
\label{app:characterization}

\begin{figure}[h!]
    \centering
    \includegraphics[width=\textwidth]{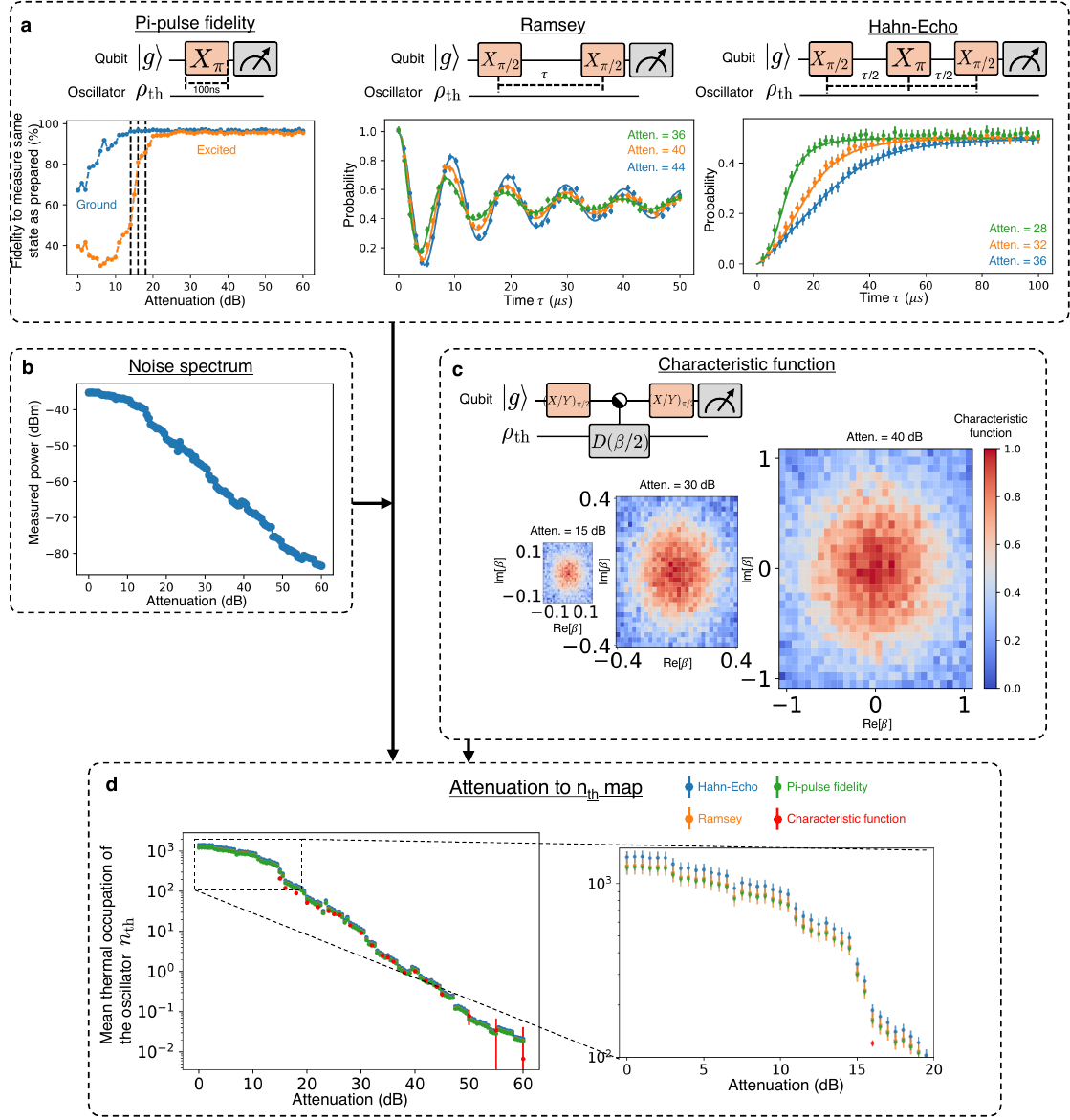}
    \caption{\textbf{Characterization of thermal photon number $\nth$ of the oscillator.} \textbf{a.} We use several protocols to independently estimate $\nth$: pi-pulse fidelity, Ramsey and Hahn-Echo. We perform these protocols as a function of the attenuation set on the room-temperature programmable attenuator. For the selected experiments, we simulate the protocol and find the best-fit $\nth$ which matches the experimental data. \textbf{b.} The total noise inserted into the fridge as a function of the attenuation is explicitly measured via a spectrum analyzer, since the attenuation set on the programmable attenuator does not agree the attenuation measured across it. This allows us to extrapolate the value of $\nth$ across all values of attenuation. \textbf{c.} We can independently estimate $\nth$, without requiring simulation or the attenuation-noise calibration data by measuring the characteristic function at different values of the attenuation. This provides an additional and independent calibration. \textbf{d.} Estimates of $\nth$ as a function of attenuation from all four protocols, which show consistent agreement with each other. This provides a reliable mapping between the two quantities. We use this data for all sensing experiments.}
    \label{fig:attenation_nth}
\end{figure}

In this section, we detail how we estimate the value of $\nth$ (the average thermal photon population) of the oscillator as a function of the attenuation set on the programmable attenuator (see Fig.~\ref{fig:wiring}). A rough estimate can be obtained by measuring the power of the noise generated at room temperature and estimating the attenuation of the transmission line connected to the oscillator. However, the value of the attenuation cannot be predicted easily within an error of several dB. This error would be too large to obtain a meaningful estimate of $\nth$. Therefore we instead run several protocols, all of which involve measuring the state of the qubit (see Fig.~\ref{fig:attenation_nth}). Based on the outcome of the qubit measurements, the value of $\nth$ can be inferred. To obtain a reliable estimate, we run several protocols, since each protocol requires a set of assumptions -- for instance, parameters of the device (see Table~\ref{table:system_parameters}) measured without noise injection. Together, they provide an accurate estimate of $\nth$, which is important since we benchmark our experimental protocol against theoretical baselines. We now detail each protocol:

\underline{\emph{Pi-pulse fidelity protocol}} -- One of the simplest experiments is to measure the state of the qubit after an application of a qubit rotation calibrated to implement a $\pi$ rotation. Here, we use a short Gaussian pulse with a total width of $4\sigma$ and a duration of $100 \rm ns$. Due to the large frequency bandwidth, this pulse is largely unselective on the state of the oscillator. However, this assumption breaks down at the low end of the attenuation range (which corresponds to the high end of $\nth$). Therefore, this technique is most sensitive in this regime. The left panel of Fig.~\ref{fig:attenation_nth}a plots the experimental readout fidelity as a function of the attenuation. When the attenuation is large, the readout fidelity is independent of $\nth$. However, as attenuation decreases, we first see the fidelity of the readout conditioned on the excited state decreasing. Since the readout fidelity conditioned on ground is stable, this indicates that the reduction in contrast arises from the pulse no longer producing a perfect $\pi$ rotation. We corroborate this by choosing different durations of the pulse. At longer durations, corresponding to the outcome of the qubit due to the pulse becoming more sensitive to the state of the oscillator, the excited-state fidelity drops at larger values of attenuation. At the lowest values of attenuation, the readout fidelity conditioned on the ground state also drops. We attribute this to higher-order effects between the oscillator and the readout resonator. To obtain the most accurate results, we consider the values at the dashed lines, corresponding to attenuation values of $14$, $16$ and $18$~dB on the programmable attenuator. For these values, the effect of readout degradation is low, while the sensitivity of the qubit rotation to attenuation is significant.

To estimate $\nth$, we simulate the qubit-frequency shifts caused by cross-Kerr coupling to the thermally occupied oscillator. We solve the equation of motion of the state of the qubit via numerical integration to obtain the probability of the qubit in the excited state at the end of the pulse. We average this over different frequency shifts caused by the different Fock state occupations of the oscillator, weighted by the corresponding overlap with the thermal density matrix. We assume that the oscillator does not experience any decoherence during the protocol. We sweep this as a function of $n_{\mathrm{th, sim}}$ to find the best-fit value which matches the experimental result, for each value of attenuation chosen.

\underline{\emph{Ramsey protocol}} -- We run the Ramsey protocol across all values of attenuation. When there is no additional noise, this experiment provides an estimate of T2 of the qubit. As $\nth$ increases, the qubit experiences a distribution in the shift of its frequency, due to the cross-Kerr interaction. This has two main effects. First, there is a shift in the frequency of the qubit, which results in an increase in the frequency of the oscillations of the measured qubit excitation probability with time (see middle panel of Fig.~\ref{fig:attenation_nth}a). Furthermore, due to the support of the oscillator state over a range of Fock states, there is a spread in the frequency of the qubit, effectively reducing the coherence time. This manifests as the oscillations decaying faster in time.

We simulate the full Lindblad master equation of this protocol using QuTiP~\cite{qutip5}. The simulation takes in the measured parameters of the qubit and oscillator coherence times and the cross-Kerr interaction strength, measured when no noise is added. Similar to before, we sweep $n_{\mathrm{th, sim}}$ to obtain the best-fit value. In Fig.~\ref{fig:attenation_nth}a (middle panel), we plot the simulation results (in solid), which agree closely with the experimental data (points with error bars) for select attenuation values. As before, we choose these values where the sensitivity of this protocol is largest to attenuation. This occurs for the higher range of attenuation values. At low attenuation values, the qubit is effectively decohered, without any meaningful dependence on $\nth$.

\underline{\emph{Hahn-Echo protocol}} -- This experiment is equivalent to the Ramsey protocol, but with a $\pi$-pulse inserted in between. Without additional noise, this protocol characterizes the T2e (T2 echo) of the qubit. As $\nth$ increases, the qubit excited state probability decays faster towards $0.5$. However, the echo makes the qubit more robust to $\nth$. Due to the high coherence of the oscillator mode, fluctuations of the oscillator are suppressed. In the ideal limit of infinite oscillator coherence time, the state of the oscillator, although thermal, is stationary. An echo perfectly cancels out the shift in the qubit frequency due to the cross-Kerr interaction. In this ideal limit, the qubit T2e is independent of $\nth$, allowing it to retain its quantum properties. This echo is the fundamental reason for the robustness of the protocols introduced in this work to the thermal state of the oscillator. However, due to the finite bandwidth and coherence time of the oscillator, sufficiently large values of $\nth$ reduce the coherence time of the qubit. This robustness enables us to use this protocol to characterize $\nth$ at lower values of attenuation.

As before, we simulate the full Lindblad master equation of this protocol using QuTiP. The dashed lines represent the best-fit results of the simulation, which agree well with the experimental data points. We notice this protocol to be the most robust to drifts of the system (which can occur during the timescale of the calibration data collection and protocol data collection). Therefore, in all the results presented, we use the calibration obtained from this protocol.

For these three experiments, we obtain the estimates of $\nth$ at three different values of attenuation. To obtain the estimate of $\nth$ over the full range of attenuation, we use the data of the noise spectrum, illustrated in Fig.~\ref{fig:attenation_nth}b as a function of the attenuation set. We measure the noise generated by the amplifier chain at the connection on top of the fridge (that is, just before the signal is about to enter the fridge) via a spectrum analyzer. With this, we are able to confirm that the noise is indeed broadband (spanning over several GHz in spectrum, much greater than the linewidth of the oscillator). This calibration is important because, as we observe, changing the attenuation by a certain amount does not result in the expected change in the noise power (mainly due to non-idealities of the programmable attenuator). However, we notice this mapping to be consistent (on a timescale of several months). Assuming that the attenuation provided by the transmission line connecting the top of the fridge to the device is independent of the signal sent (which is true to a high degree of confidence since all coherent pulses sent along this transmission line -- which are much higher in power -- do not show any observable deviations from a linear effect on the dynamics of the oscillator), we can use this map to convert an estimate of $\nth$ at one particular attenuation value to a map for all attenuation values. We use the three data points for each experiment to obtain an estimate of the mean value of $\nth$ and error in the estimate of $\nth$ for that protocol across the attenuation range. We also propagate errors from the error in the estimate of the characterization of the Hamiltonian itself. The only meaningful contribution from this characterization to the error bars is the estimate of the T1 time of the oscillator mode, for the Hahn-echo protocol.

\underline{\emph{Characteristic function protocol}} -- A potential yet common shortcoming of all the protocols detailed so far is that they rely on simulations to obtain an estimate of $\nth$. The simulations assume a mathematical form for the Lindblad master equation describing the dynamics of the quantum system. To circumvent this, we measure the characteristic function of the initial state of the oscillator. We do this by implementing the $\mathrm{ECD}(\beta)$ and sweeping $\beta$, sandwiched by $\pi/2$ pulses along the Pauli X and Y axes, following the procedure outlined in Ref.~\cite{eickbusch2022fast} (see Fig,~\ref{fig:attenation_nth}c)). This provides us with the real and imaginary part of the characteristic function $\chi(\beta) = \rm Tr[\rho D(\beta)]$. The interleaving of Pauli X and Y gates symmetrizes the readout error, providing a more unbiased estimate of $\chi(\beta)$. For a thermal state $\rho_{\rm th}$:
\begin{equation}
    \chi_{\rm th}(\beta) = e^{-(\nth + \frac{1}{2})|\beta|^2},
\end{equation}
that is, a Gaussian function. We sweep over values of attenuation and fit the measured characteristic function to a two-dimensional Gaussian function with the full-width at half-maximum a fit parameter. Based on the best-fit value, we can extract an estimate of $\nth$. Importantly, this can be done separately at each value of attenuation list, without requiring any simulation to find the dependence of the protocol to $\nth$. As seen by the plots of $\chi(\beta)$, we observe that it fits well to a Gaussian function, which corroborates our approximation that the system is effectively in thermal equilibrium with the bath. in Fig.~\ref{fig:attenation_nth}d, we plot the best-fit values of $\nth$ for certain values of the attenuation. The results generally agree well with the estimates of the other techniques. The discrepancy at small $\nth$ is due to the large error in the fit. At high values of $\nth$, the fidelity of the protocol is limited, which makes extracting useful information infeasible. However, for the broad range of $\nth$ where the results agree with those listed above provides additional confidence in the accuracy of the estimate of $\nth$.

\clearpage
\section{Baseline displacement sensing protocols}
\label{app:baseline}

In this section, we discuss several conventional displacement sensing protocols, and theoretically consider their sensitivity as a function of $\nth$ of the thermal photon number of the initial bosonic mode, for the tasks of single-quadrature and/or random-quadrature displacement sensing tasks.

\subsection{Homodyne and heterodyne detection}
\label{app:baseline:homodyne_heterodyne}

We derive the statistics of the measurement outcomes of either a homodyne or heterodyne measurement on a displaced thermal state with $\nth$ average thermal photon number. We begin by considering a single bosonic mode with quadrature operators:
\begin{equation}
    \hat{x}=\frac{\hat{a}+\hat{a}^\dagger}{\sqrt{2}},
    \qquad
    \hat{p}=\frac{\hat{a}-\hat{a}^\dagger}{i\sqrt{2}},
\end{equation}
which satisfy the canonical commutation relation $[\hat{x},\hat{p}]=i$. With this convention, the vacuum state has quadrature variances:
\begin{equation}
    \mathrm{Var}(\hat{x}) = \mathrm{Var}(\hat{p}) = \frac{1}{2}.
\end{equation}
A thermal state with mean occupation $\nth$ is given by
\begin{equation}
    \rho_{\mathrm{th}} = \sum_{n=0}^{\infty} \frac{\nth^n}{(\nth+1)^{n+1}} \ket{n}\bra{n},
\end{equation}
for which $\langle \hat{a}\rangle = \langle \hat{a}^{\dagger}\rangle = 0$ and $\langle \hat{a}^{\dagger}\hat{a}\rangle = \nth$, while $\langle \hat{a}^2\rangle = \langle (\hat{a}^{\dagger})^2\rangle = 0$. Consequently, the covariance matrix of the thermal state is
\begin{equation}
    V_{\mathrm{th}} = \left(\nth + \frac{1}{2} \right) I_2,
\end{equation}
where $I_2$ is the $2\times2$ identity matrix. When a homodyne measurement is performed (without loss of generality, we assume a measurement of the momentum quadrature), the probability distribution of the measurement outcome is a Gaussian distribution, for a sensed displacement of $D(\alpha_x + i\alpha_p)$:
\begin{equation}
    P_{\rm homodyne}(p|\alpha_p) =
    \frac{1}
    {\sqrt{2\pi\sigma_p^2}}
    \exp
    \left[
        -\frac{
        \left(
        p-\sqrt{2}\alpha_p
        \right)^2
        }
        {2\sigma_p^2}
    \right],
\end{equation}
where $\sigma_p^2 = \left(\nth + \frac{1}{2} \right)$. If instead a heterodyne measurement is performed, we obtain an estimate of both the position and momentum quadrature, at the expense of additional noise in the estimate.
\begin{align}
    P_{\rm heterodyne}(p|\alpha_p) &=
    \frac{1}
    {\sqrt{2\pi\sigma_p^2}}
    \exp
    \left[
        -\frac{
        \left(
        p-\sqrt{2}\alpha_p
        \right)^2
        }
        {2\sigma_p^2}
    \right], \nonumber \\
    P_{\rm heterodyne}(x|\alpha_x) &=
    \frac{1}
    {\sqrt{2\pi\sigma_x^2}}
    \exp
    \left[
        -\frac{
        \left(
        x-\sqrt{2}\alpha_x
        \right)^2
        }
        {2\sigma_x^2}
    \right],
\end{align}
where $\sigma_p^2 = \sigma_x^2 = \left(\nth + 1 \right)$. In the large $\nth$ regime, the difference in the variance of the homodyne and heterodyne measurement outcomes are small, since the effect of vacuum noise introduced by an ideal measurement is negligible.

\subsection{Single-mode squeezing and homodyne detection}
\label{app:baseline:single_mode_squeezing}

We now consider the situation where single-mode squeezing is allowed on the sensor before sensing. The squeezing operation is defined as:
\begin{equation}
    S(r) = \exp\left[ -\frac{r}{2} \left(\hat{a}^2 - (\hat{a}^{\dagger})^2 \right) \right],
\end{equation}
which squeezes the $p$ quadrature and anti-squeezes the $x$ quadrature. In phase space, the corresponding matrix is
\begin{equation}
    S =
    \begin{pmatrix}
        e^{r} & 0 \\
        0 & e^{-r}
    \end{pmatrix}.
\end{equation}
The covariance matrix transforms according to $V \rightarrow SVS^{T}$ yielding
\begin{equation}
    V_{\mathrm{sq}} = \left(\nth + \frac{1}{2} \right)
    \begin{pmatrix}
        e^{2r} & 0\\
        0 & e^{-2r}
    \end{pmatrix}.
\end{equation}
A homodyne measurement is a natural choice for the measurement along the low-noise quadrature. The corresponding probability distribution is:
\begin{equation}
    P(p|\alpha_p) =
    \frac{1}
    {\sqrt{2\pi\sigma_p^2}}
    \exp
    \left[
        -\frac{
        \left(
        p-\sqrt{2}\alpha_p
        \right)^2
        }
        {2\sigma_p^2}
    \right],
\end{equation}
where $\sigma_p^2 = \left(\nth + \frac{1}{2} \right) e^{-2r}$. The classical Fisher information associated with estimating $\alpha_p$ is (using the standard result for the Fisher information of a Gaussian distribution):
\begin{equation}
    F(\alpha_p) = \frac{2}{\sigma_p^2} = \frac{2}{\nth + 1/2} 10^{\xi_p/10},
\end{equation}
where in the second expression we express the squeezing in decibels: $e^{-2r} = 10^{-\xi_p/10}$. This expression illustrates the competing effects of thermal noise and squeezing. Thermal occupation increases the quadrature variance linearly with $\nth$, thereby reducing the Fisher information, while squeezing exponentially suppresses the variance of the measured quadrature and correspondingly enhances the achievable sensitivity. For more details, see Appendix~\ref{app:bounds}.

\subsection{SU(2) interferometry and homodyne detection}
\label{app:baseline:two_mode_squeezing}

SU(2) interferometry is an efficient sensing protocol which produces an estimate of both components of the displacement. In the ideal scenario (which we compare to), the noise on the estimate is determined by $\nth$ and the amount of two-mode squeezing~\cite{braunstein_dense_2000}. This protocol consists of an ancilla bosonic mode $\hat{b}$, which (like our setup of an ancilla qubit) is assumed to be in the ground (vacuum) state $\ket{0}$, while the sensing mode $\hat{a}$ is described by a thermal density matrix. The protocol begins with two-mode squeezing to entangle the two bosonic modes. After sensing, a beam splitter operation is applied. In Appendix~\ref{app:baseline:su11}, we consider a related protocol where instead, the inverse two-mode squeezing operation is applied~\cite{yurke19862}. As we discuss in that section, while these two protocols have similar sensitivity in the $\nth = 0$ limit, they fundamentally differ in their noise robustness at finite $\nth$. 

The covariance matrix of the two-mode input is:
\begin{equation}
    V_\mathrm{in}
    =
    \begin{pmatrix}
    \nth+\frac{1}{2} & 0 & 0 & 0\\
    0 & \nth+\frac{1}{2} & 0 & 0\\
    0 & 0 & \frac{1}{2} & 0\\
    0 & 0 & 0 & \frac{1}{2}
    \end{pmatrix}.
\end{equation}
Both modes initially have zero first moments. We next apply a two-mode-squeezing operation, with $r$ representing the squeezing strength:
\begin{equation}
    S_2(r) = \exp\left[r \left(\hat{a}^{\dagger}\hat{b}^{\dagger} - \hat{a}\hat{b}\right)\right].
\end{equation}
In phase space, the corresponding matrix is:
\begin{equation}
    S_2(r) =
    \begin{pmatrix}
    \cosh r & 0 & \sinh r & 0\\
    0 & \cosh r & 0 & -\sinh r\\
    \sinh r & 0 & \cosh r & 0\\
    0 & -\sinh r & 0 & \cosh r
    \end{pmatrix}.
\end{equation}
Since the Hamiltonian associated with this unitary is quadratic in the creation and annihilation operators, this results in a transformation to the covariance matrix:
\begin{equation}
    V_\mathrm{TMS} = S_2V_\mathrm{in}S_2^{T},
\end{equation}
which results in:
\begin{equation}
    V_{\mathrm{TMS}} =
    \begin{pmatrix}
    A & 0 & C & 0\\
    0 & A & 0 & -C\\
    C & 0 & B & 0\\
    0 & -C & 0 & B
    \end{pmatrix},
\end{equation}
where
\begin{align}
    A &= \left(\nth+\frac{1}{2}\right)\cosh^{2}r + \frac{1}{2}\sinh^{2}r, \\
    B &= \left(\nth+\frac{1}{2}\right)\sinh^{2}r + \frac{1}{2}\cosh^{2}r, \\
    C &= \left(\nth+1\right) \sinh r\cosh r.
\end{align}
The positive correlation between the position quadratures and the negative correlation between the momentum quadratures motivate the introduction of the EPR quadratures:
\begin{equation}
    \hat{x}_- = \hat{x}_a-\hat{x}_b,
    \qquad
    \hat{p}_+ = \hat{p}_a+\hat{p}_b.
\end{equation}
Importantly, these two observables commute:
\begin{equation}
    [\hat{x}_-,\hat{p}_+] = [\hat{x}_a,\hat{p}_a] - [\hat{x}_b,\hat{p}_b] = 0.
\end{equation}
They can therefore be measured simultaneously. The covariance matrix of the EPR quadratures is:
\begin{equation}
V_{\mathrm{EPR}} =
\begin{pmatrix}
    A+B-2C & 0\\
    0 & A+B-2C
\end{pmatrix}.
\end{equation}
Since $A+B-2C = \left(\nth+1\right) \left( \cosh r-\sinh r \right)^2 = \left(\nth+1\right)e^{-2r}$, we can simplify the covariance matrix to obtain:
\begin{equation}
    V_{\mathrm{EPR}} = \left(\nth+1\right)e^{-2r}I_2,
\end{equation}
where $I_2$ is the $2\times2$ identity matrix. Therefore, the noise of the two modes are independent. To obtain the the variance in the estimate of the components of the displacements, we need to consider how these quadratures are related to the displacement:
\begin{equation}
    \langle\hat{x_-}\rangle = \sqrt{2}\alpha_x,
    \qquad
    \langle\hat{p_+}\rangle = \sqrt{2}\alpha_p.
\end{equation}
A simultaneous measurement of the two commuting EPR quadratures therefore produces two random variables ($x_-$) and ($p_+$), each with independent probability distributions (since they are uncorrelated):
\begin{align}
    P(x_-|\alpha_x)
    &=
    \frac{1}{\sqrt{2\pi\sigma_{\mathrm{EPR}}^{2}}}
    \exp
    \left[
    -\frac{
    \left(x_--\sqrt{2}\alpha_x\right)^2
    }
    {2\sigma_{\mathrm{EPR}}^{2}}
    \right],
    \\
    P(p_+|\alpha_p)
    &=
    \frac{1}{\sqrt{2\pi\sigma_{\mathrm{EPR}}^{2}}}
    \exp
    \left[
    -\frac{
    \left(p_+-\sqrt{2}\alpha_p\right)^2
    }
    {2\sigma_{\mathrm{EPR}}^{2}}
    \right].
\end{align}
Therefore, in terms of the estimate of the displacement components the variance of the corresponding Gaussian distributions is (and in terms of dB of squeezing $e^{-2r} =10^{-\xi/10}$):
\begin{equation}
    \mathrm{Var}(\widehat{\alpha}_x)
    =
    \mathrm{Var}(\widehat{\alpha}_p)
    =
    \frac{\nth+1}{2}
    10^{-\xi/10}
\end{equation}
Therefore, the variance increases with $\nth$ while reduces with amount of two-mode squeezing. This is due to the fact that the beam splitter operation is not optimal in canceling the thermal noise introduced by the initial state of the state. Indeed, the optimal protocol will involve an unbalanced beam splitter unitary (which nevertheless will have reduced sensitivity). In Appendix~\ref{app:baseline:su11}, we consider, in theory, SU(1,1) interferometry -- which is an example of a protocol involving two-mode squeezing which is robust to $\nth$ in the ideal limit.

\subsection{Single-photon detection}
\label{app:baseline:single_photon_detection}

We consider a single-photon detector (SPD) as a benchmark for estimating the intensity of a small, randomly orientated displacement fluctuation. The SPD protocol measures in the photon-number basis. The probability per sensing round (proportional to the rate) of detecting a photon is directly proportional to the intensity of the signal. Since the response of this protocol is insensitive to the axis of the displacement, this protocol can also equivalently estimate the intensity for the scenario where the phase of the random displacement fluctuates from shot-to-shot. As a concrete example, consider the implementation of this protocol in superconducting circuits. A transmon qubit can act as an efficient single-photon detector~\cite{dixit2021searching}. The protocol begins in $\ket{0,g}$, sensing a displacement $D(\alpha)$, applying an operator $M$ and measuring the qubit in the computational basis. The expectation is:
\begin{equation}
    \langle \sigma_z \rangle = \bra{0,g} D(\alpha)^\dagger M^\dagger \sigma_z M D(\alpha) \ket{0,g}.
\end{equation}
To motivate why measuring in the single-photon basis corresponds to estimating the intensity, consider the Taylor expansion of the displacement operator for weak signals:
\begin{equation}
    D(\alpha) \approx I + (\alpha \hat{a}^\dagger - \alpha^*\hat{a}).    
\end{equation}
We then average over the random phase of the displacement $\alpha$. Therefore, only terms which do not have the phase survive,
\begin{align}
    \langle \sigma_z \rangle &= |\alpha|^2\left( \bra{0,g} \hat{a} M^\dagger \sigma_z M \hat{a}^\dagger \ket{0,g} +  \bra{0,g} \hat{a}^\dagger M^\dagger \sigma_z M \hat{a} \ket{0,g}\right) \\ \nonumber
    &= |\alpha|^2\left( \bra{1,g} M^\dagger \sigma_z M \ket{1,g} \right).
\end{align}
Therefore, to maximize this, $M$ should detect in the single-photon basis, for instance, $\sigma_x \ket{1}\bra{1}$. This can be implemented with a Fock-selective $\pi$ pulse on the qubit, or a parity measurement. Such protocols are efficiently implementable with current hardware with superconducting circuits and have been experimentally demonstrated for this task with applications in dark-matter detection~\cite{dixit2021searching}. 

An experimental implementation of this protocol can be characterized by two unitless parameters: $P_\mathrm{DC}$ dark-count probability and $\eta$ detection sensitivity. The dark-count probability is the probability of measuring a click in the absence of a signal. This can arise, for instance, when the qubit readout fidelity is not $100\%$, therefore incorrectly flagging a ground state as an excited state. $\eta$ is the sensitivity to the intensity of the signal. It's value can become degraded by experimental imperfections. In the earlier example of using a transmon, this can arise due to imperfect fidelity in the parity operation. From the earlier derivation, we can notice that, in the ideal limit, the dark-count probability and detection sensitivity for the single-photon detector are:
\begin{equation}
    P_\mathrm{DC, SPD}=0, \qquad \eta_\mathrm{DC, SPD}=1.
\end{equation}

The single-photon detection scheme outperforms Gaussian protocols such as homodyne and heterodyne measurements since these Gaussian protocols experience vacuum noise. The single-photon detection scheme evades the detrimental effects of vacuum noise by measuring in the photon basis. Furthermore, the measurements of the Gaussian protocols directly estimate the mean of the displacement, requiring the intensity to be obtained in postprocessing. Computing the intensity is another reason of sensitivity degradation for these Gaussian protocol (due to the propagation of errors).

However, the SPD (like the Gaussian protocols) protocol suffers from the thermal noise in the oscillator. This can be directly understood by considering the situation of no displacement. The thermal state of the oscillator is itself populated with photons, which will be detected, indistinguishable with photons associated with a displacement. Therefore, this will increase the dark-count probability. Moreover, since the probability the initial state to contain no photons is small, its detection sensitivity is also compromised. To analyze this, first consider a thermal state with $\nth$ average photons represented in the Fock basis,
\begin{equation}
    \rho_{\nth} = \sum_{n=0}^{\infty} \frac{\nth^n}{(1+\nth)^{n+1}} \ket{n}\bra{n}.
\end{equation}
For an ideal SPD, the no-click probability after a displacement is the vacuum population of the displaced thermal state,
\begin{equation}
    p_0(\alpha) = \langle 0|D(\alpha)\rho_{\nth}D^\dagger(\alpha)|0\rangle =
    \frac{1}{1+\nth} \exp\left[-\frac{|\alpha|^2}{1+\nth}\right].
\end{equation}
Hence the probability to detect a click $p_1(\alpha) = 1 - p_0(\alpha)$ for $|\alpha|^2\ll1$ is (here we are assuming the single-photon detector produces a click for all events containing at least a single photon)
\begin{equation}
    p_1(\alpha) \simeq \frac{\nth}{1+\nth} + \frac{|\alpha|^2}{(1+\nth)^2}.
\end{equation}
From this, we can read off the dark count and detection sensitivity:
\begin{equation}
    P_\mathrm{DC, SPD}=\frac{\nth}{1+\nth}, \qquad \eta_\mathrm{DC, SPD}=\frac{1}{(1+\nth)^2}.
\end{equation}
This gives the resulting Fisher information:
\begin{equation}
    F = \frac{1}{\nth(\nth + 1)^2}.
\end{equation}
Thus, even for an ideal detector, thermal occupation both produces a background click probability and reduces the sensitivity to a weak displacement.

\subsection{Photon-number resolving detection}
\label{app:baseline:photon_number_resolving}

A more sophisticated extension of the single-photon detection scheme is to resolve all photon numbers emitted from the bosonic mode. Such a detector, known as photon-number resolving detector, can obtain a much larger sensitivity than the single-photon detector. This protocol is the optimal measurement for intensity estimation for a random displacement channel, since the effect of this channel is diagonal in the Fock basis. Similar to the single-photon detection, we can compute the probability of occupation on each Fock state $n$.

\begin{equation}
 p_n(\alpha)=p_n(0)+|\alpha|^2\left(np_{n-1}(0)+(n+1)p_{n+1}(0)-(2n+1)p_n(0)\right),
\end{equation}
with the first term in brackets absent for $n=0$. Using the thermal ratios of adjacent probabilities,
\begin{equation}
 p_n(\alpha)=p_n(0)\left(1+ |\alpha|^2 \frac{n-\nth}{\nth(\nth+1)}\right).
\end{equation}
The Fisher information of the resulting multinomial distribution can be analytically computed to obtain:
\begin{equation}
    F = \frac{1}{\nth(\nth + 1)}.
\end{equation}
This scales much better than single-photon detection in the large $\nth$ limit. However, in the large $\nth$ limit, the Fisher information obtained by heterodyne measurement approaches the performance of photon-number resolving detection. This intuitively makes sense: at large $\nth$ noise in the signal, the effect of the additional vacuum noise introduced by heterodyne measurement is negligible.

\newpage
\section{Bounds on conventional strategies with Gaussian single mode probe states}
\label{app:bounds}

In this section, we provide bounds on the conventional strategy of squeezing the initial thermal state before sensing. We show that thermal noise reduces the effective sensitivity of such protocols, requiring larger values of squeezing to maintain sensitivity, even with access to arbitrary quantum measurements after sensing and classical processing between samples.

\subsection{Single-quadrature displacement estimation}

We prove a Fisher-information upper bound for energy-constrained sensing of known-quadrature displacements with a thermal initial state~\cite{kannan2026exponential}. We restrict preparation of the sensing mode to single-mode Gaussian unitaries, but allow arbitrary measurements and classical adaptivity across experiments. In each experiment, we are provided a sensor prepared in a thermal initial state with occupation $n_{\rm th}$, with $\rho_{\mathrm{th}}=\ket{0}\bra{0}$ when $n_{\mathrm{th}}=0$. The thermal state has zero first moment and covariance matrix
$V_{\mathrm{th}}=\nu I_2$, where
$\nu:=n_{\mathrm{th}}+\tfrac12$. Each experiment supplies us query access to an unknown displacement $D(i\alpha_p)$ along the $\hat{p}$ quadrature, and the same unknown parameter $\alpha_p$ is sensed in every experiment. First we formally define the class of protocols for which our Fisher information upper bound holds. 

\begin{definition}[Finite-energy Gaussian-prep protocol]
\label{def:thermal_gaussian_protocol}
An $N$-experiment Gaussian-prep protocol with thermal occupation
$n_{\mathrm{th}}$ and energy constraint $E\geq n_{\mathrm{th}}$ allows:
\begin{enumerate}[label=\arabic*.]
    \item
    In experiment $j$, preparation of a fresh thermal sensing mode, followed by
    any single-mode Gaussian unitary $U_{j}$ which may depend on previous experiments. 
    \item
    One application of $\mathcal E_{\alpha_p}$ to the state \begin{equation}
        \rho_{j,h}
        =
        U_{j,h}\rho_{\mathrm{th}}U_{j,h}^\dagger,
        \label{eq:conditional_probe}
    \end{equation}
    followed by \textit{any} POVM. 
    \item
    Arbitrary classical adaptivity
    between experiments. No quantum system is retained between experiments.
    \item
    A mean-photon-number constraint immediately before each channel use,
    \begin{equation}
        \operatorname{Tr}(\rho_{j,h}\hat n)\leq E \ ,
        \label{eq:energy_constraint}
    \end{equation}
    in every experiment.
\end{enumerate}
\end{definition}

The restriction of the initial preparation operation to single-mode unitaries is physically important, as it prevents the protocol from circumventing the thermal state altogether by transferring the state onto a vacuum ancilla using a beamsplitter (or more unphysically, discarding the initial state and replacing it with a vacuum, which is still a Gaussian channel). However, note that the above class is very strong: arbitrarily high-energy non-Gaussian measurements are allowed after the sensing period, and the energy constraint need only apply to the initial state preparation. We now prove an upper bound on the Fisher information of any protocol in the Gaussian-prep class.

\begin{theorem}
\label{thm:thermal_gaussian_fisher}
For $E\geq n_{\mathrm{th}}\geq 0$, every $N$-experiment protocol in
Definition~\ref{def:thermal_gaussian_protocol} satisfies
\begin{equation}
    \mathcal F_{\mathcal P}^{(N)}(\alpha_p)
    \leq
    N\,\mathcal F_{\mathrm G}(E,n_{\mathrm{th}}),
    \qquad
    \mathcal F_{\mathrm G}(E,n_{\mathrm{th}})
    :=
    \frac{
        4\left(
            \sqrt{E-n_{\mathrm{th}}}
            +
            \sqrt{E+n_{\mathrm{th}}+1}
        \right)^2
    }{(2n_{\mathrm{th}}+1)^2}.
    \label{eq:optimal_gaussian_fisher}
\end{equation}
Equality is attained by independent repetitions of a centered thermal
probe squeezed along $\hat p$, followed by ideal $\hat p$ homodyne
measurement.
\end{theorem}

\begin{proof}
We first bound the information obtained in a single experiment,
conditional on any preceding classical history. We then sum these
conditional bounds over the adaptive protocol. Suppose that a previous classical transcript of measurements has been obtained, and that the following protocols can be chosen based on these measurements; this adaptivity does not change the outcome. Write
$\rho=U\rho_{\mathrm{th}}U^\dagger$ for the sensing input and
$\rho_{\alpha_p}=D(i\alpha_p)\rho D(i\alpha_p)^\dagger$ for the channel
output. Any ancillary systems and quantum processing used only after
sensing can be absorbed into a POVM on $\rho_{\alpha_p}$. We therefore
begin with an arbitrary POVM $\{M_y\}$ and its outcome distribution
$p_{\alpha_p}(y)=\operatorname{Tr}(M_y\rho_{\alpha_p})$. Let $L_{\alpha_p}$ be a symmetric logarithmic derivative, so that
\begin{equation}
    \partial_{\alpha_p}\rho_{\alpha_p}
    =
    \frac12
    \left(
        L_{\alpha_p}\rho_{\alpha_p}
        +
        \rho_{\alpha_p}L_{\alpha_p}
    \right),
    \qquad
    \mathcal F_Q(\rho_{\alpha_p})
    =
    \operatorname{Tr}(\rho_{\alpha_p}L_{\alpha_p}^2).
    \label{eq:sld_definition}
\end{equation}
The derivative of the outcome probability is
$\partial_{\alpha_p}p_{\alpha_p}(y)
=\operatorname{Re}\operatorname{Tr}
(M_yL_{\alpha_p}\rho_{\alpha_p})$.
Cauchy--Schwarz gives
\begin{equation}
    \left|\partial_{\alpha_p}p_{\alpha_p}(y)\right|^2
    \leq
    p_{\alpha_p}(y)\,
    \operatorname{Tr}
    \left(
        M_yL_{\alpha_p}\rho_{\alpha_p}L_{\alpha_p}
    \right).
    \label{eq:measurement_cauchy_schwarz}
\end{equation}
Dividing by $p_{\alpha_p}(y)$ and summing over outcomes therefore yields
\begin{equation}
    \mathcal F_{\{M_y\}}(\alpha_p)
    \leq
    \sum_y
    \operatorname{Tr}
    \left(
        M_yL_{\alpha_p}\rho_{\alpha_p}L_{\alpha_p}
    \right)
    =
    \mathcal F_Q(\rho_{\alpha_p}).
    \label{eq:classical_quantum_fisher}
\end{equation}

We next evaluate the quantum Fisher information. Let $G=\sqrt{2}\hat x$ be the displacement generator. Conjugating the
entire encoded family by $U^\dagger$ replaces $\rho$ by
$\rho_{\mathrm{th}}$ and $G$ by $\widetilde G=U^\dagger G U$.
Because $U$ is a single-mode Gaussian unitary, there are real
$u,v,c$ such that
\begin{equation}
    \widetilde G
    =
    \sqrt{2}(u\hat x+v\hat p)+cI
    =
    (u-iv)\hat a+(u+iv)\hat a^\dagger+cI.
    \label{eq:transformed_generator}
\end{equation}
The scalar term does not affect the encoded state. The remaining terms
connect only neighboring Fock levels, with
\begin{equation}
    \left|
        \bra{m}\widetilde G\ket{m+1}
    \right|^2
    =
    (u^2+v^2)(m+1).
    \label{eq:generator_matrix_elements}
\end{equation}
Write the thermal eigenvalues as
$\lambda_m=(1-q)q^m$, where
$q=n_{\mathrm{th}}/(n_{\mathrm{th}}+1)$.
A well-known expression for the quantum Fisher information of a
unitary family gives
\begin{align}
    \mathcal F_Q(\rho_{\alpha_p})
    &=
    2
    \sum_{\substack{m,\ell\geq 0\\\lambda_m+\lambda_\ell>0}}
    \frac{(\lambda_m-\lambda_\ell)^2}
         {\lambda_m+\lambda_\ell}
    \left|
        \bra{m}\widetilde G\ket{\ell}
    \right|^2
    \nonumber\\
    &=
    4(u^2+v^2)
    \sum_{m=0}^{\infty}
    (m+1)
    \frac{(\lambda_m-\lambda_{m+1})^2}
         {\lambda_m+\lambda_{m+1}}.
    \label{eq:thermal_spectral_fisher}
\end{align}
Since $\lambda_{m+1}=q\lambda_m$,
\begin{equation}
    \frac{(\lambda_m-\lambda_{m+1})^2}
         {\lambda_m+\lambda_{m+1}}
    =
    \lambda_m\frac{(1-q)^2}{1+q}.
    \label{eq:thermal_eigenvalue_ratio}
\end{equation}
Using
$\sum_{m\geq 0}(m+1)\lambda_m=n_{\mathrm{th}}+1$ in
Eq.~\eqref{eq:thermal_spectral_fisher}, we obtain
\begin{equation}
    \mathcal F_Q(\rho_{\alpha_p})
    =
    4(u^2+v^2)
    \frac{(1-q)^2}{1+q}(n_{\mathrm{th}}+1)
    =
    \frac{4(u^2+v^2)}{2n_{\mathrm{th}}+1}.
    \label{eq:exact_thermal_fisher}
\end{equation}
At $n_{\mathrm{th}}=0$, only the $m=0$ term contributes, giving the
same expression. It remains to optimize Eq.~\eqref{eq:exact_thermal_fisher} under the
energy constraint. Let $\boldsymbol R=(\hat x,\hat p)^{\mathsf T}$,
and let $\boldsymbol m$ and $V$ denote the first moments and
symmetrized covariance matrix of $\rho$:
\begin{equation}
    m_k=\operatorname{Tr}(\rho R_k),
    \qquad
    V_{k\ell}
    =
    \frac12
    \operatorname{Tr}
    \left(
        \rho\{R_k-m_k,R_\ell-m_\ell\}
    \right).
    \label{eq:probe_covariance}
\end{equation}
The Gaussian unitary acts as
$U^\dagger\boldsymbol R U=S\boldsymbol R+\boldsymbol d$,
where $S$ is real and symplectic. In one mode, preservation of
$[\hat x,\hat p]=i$ implies $\det S=1$. Consequently,
\begin{equation}
    V=\nu SS^{\mathsf T},
    \qquad
    \det V=\nu^2,
    \qquad
    V_{xx}=\nu(u^2+v^2).
    \label{eq:thermal_covariance_constraints}
\end{equation}
Equation~\eqref{eq:exact_thermal_fisher} thus becomes
\begin{equation}
    \mathcal F_Q(\rho_{\alpha_p})
    =
    \frac{2V_{xx}}{\nu^2}.
    \label{eq:fisher_covariance}
\end{equation}
Therefore,
\begin{equation}
    \operatorname{Tr}(\rho\hat n)
    =
    \frac{\operatorname{Tr}V+\|\boldsymbol m\|^2-1}{2}
    \leq E,
    \qquad
    \operatorname{Tr}V\leq 2E+1.
    \label{eq:covariance_energy}
\end{equation}
In particular, a known displacement consumes energy through
$\|\boldsymbol m\|^2$ without increasing
Eq.~\eqref{eq:fisher_covariance}. Let $\lambda_+\geq\lambda_->0$ be the eigenvalues of $V$, and write
$T=\operatorname{Tr}V$. Since
$\lambda_+\lambda_-=\nu^2$,
\begin{equation}
    V_{xx}
    \leq
    \lambda_+
    =
    \frac{T+\sqrt{T^2-4\nu^2}}{2}
    \leq
    \frac{2E+1+\sqrt{(2E+1)^2-4\nu^2}}{2}.
    \label{eq:optimal_covariance}
\end{equation}
The last inequality uses $T\leq 2E+1$ and monotonicity of the
preceding expression for $T\geq 2\nu$.
Combining Eqs.~\eqref{eq:classical_quantum_fisher},
\eqref{eq:fisher_covariance}, and
\eqref{eq:optimal_covariance} yields
\begin{align}
    \mathcal F_{\{M_y\}}(\alpha_p)
    &\leq
    \frac{
        2E+1+\sqrt{(2E+1)^2-4\nu^2}
    }{\nu^2}
    \nonumber\\
    &=
    \frac{
        4\left(
            \sqrt{E-n_{\mathrm{th}}}
            +
            \sqrt{E+n_{\mathrm{th}}+1}
        \right)^2
    }{(2n_{\mathrm{th}}+1)^2}
    =
    \mathcal F_{\mathrm G}(E,n_{\mathrm{th}}).
    \label{eq:single_experiment_bound}
\end{align}
This holds for every preparation and every POVM permitted by the definition. We now extend the single-shot bound to an arbitrary adaptive sequence of measurements. Let $p_{j,\alpha_p}(y_j\mid y_{<j})$ be the conditional outcome density in experiment $j$. The transcript density factorizes as
\begin{equation}
    p_{\alpha_p}^{\mathcal P}(y_1,\ldots,y_N)
    =
    \prod_{j=1}^N
    p_{j,\alpha_p}(y_j\mid y_{<j}).
    \label{eq:adaptive_factorization}
\end{equation}
Define the conditional score
$s_j=\partial_{\alpha_p}
\log p_{j,\alpha_p}(Y_j\mid Y_{<j})$.
When taking this derivative, the history is held fixed, so the
selected preparation and POVM are fixed operations. Their indirect
dependence on $\alpha_p$ through earlier outcomes is already
accounted for by the probability of the history. Normalization of the conditional density then implies
\begin{equation}
    \mathbb E_{\alpha_p}[s_j\mid Y_{<j}]
    =
    \int
    \partial_{\alpha_p}
    p_{j,\alpha_p}(y_j\mid Y_{<j})\,dy_j
    =
    0.
    \label{eq:conditional_score_mean}
\end{equation}
For $i<j$, the score $s_i$ is determined by $Y_{<j}$. Therefore,
\begin{equation}
    \mathbb E_{\alpha_p}[s_i s_j]
    =
    \mathbb E_{\alpha_p}
    \left[
        s_i\,
        \mathbb E_{\alpha_p}[s_j\mid Y_{<j}]
    \right]
    =
    0.
    \label{eq:score_cross_terms}
\end{equation}
Writing $\mathcal F_j(\alpha_p\mid Y_{<j})$ for the conditional
Fisher information of experiment $j$, we obtain
\begin{align}
    \mathcal F_{\mathcal P}^{(N)}(\alpha_p)
    &=
    \mathbb E_{\alpha_p}
    \left[
        \left(\sum_{j=1}^N s_j\right)^2
    \right]
    \nonumber\\
    &=
    \sum_{j=1}^N
    \mathbb E_{\alpha_p}
    \left[
        \mathcal F_j(\alpha_p\mid Y_{<j})
    \right]
    \leq
    N\,\mathcal F_{\mathrm G}(E,n_{\mathrm{th}}).
    \label{eq:adaptive_fisher_bound}
\end{align}
Finally, we show that the bound is saturated by single-mode squeezed homodyne detection. Choose a centered
Gaussian unitary preparation with covariance
\begin{equation}
    V_r
    =
    \nu
    \begin{pmatrix}
        e^{2r} & 0\\
        0 & e^{-2r}
    \end{pmatrix},
    \qquad
    \sinh^2 r
    =
    \frac{E-n_{\mathrm{th}}}{2n_{\mathrm{th}}+1},
    \qquad r\geq 0.
    \label{eq:optimal_squeezed_probe}
\end{equation}
Its mean photon number is exactly
\begin{equation}
    \frac{\operatorname{Tr}V_r-1}{2}
    =
    n_{\mathrm{th}}
    +(2n_{\mathrm{th}}+1)\sinh^2 r
    =
    E.
    \label{eq:saturating_energy}
\end{equation}
After applying $D(i\alpha_p)$, ideal $\hat p$ homodyne measurement
has outcome
\begin{equation}
    Y\sim
    \mathcal N\!\left(
        \sqrt{2}\alpha_p,\,
        \nu e^{-2r}
    \right).
    \label{eq:optimal_homodyne_likelihood}
\end{equation}
Its Fisher information is
\begin{equation}
    \mathcal F_{\mathrm{hom}}(\alpha_p)
    =
    \frac{2}{\nu e^{-2r}}
    =
    \frac{4e^{2r}}{2n_{\mathrm{th}}+1}.
    \label{eq:optimal_homodyne_fisher}
\end{equation}
The choice of $r$ in Eq.~\eqref{eq:optimal_squeezed_probe} gives
\begin{equation}
    e^r
    =
    \frac{
        \sqrt{E-n_{\mathrm{th}}}
        +
        \sqrt{E+n_{\mathrm{th}}+1}
    }{\sqrt{2n_{\mathrm{th}}+1}},
    \label{eq:optimal_squeezing_identity}
\end{equation}
so $\mathcal F_{\mathrm{hom}}(\alpha_p)
=\mathcal F_{\mathrm G}(E,n_{\mathrm{th}})$.
Repeating this experiment independently $N$ times attains
Eq.~\eqref{eq:optimal_gaussian_fisher}.
\end{proof}

To express the result in terms of squeezing, let
$\xi_p=10\log_{10}(e^{2r})$ be the squeezing strength in decibels. The resulting photon budget is
\begin{equation}
    E_{\xi_p}(n_{\mathrm{th}})
    =
    n_{\mathrm{th}}
    +
    \frac{2n_{\mathrm{th}}+1}{4}
    \left(
        10^{\xi_p/10}
        +
        10^{-\xi_p/10}
        -
        2
    \right).
    \label{eq:decibel_energy}
\end{equation}
At this budget, Theorem~\ref{thm:thermal_gaussian_fisher} gives
\begin{equation}
    \frac{\mathcal F_{\mathcal P}^{(N)}(\alpha_p)}{N}
    \leq
    \mathcal F_{\mathrm G}
    \bigl(E_{\xi_p}(n_{\mathrm{th}}),n_{\mathrm{th}}\bigr)
    =
    2\frac{10^{\xi_p/10}}{n_{\mathrm{th}}+\tfrac12}.
    \label{eq:decibel_fisher_bound}
\end{equation}
Thus the ideal squeezed-homodyne curve is also the exact upper bound
for every protocol in Definition~\ref{def:thermal_gaussian_protocol}
at the corresponding energy budget. 

\subsection{Displacement intensity estimation}
\label{sec:random_quadrature_intensity}

We now consider estimation of the displacement intensity
$\lambda:=|\alpha|^2$ when the displacement phase is independently
uniform in each experiment and is not revealed to the protocol.
The signal channel is
\begin{equation}
    \mathcal E_\lambda(\rho)
    =
    \frac{1}{2\pi}\int_0^{2\pi}
    D(\sqrt{\lambda}e^{i\phi})\rho
    D(\sqrt{\lambda}e^{i\phi})^\dagger\,d\phi,
    \qquad \lambda\geq 0.
    \label{eq:intensity_channel}
\end{equation}
The same unknown intensity $\lambda$ is sensed in every experiment. We use the protocol class of Definition~\ref{def:thermal_gaussian_protocol}, with $\mathcal E_\lambda$ replacing the known-quadrature displacement channel. Thus each experiment starts with a fresh thermal state, permits only a single-mode Gaussian unitary before sensing, and allows an arbitrary POVM afterward. Preparation and measurement choices may depend on the preceding classical history. The pre-sensing mean photon number is at most $E$ in every experiment and for every history. Throughout this section, $n_{\mathrm{th}}>0$ is fixed and known. We bound the Fisher information around the point $\lambda=0$, taking the derivative from $\lambda\geq 0$:
\begin{equation}
    \mathcal F_{\mathcal P}^{(N)}(0)
    :=
    \mathbb E_0
    \left[
        \left(
            \left.
            \partial_\lambda
            \log p_\lambda^{\mathcal P}(\boldsymbol Y)
            \right|_{\lambda=0^+}
        \right)^2
    \right].
    \label{eq:intensity_transcript_fisher}
\end{equation}

\begin{theorem}[Gaussian-preparation Fisher information for intensity sensing]
\label{thm:thermal_intensity_fisher}
For $E\geq n_{\mathrm{th}}>0$, every $N$-experiment protocol described
above satisfies
\begin{equation}
    \mathcal F_{\mathcal P}^{(N)}(0)
    \leq
    N\,\mathcal F_{\mathrm{G,int}}(E,n_{\mathrm{th}}),
    \qquad
    \mathcal F_{\mathrm{G,int}}(E,n_{\mathrm{th}})
    :=
    \frac{
        2E(E+1)-n_{\mathrm{th}}(n_{\mathrm{th}}+1)+\tfrac12
    }{
        n_{\mathrm{th}}(n_{\mathrm{th}}+1)
        \left[n_{\mathrm{th}}(n_{\mathrm{th}}+1)+\tfrac12\right]
    }.
    \label{eq:optimal_intensity_fisher}
\end{equation}
Equality is attained locally at $\lambda=0$ by independent
repetitions of a centered, energy-saturating squeezed thermal probe
and a spectral measurement of its symmetric logarithmic derivative.
\end{theorem}

\begin{proof}
Fix an experiment and its preceding classical history. Write
$n:=n_{\mathrm{th}}$, $\nu:=n+\tfrac12$, and
$w:=n(n+1)$, the photon-number variance of the initial thermal state.

The channel in Eq.~\eqref{eq:intensity_channel} is displacement
covariant. Consequently, a known displacement in the preparation
can be undone at readout without changing the outcome information.
Removing it reduces the preparation energy. Rotational covariance
likewise allows us to absorb any preparation rotation into the
readout. It therefore suffices to consider the centered input
\begin{equation}
    \rho_r=S(r)\tau S(r)^\dagger,
    \qquad
    \tau:=\rho_{\mathrm{th}}(n),
    \qquad
    S(r):=
    \exp\!\left[\frac r2(\hat a^{\dagger 2}-\hat a^2)\right],
    \qquad r\geq 0.
    \label{eq:intensity_squeezed_input}
\end{equation}
Its covariance and mean photon number are
\begin{equation}
    V_r
    =
    \nu
    \begin{pmatrix}
        e^{2r}&0\\
        0&e^{-2r}
    \end{pmatrix},
    \qquad
    E_r
    =
    \nu\cosh(2r)-\frac12
    =
    n+(2n+1)\sinh^2r
    \leq E.
    \label{eq:intensity_probe_energy}
\end{equation}

Let $\rho_{r,\lambda}:=\mathcal E_\lambda(\rho_r)$. The measurement-independent inequality proved in Eq.~\eqref{eq:classical_quantum_fisher} gives $\mathcal F_{\{M_y\}}(0)\leq\mathcal F_Q(\rho_{r,\lambda})|_{\lambda=0}$ for every POVM. We next evaluate this quantum Fisher information exactly. Although $\rho_{r,\lambda}$ is generally non-Gaussian for $\lambda>0$, only its value and first derivative at zero enter this calculation.

Define $K_\phi:=e^{i\phi}\hat a^\dagger-e^{-i\phi}\hat a$, so that $D(\sqrt{\lambda}e^{i\phi})=e^{\sqrt{\lambda}K_\phi}$. The phase average removes the term linear in $\sqrt{\lambda}$. The second-order term gives
\begin{align}
    \left.
    \partial_\lambda\mathcal E_\lambda(\rho)
    \right|_{\lambda=0^+}
    &=
    \frac{1}{4\pi}\int_0^{2\pi}
    [K_\phi,[K_\phi,\rho]]\,d\phi
    \nonumber\\
    &=
    \hat a\rho\hat a^\dagger
    +\hat a^\dagger\rho\hat a
    -\frac12\{2\hat n+I,\rho\}.
    \label{eq:intensity_channel_derivative}
\end{align}
We express this derivative in the thermal eigenbasis by setting
\begin{equation}
    \dot\tau
    :=
    S(r)^\dagger
    \left.
    \partial_\lambda\rho_{r,\lambda}
    \right|_{\lambda=0^+}
    S(r).
    \label{eq:intensity_transformed_derivative}
\end{equation}
Using
$S(r)^\dagger\hat aS(r)=\hat a\cosh r+\hat a^\dagger\sinh r$
in Eq.~\eqref{eq:intensity_channel_derivative}, we obtain
\begin{align}
    \dot\tau
    &=
    \cosh(2r)
    \left(
        \hat a\tau\hat a^\dagger
        +\hat a^\dagger\tau\hat a
        -\frac12\{2\hat n+I,\tau\}
    \right)
    \nonumber\\
    &\quad+
    \sinh(2r)
    \left(
        \hat a\tau\hat a
        +\hat a^\dagger\tau\hat a^\dagger
        -\frac12\{\hat a^2+\hat a^{\dagger 2},\tau\}
    \right).
    \label{eq:intensity_derivative_expanded}
\end{align}
The first line is diagonal in the Fock basis, while the second line connects only levels differing by two. Write the thermal eigenvalues as $t_m=(1-q)q^m$, where $q=n/(n+1)$. The diagonal entries of Eq.~\eqref{eq:intensity_derivative_expanded} are
\begin{align}
    \dot\tau_{mm}
    &=
    \cosh(2r)
    \left[
        (m+1)t_{m+1}+mt_{m-1}-(2m+1)t_m
    \right]
    \nonumber\\
    &=
    \cosh(2r)\,t_m\,\frac{m-n}{w},
    \label{eq:intensity_diagonal_derivative}
\end{align}
where the term $mt_{m-1}$ vanishes at $m=0$. The off-diagonal entries are
\begin{align}
    \dot\tau_{m,m+2}
    &=
    \sinh(2r)\sqrt{(m+1)(m+2)}
    \left[
        t_{m+1}-\frac{t_m+t_{m+2}}2
    \right]
    \nonumber\\
    &=
    -\frac{\sinh(2r)}{4\nu}
    (t_m-t_{m+2})\sqrt{(m+1)(m+2)}.
    \label{eq:intensity_off_diagonal_derivative}
\end{align}
Here we used $(1-q)/(1+q)=1/(2\nu)$. All remaining entries vanish, apart from the Hermitian conjugates of those in Eq.~\eqref{eq:intensity_off_diagonal_derivative}. Since $n>0$, every $t_m$ is positive. Solving the symmetric logarithmic derivative equation in this basis gives $(\widetilde L_0)_{m\ell}=2\dot\tau_{m\ell}/(t_m+t_\ell)$. Consequently,
\begin{equation}
    \left.\mathcal F_Q(\rho_{r,\lambda})\right|_{\lambda=0}
    =
    2\sum_{m,\ell\geq 0}
    \frac{|\dot\tau_{m\ell}|^2}{t_m+t_\ell}.
    \label{eq:intensity_spectral_fisher}
\end{equation}
Substituting the diagonal and off-diagonal entries yields
\begin{align}
    \left.\mathcal F_Q(\rho_{r,\lambda})\right|_{\lambda=0}
    &=
    \frac{\cosh^2(2r)}{w^2}
    \sum_{m=0}^{\infty}t_m(m-n)^2
    \nonumber\\
    &\quad+
    \frac{\sinh^2(2r)}{4\nu^2}
    \sum_{m=0}^{\infty}
    (m+1)(m+2)
    \frac{(t_m-t_{m+2})^2}{t_m+t_{m+2}}.
    \label{eq:intensity_fisher_sums}
\end{align}
The first sum is the thermal number variance $w$. For the second sum, $t_{m+2}=q^2t_m$ gives
\begin{align}
    \sum_{m=0}^{\infty}
    (m+1)(m+2)
    \frac{(t_m-t_{m+2})^2}{t_m+t_{m+2}}
    &=
    \frac{(1-q^2)^2}{1+q^2}
    \sum_{m=0}^{\infty}(m+1)(m+2)t_m
    \nonumber\\
    &=
    \frac{2(n+1)^2(1-q^2)^2}{1+q^2}
    =
    \frac{4\nu^2}{w+\tfrac12}.
    \label{eq:intensity_off_diagonal_sum}
\end{align}
We therefore obtain the exact expression for quantum Fisher information in one experiment,
\begin{equation}
    \left.\mathcal F_Q(\rho_{r,\lambda})\right|_{\lambda=0}
    =
    \frac{\cosh^2(2r)}{w}
    +
    \frac{\sinh^2(2r)}{w+\tfrac12}.
    \label{eq:intensity_exact_probe_fisher}
\end{equation}
It remains to impose the energy constraint. Using $\nu\cosh(2r)=E_r+\tfrac12$ and $\nu^2=w+\tfrac14$ in Eq.~\eqref{eq:intensity_exact_probe_fisher} gives
\begin{align}
    \mathcal F_{\{M_y\}}(0)
    &\leq
    \frac{2E_r(E_r+1)-w+\tfrac12}
         {w(w+\tfrac12)}
    \nonumber\\
    &\leq
    \frac{2E(E+1)-w+\tfrac12}
         {w(w+\tfrac12)}
    =
    \mathcal F_{\mathrm{G,int}}(E,n).
    \label{eq:intensity_one_round_bound}
\end{align}
This bound holds for every preparation and POVM selected at a fixed classical history. The adaptive Fisher-information chain rule established in Eq.~\eqref{eq:adaptive_fisher_bound} applies with $\lambda$ as the parameter and with right derivatives at zero. Hence
\begin{equation}
    \mathcal F_{\mathcal P}^{(N)}(0)
    =
    \sum_{j=1}^N
    \mathbb E_0
    \left[
        \mathcal F_j(0\mid Y_{<j})
    \right]
    \leq
    N\,\mathcal F_{\mathrm{G,int}}(E,n).
    \label{eq:intensity_adaptive_bound}
\end{equation}
Finally, choose the centered squeezed thermal input with $r= \operatorname{arsinh}\sqrt{\frac{E-n}{2n+1}}$. Its energy is exactly $E$, so its quantum Fisher information equals the right-hand side of Eq.~\eqref{eq:intensity_one_round_bound}. The matrix elements above give its symmetric logarithmic derivative explicitly:
\begin{equation}
    L_0=S(r)\widetilde L_0S(r)^\dagger,
    \qquad
    \widetilde L_0
    =
    \frac{\cosh(2r)}{w}(\hat n-nI)
    -
    \frac{\sinh(2r)}{2(w+\tfrac12)}
    (\hat a^2+\hat a^{\dagger 2}).
    \label{eq:intensity_optimal_sld}
\end{equation}
An SLD basis (in the diagonalizing basis of $L_0$) attains its quantum Fisher information at $\lambda=0$. This measurement depends only on the known preparation parameters $n$ and $r$, and is permitted by the arbitrary-POVM readout assumption. Independent repetitions therefore attain Eq.~\eqref{eq:optimal_intensity_fisher}.
\end{proof}

The optimal SLD measurement appearing in Theorem~\ref{thm:thermal_intensity_fisher} has a simple physical implementation. Recall from Eq.~\eqref{eq:intensity_optimal_sld} that, in the frame where the preparation squeezing has been undone,
\begin{equation}
    \widetilde L_0
    =
    A(\hat n-nI)-B(\hat a^2+\hat a^{\dagger 2}),
    \qquad
    A:=\frac{\cosh(2r)}{w},
    \qquad
    B:=\frac{\sinh(2r)}{2(w+\tfrac12)}.
    \label{eq:intensity_sld_AB}
\end{equation}
This is a quadratic bosonic observable and can itself be diagonalized by a single-mode squeezing operation. Let
\begin{equation}
    \tanh(2s_*)
    =
    \frac{2B}{A}
    =
    \frac{w}{w+\tfrac12}\tanh(2r).
    \label{eq:optimal_measurement_squeezing}
\end{equation}
Since $w/(w+\tfrac12)<1$, this uniquely defines a finite $s_*\geq 0$. Using the identities
\begin{align}
    &S(s)^\dagger \hat n S(s)
    =
    \cosh(2s)\hat n
    +\frac12\sinh(2s)(\hat a^2+\hat a^{\dagger 2})
    +\sinh^2s,
    \\
    &S(s)^\dagger(\hat a^2+\hat a^{\dagger 2})S(s)
    =
    \cosh(2s)(\hat a^2+\hat a^{\dagger 2})
    +\sinh(2s)(2\hat n+I),
\end{align}
the choice in Eq.~\eqref{eq:optimal_measurement_squeezing} cancels the terms proportional to $\hat a^2+\hat a^{\dagger 2}$ and gives
\begin{equation}
    S(s_*)^\dagger \widetilde L_0 S(s_*)
    =
    \sqrt{A^2-4B^2}\,\hat n+cI
    \label{eq:sld_diagonalized}
\end{equation}
for an irrelevant constant $c$. Hence the eigenbasis of $\widetilde L_0$ is the squeezed Fock basis $\{S(s_*)\ket{m}\}_{m\geq0}$. Returning to the physical frame, $L_0=S(r)\widetilde L_0S(r)^\dagger$. Because the two squeezing operations are aligned, $S(r)S(s_*)=S(r+s_*)$, so the SLD eigenbasis is
\begin{equation}
    \left\{
        S(r+s_*)\ket{m}
    \right\}_{m\geq0}.
    \label{eq:optimal_squeezed_fock_basis}
\end{equation}
The optimal measurement therefore has a simple implementation: after sensing, apply the inverse squeezing $S^\dagger(r+s_*)$ and perform standard photon-number-resolving detection. Thus the measurement that saturates the Fisher-information bound requires only Gaussian squeezing followed by ordinary photon counting; the non-Gaussian resource resides entirely in the final number measurement. For $r=0$, one has $s_*=0$, and the optimal measurement reduces directly to photon counting.

\newpage
\section{Theoretical details of the single ancilla bosonic mode displacement sensing protocol: SU(1,1) interferometry}
\label{app:baseline:su11}

In this section, we discuss another sensing protocol which is inherently robust to $\nth$: SU(1,1) interferometry~\cite{yurke19862}. Similar to our protocol, this protocol uses an entangling unitary $U$ before sensing and $U^\dagger$ after sensing. Instead of coupling a pure ancilla qubit, a pure (initialized in vacuum) ancilla bosonic mode is used. The structure of this protocol (like ours) highlights the key feature of interferometric protocols in cancelling out ``common mode'' noise present in the thermal initial state of the sensing mode. We define the SU(1,1) protocol by the unitary:
\begin{align}
    \Utms = S^{\dagger}(r',\phi') D(\alpha)S(r,\phi) ,
\end{align}
where we have introduced the standard two-mode squeezing operator:
\begin{align}
    S(r,\phi) = \exp \left\{ -ir\left( e^{-i\phi}\hat{a}^{\dagger}\hat{b}^{\dagger} + e^{i\phi}\hat{a}\hat{b} \right)  \right\}.
\end{align}
We consider the Heisenberg representation. Any operator expectation value is given by:
\begin{align}
    \avg{\hat{d}_0} = \bra{\psi_0} \Utms^{\dagger}~\hat{d}~\Utms \ket{\psi_0} = \bra{\psi_0}  S^{\dagger}(r,\phi) D^{\dagger}(\alpha)S(r',\phi') \hat{d}_0 S^{\dagger}(r',\phi') D(\alpha)S(r,\phi)  \ket{\psi_0}.
\end{align}
Defining the following transformed operators $\hat{d} \equiv  S^{\dagger}(r,\phi) D^{\dagger}(\alpha)S(r',\phi') \hat{d}_0 S^{\dagger}(r',\phi') D(\alpha)S(r,\phi)$
To simplify the above, we will require the relationships:
\begin{align}
    S^{\dagger}(r,\phi)\hat{a}S(r,\phi) &=  \hat{a} \cosh r - i e^{-i\phi}  \hat{b}^{\dagger} \sinh r \nonumber, \\
    S^{\dagger}(r,\phi)\hat{b}S(r,\phi) &= \hat{b} \cosh r -i e^{-i\phi}\hat{a}^{\dagger} \sinh r,
\end{align}
and noting further that $S^{\dagger}(r,\phi) = S(r,\phi+\pi)$, we can also write:
\begin{align}
    S(r,\phi)\hat{a}S^{\dagger}(r,\phi) &=  \hat{a} \cosh r + i e^{-i\phi}  \hat{b}^{\dagger} \sinh r, \nonumber \\
    S(r,\phi)\hat{b}S^{\dagger}(r,\phi) &= \hat{b} \cosh r + i e^{-i\phi}\hat{a}^{\dagger} \sinh r,
\end{align}
and the displacement operation $D^{\dagger}(\alpha) \hat{a} D(\alpha) = \hat{a} + \alpha$. We then simply require two operators, $\hat{a}$ and $\hat{b}$. We have:
\begin{align}
    \hat{a} &= S^{\dagger}(r,\phi) D^{\dagger}(\alpha)S(r',\phi') \hat{a}_0 S^{\dagger}(r',\phi') D(\alpha)S(r,\phi) \nonumber \\
    &= \alpha \cosh r' + \hat{a}_0\left( \cosh r \cosh r' - e^{i(\phi-\phi')}\sinh r\sinh r' \right) -i e^{-i\phi} \hat{b}_0^{\dagger} \left( \sinh r \cosh r' - e^{i(\phi-\phi')} \cosh r \sinh r' \right)
\end{align}

\begin{align}
    \hat{b} &= S^{\dagger}(r,\phi) D^{\dagger}(\alpha)S(r',\phi') \hat{b}_0 S^{\dagger}(r',\phi') D(\alpha)S(r,\phi) \nonumber \\
    &= i e^{-i\phi'}\alpha^* \sinh r' + \hat{b}_0\left( \cosh r \cosh r' - e^{i(\phi-\phi')}\sinh r\sinh r' \right) -i e^{-i\phi} \hat{a}_0^{\dagger} \left( \sinh r \cosh r' - e^{i(\phi-\phi')} \cosh r \sinh r' \right)
\end{align}
We can now simplify to the special case where $r=r',\phi=\phi'$, which corresponds to an ideal symmetric interferometer. In this case:
\begin{align}
        \hat{a} &= \alpha \cosh r + \hat{a}_0 \nonumber, \\
        \hat{b} &= i e^{-i\phi}\alpha^* \sinh r + \hat{b}_0
\end{align}
We see that for the ideal interferometer the two modes become completely uncorrelated. Since Gaussian operations preserve the Gaussian nature of the initial quantum state, the final state of each mode is defined by the first and second order cumulants. We find for mode $\hat{a}$:
\begin{align}
    \avg{\hat{a}} &= \alpha \cosh r, \nonumber \\
    \avg{\hat{a}^2} - \avg{\hat{a}}^2 &= 0, \nonumber \\
    \avg{\hat{a}^{\dagger}\hat{a}} - |\avg{\hat{a}}|^2 &= \avg{\hat{a}_0^{\dagger}\hat{a}_0} = n_{\rm th},
\end{align}
while for mode $\hat{b}$:
\begin{align}
    \avg{\hat{b}} &= i e^{-i\phi} \alpha^* \sinh r, \nonumber \\
    \avg{\hat{b}^2} - \avg{\hat{b}}^2 &= 0, \nonumber \\
    \avg{\hat{b}^{\dagger}\hat{b}} - |\avg{\hat{b}}|^2 &= \avg{\hat{b}_0^{\dagger}\hat{b}_0} = 0.
\end{align}
The end result is straightforward, the information of the displacement is mapped onto both modes. The signal mode remains in a thermal state containing $\nth$ average photon number, with an amplified signal of $\alpha \cosh r$. On the other hand, the idler remains in the vacuum state, with an amplified signal of $\alpha \sinh r$. Finally, the total photon number in the probe state depends on $r$ (letting $n = \sinh^2 r$):
\begin{align}
    N_a &= n + (n + 1)\nth, \nonumber \\
    N_b &= n(\nth + 1).
\end{align}
At $\nth = 0$, both modes have $n$ photons.

\subsection{Single-quadrature displacement estimation}
\label{app:baseline:su11:single_quadrature}

\begin{figure}[h!]
    \centering
    \includegraphics[width=0.7\textwidth]{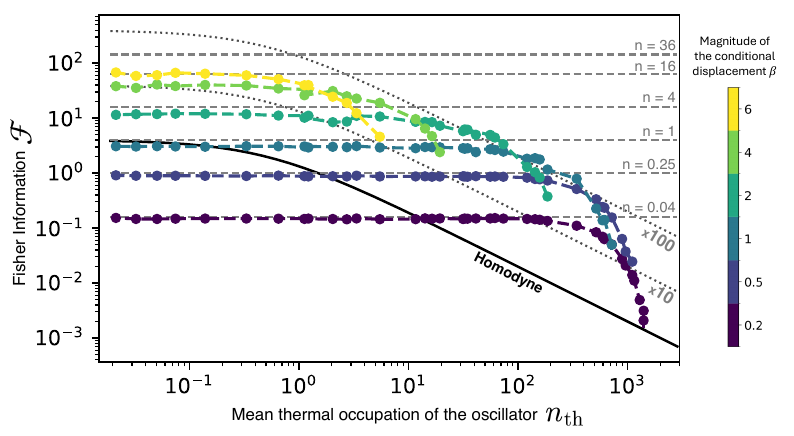}
    \caption{\textbf{Fisher information of ideal SU(1,1) interferometry with homodyne measurement for single-quadrature displacement sensing.} Copy of Fig.~\ref{fig:main2}d, with performance of SU(1,1) at various values of $n$, which is the photon number in the sensing mode of the probe state, determined at $\nth = 0$.}
    \label{fig:fig2_appendix_fisher_info_su11}
\end{figure}

Single quadrature estimation requires only homodyne measurement of the modes of the interferometer. Without loss of generality, we can assume that $\alpha$ is real. We then define the $\hat{x}$ quadratures for the modes respectively as $\hat{x}_a = \frac{1}{\sqrt{2}}(\hat{a}+\hat{a}^{\dagger})$, $\hat{x}_b = \frac{1}{\sqrt{2}}(\hat{b}+\hat{b}^{\dagger})$. For homodyne measurement, output statistics are determined by the Wigner function. Since the state of each mode is Gaussian, the Wigner function is completely characterized by the first and second order moments of the measured quadrature. The probability distribution of the measurement outcome of homodyne is: 
\begin{align}
    P(x_a) = \frac{1}{\sqrt{2\pi \sigma^2}} \exp \left\{ -\frac{(x-\mu(\alpha))^2}{2\sigma^2} \right\} ,
\end{align}
where $\mu(\alpha) = \sqrt{2}\alpha\cosh r$ and $\sigma^2 = n_{\rm th} + \frac{1}{2}$. The Fisher information with respect to the parameter $\alpha$ can be obtained via a standard relation:
\begin{align}
    F_a = \frac{1}{\sigma^2} \left(\frac{d\mu(\alpha)}{d\alpha} \right)^2 = \frac{4\cosh^2 r}{2n_{\rm th}+1}.
\end{align}
Similarly, for mode $\hat{b}$ we set $\phi = \frac{\pi}{2}$, which ensures the received displacement is present in the  $\hat{x}_b$ quadrature.
\begin{align}
    F_b = 4\sinh^2 r.
\end{align}
As expected, the Fisher information is independent of $\nth$ for the idler mode. The total Fisher information for single quadrature estimation is therefore given by:
\begin{align}
    F = F_a + F_b = 4\left(\frac{\cosh^2 r}{2n_{\rm th}+1} + \sinh^2 r \right).
\end{align}
In the analysis in the Main text, we assume only access to the information of the idler mode. For the specific task of single-quadrature displacement sensing, the Fisher information of this protocol scales as $F = 4n$. On the other hand, the cat-qubit protocol under ideal conditions obtains a scaling of $F = 16n$. In Fig.~\ref{fig:fig2_appendix_fisher_info_su11}, we include the Fisher information at additional values of $n$.

\subsection{Displacement intensity estimation}
\label{app:baseline:su11:random_quadrature}

\begin{figure}[h!]
    \centering
    \includegraphics[width=0.7\textwidth]{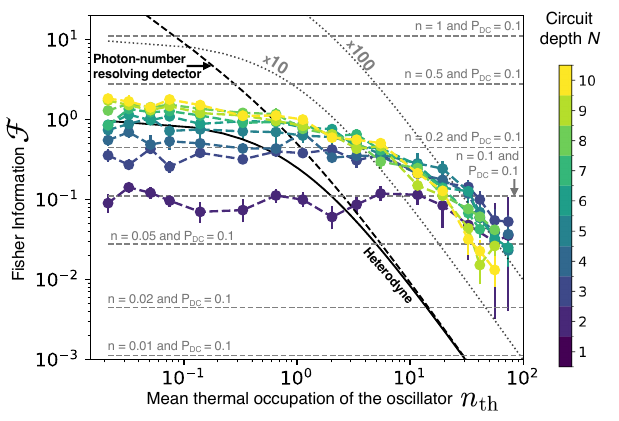}
    \caption{\textbf{Fisher information of ideal SU(1,1) interferometry with single-photon measurement for intensity estimation of random-quadrature displacement sensing.} Copy of Fig.~\ref{fig:main3}d, with performance of SU(1,1) at various values of $n$ and $P_{\mathrm{DC}} = 0.1$, which is the photon number in the sensing mode of the probe state, determined at $\nth = 0$.}
    \label{fig:fig3_appendix_fisher_info_su11}
\end{figure}

We now consider the second task where the quadrature of the received displacement $\alpha$ is unknown and random between sample to sample. In this case, one of the standard linear measurement is to perform heterodyne measurement of the interferometer modes. This heterodyne measurement result can be postprocessed to estimate the received intensity, $|\alpha|^2$. We first determine the statistics of heterodyne measurement, which are given by the standard $Q$ function. We define $z_b$ as the complex-valued result of heterodyne measurement of mode $\hat{b}$. Again setting $\phi = \frac{\pi}{2}$, we see that:
\begin{align}
    \mathbb{E}[z_b] &= \alpha^* \sinh r \nonumber \\
    {\rm Var}~z_b &= 1
\end{align}
For convenience, we can now define real-valued variables $x_b = {\rm Re}~z_b$ and $y_b = {\rm Im}~z_b$. Since $\mathbb{E}[z_b^2]-(\mathbb{E}[z_b])^2=0$, the real and imaginary parts of $z_b$ are uncorrelated and we have ${\rm Var}~z_b = {\rm Var}~x_b + {\rm Var}~y_b$ (with the latter being equal). Then, defining $\alpha = {\rm Re}~\alpha + i ~{\rm Im}~\alpha = |\alpha|(\cos\theta + i\sin\theta)$, we have:
\begin{align}
    \mathbb{E}[x_b] &= ({\rm Re}~\alpha) \sinh r\nonumber \\
    \mathbb{E}[y_b] &= -({\rm Im}~\alpha) \sinh r\nonumber \\
    {\rm Var}~x_b &= {\rm Var}~y_b = \frac{1}{2} 
\end{align}
A similar calculation can be performed for the heterodyne measurement of mode $\hat{a}$. Defining the complex-valued heterodyne measurement result as $z_a$, we have:
\begin{align}
    \mathbb{E}[z_a] = \avg{\hat{a}} = \alpha \cosh r
\end{align}
and 
\begin{align}
    \mathbb{E}[z_az_a^*] = \avg{\hat{a}\hat{a}^{\dagger}} = 1 + |\alpha|^2 \cosh^2 r + n_{\rm th}
\end{align}
so that we have:
\begin{align}
    {\rm Var}~z_a = \mathbb{E}[z_az_a^*]-|\mathbb{E}[z_a]|^2 = 1+n_{\rm th}
\end{align}
Then introducing $x_a = {\rm Re}~z_a$ and $y_a = {\rm Im}~z_a$ we can immediately write down:
\begin{align}
    \mathbb{E}[x_a] &= ({\rm Re}~\alpha) \cosh r\nonumber \\
    \mathbb{E}[y_a] &= ({\rm Im}~\alpha) \cosh r\nonumber \\
    {\rm Var}~x_a &= {\rm Var}~y_a = \frac{n_{\rm th}+1}{2} 
\end{align}
We are interested in the case where the final measurement distribution is averaged over the phase $\theta$, which corresponds to the case where repeated shots correspond to different displacement phases. The resulting distribution is given by:
\begin{align}
    P(\bm{z}_a|n,\theta) = \frac{1}{2\pi}\int_0^{2\pi} d\theta \frac{1}{\sqrt{ (2\pi)^2\det \mathbf{\Sigma}_a} }\exp \left\{ -\frac{1}{2} (\bm{z}_a-\bm{\mu}_a)^T \mathbf{\Sigma}_a^{-1} (\bm{z}_a-\bm{\mu}_a)  \right\}
\end{align}
where we have assumed $\theta$ follows a uniform random distribution with support in $[0,2\pi]$. For the multivariate Gaussian characterizing measurements of mode $\hat{a}$ we have the vector of means $\bm{\mu}_a$ and the covariance matrix $\mathbf{\Sigma}_a$:
\begin{align}
    \bm{\mu}_a = 
    \begin{pmatrix}
        |\alpha|\cos\theta \cosh r \\
        |\alpha|\sin\theta \cosh r
    \end{pmatrix},~\mathbf{\Sigma}_a = 
\begin{pmatrix}
    \frac{n_{\rm th}+1}{2}  & 0 \\
    0 & \frac{n_{\rm th}+1}{2} 
\end{pmatrix}
\end{align}
Similarly for mode $\hat{b}$, results of heterodyne measurement can be characterized by the multivariate Gaussian averaged over the random phase $\theta$, characterized by a vector of means $\bm{\mu}_b$ and the covariance matrix $\mathbf{\Sigma}_b$:
\begin{align}
    \bm{\mu}_b = 
    \begin{pmatrix}
        |\alpha|\cos\theta \sinh r \\
        -|\alpha|\sin\theta \sinh r
    \end{pmatrix},~\mathbf{\Sigma}_b = 
\begin{pmatrix}
    \frac{1}{2}  & 0 \\
    0 & \frac{1}{2} 
\end{pmatrix}
\end{align}
We will now calculate the Fisher information with respect to the intensity $\lambda = |\alpha|^2$ in each of the measured observables $x_a,y_a,x_b,y_b$. The full probability distribution of heterodyne outputs is given by:
\begin{align}
    P(\bm{z}|n) = \frac{1}{2\pi}\int_0^{2\pi} d\theta~P(x_a|\lambda,\theta)P(y_a|\lambda,\theta)P(x_b|\lambda,\theta)P(y_b|\lambda,\theta)    
\end{align}
Each individual probability distribution can be compactly described by the form:
\begin{align}
    P(q|\lambda,\theta) &= \frac{1}{\sqrt{ 2\pi \sigma^2} }\exp \left\{ -\frac{(q-\sqrt{\lambda} k \cos(\theta+\phi))^2}{2\sigma^2} \right\} 
\end{align}
where
\begin{align}
    k = 
    \begin{cases}
        \cosh r,~q=x_a, \\
        \cosh r,~q=y_a, \\
        \sinh r,~q=x_b, \\
        \sinh r,~q=y_b.
    \end{cases},~    
    \phi = 
    \begin{cases}
        0,~&q=x_a, \\
        -\frac{\pi}{2},~&q=y_a, \\
        0,~&q=x_b, \\
        +\frac{\pi}{2},~&q=y_b.
    \end{cases}
    ,~    
    \sigma^2 = 
    \begin{cases}
        \frac{n_{\rm th}+1}{2},~&q=x_a, \\
        \frac{n_{\rm th}+1}{2},~&q=y_a, \\
        \frac{1}{2},~&q=x_b, \\
        \frac{1}{2},~&q=y_b.
    \end{cases}
\end{align}
For convenience, we note that the above distributions can be rewritten in the form:
\begin{align}
    P(q|\lambda,\theta) &= \frac{1}{\sqrt{ 2\pi \sigma^2} }e^{-q^2/2\sigma^2} \exp \left\{ -\frac{\lambda k^2 \cos^2(\theta+\phi) - 2q\sqrt{\lambda}k\cos(\theta+\phi)}{2\sigma^2} \right\} \nonumber \\
    &= \frac{1}{\sqrt{ 2\pi \sigma^2} }e^{-q^2/2\sigma^2} \exp \left\{ -\frac{\frac{1}{2}\lambda k^2 + \frac{1}{2}\lambda k^2 \cos 2(\theta+\phi) - 2q\sqrt{\lambda}k\cos(\theta+\phi)}{2\sigma^2} \right\} \nonumber \\
    &\equiv P_0(q) \mathcal{H}(q|\lambda,\theta)
\end{align}
where we have defined $P(q|\lambda=0) \equiv P_0(q) = \frac{1}{\sqrt{ 2\pi \sigma^2} }e^{-q^2/2\sigma^2}$ as the Gaussian distribution in the absence of any received displacement. The $\lambda,\theta$ dependence can then be localized to the function:
\begin{align}
    \mathcal{H}(q|\lambda,\theta) = e^{-\lambda k^2/4\sigma^2} e^{v\cos(\theta+\phi) + w\cos2(\theta+\phi)}
\end{align}
and we have defined:
\begin{align}
    v = \frac{q\sqrt{\lambda}k}{\sigma^2}
,~w = -\frac{\lambda k^2}{4\sigma^2}.
\end{align}
We can now calculate $P(\bm{z}|\lambda)$ by performing the integral over $\theta$:
\begin{align}
    P(\bm{z}|\lambda ) &= \left( \prod_q P_0(q)  \right) \times\frac{1}{2\pi}  \int_0^{2\pi} d\theta~\mathcal{H}(x_a)\mathcal{H}(y_a)\mathcal{H}(x_b)\mathcal{H}(y_b) \nonumber \\
    &= \left( \prod_q P_0(q) e^{-\lambda k(q)^2/4\sigma(q)^2} \right)\times\frac{1}{2\pi}  \int_0^{2\pi} d\theta~\prod_q e^{v(q)\cos(\theta+\phi) + w(q)\cos2(\theta+\phi)}
\end{align}
Instead of attempting to evaluate this integral in closed form, we are interested in evaluating the small $\lambda $ limit. The prefactor will contain terms $O(\lambda )$ to lowest order, which means we must also calculate the integral to $O(\lambda )$. 

Each integrand must be expanded to $O(\lambda )$:
\begin{align}
    \mathcal{I} &= \frac{1}{2\pi}  \int_0^{2\pi} d\theta~\prod_q e^{v(q)\cos(\theta+\phi) + w(q)\cos2(\theta+\phi)} \nonumber \\
    &= \frac{1}{2\pi}  \int_0^{2\pi} d\theta~\prod_q \left( 1 + \frac{q\sqrt{\lambda }k}{\sigma^2}\cos(\theta+\phi) - \frac{\lambda k^2}{4\sigma^2}\cos2(\theta+\phi) + \frac{1}{2}\frac{q^2\lambda k^2}{\sigma^4}\cos^2(\theta+\phi) + \ldots  \right)
\end{align}
While tedious, the integral can be simplified by expanding the product fully:
\begin{align}
    \mathcal{I} \equiv \frac{1}{2\pi}  \int_0^{2\pi} d\theta~&\left( 1 + \frac{x_a\sqrt{\lambda}k(x_a)}{\sigma(x_a)^2}\cos \theta - \frac{\lambda k(x_a)^2}{4\sigma(x_a)^2}\cos 2\theta + \frac{1}{2}\frac{x_a^2\lambda k(x_a)^2}{\sigma^4}\cos^2 \theta   \right) \nonumber \\
    &\left( 1 + \frac{y_a\sqrt{\lambda}k(y_a)}{\sigma(y_a)^2}\sin \theta + \frac{\lambda k(y_a)^2}{4\sigma(y_a)^2}\cos 2\theta + \frac{1}{2}\frac{y_a^2\lambda k(y_a)^2}{\sigma^4}\sin^2 \theta   \right) \nonumber \\
    &\left( 1 + \frac{x_b\sqrt{\lambda}k(x_b)}{\sigma(x_b)^2}\cos \theta - \frac{\lambda k(x_b)^2}{4\sigma(x_b)^2}\cos 2\theta + \frac{1}{2}\frac{x_b^2\lambda k(y_b)^2}{\sigma^4}\cos^2 \theta   \right) \nonumber \\
    &\left( 1 - \frac{y_b\sqrt{\lambda}k(y_b)}{\sigma(y_b)^2}\sin \theta + \frac{\lambda k(y_b)^2}{4\sigma(y_b)^2}\cos 2\theta + \frac{1}{2}\frac{y_b^2\lambda k(y_b)^2}{\sigma^4}\sin^2 \theta   \right).
\end{align}
From here can use the following trigonometric integral identities for integrating over a full period:
\begin{align}
    &\frac{1}{2\pi}\int_0^{2\pi} d\theta \cos m(\theta) = \frac{1}{2\pi}\int_0^{2\pi} d\theta \sin m(\theta) = 0,~m \in \mathbb{Z}^+, \nonumber \\
    &\frac{1}{2\pi}\int_0^{2\pi} d\theta \cos^2 (\theta) = \frac{1}{2\pi}\int_0^{2\pi} d\theta \sin^2 (\theta) = \frac{1}{2}.
\end{align}
to simplify the integral to:
\begin{align}
    \mathcal{I} &= 1 + \lambda\left( \frac{x_a^2k(x_a)^2}{4\sigma^4} + \frac{y_a^2k(y_a)^2}{4\sigma^4} + \frac{x_b^2k(x_b)^2}{4\sigma^4} + \frac{y_b^2k(y_b)^2}{4\sigma^4} \right)  +\lambda \left( \frac{x_ax_bk(x_a)k(x_b)}{2\sigma(x_a)^2\sigma(x_b)^2} + \frac{y_ay_bk(y_a)k(y_b)}{2\sigma(y_a)^2\sigma(y_b)^2} \right)
\end{align}

We can finally expand the probability density function to lowest order in $\lambda$:
\begin{align}
    P(\bm{z}|\lambda) &\simeq \left( \prod_q P_0(q) \right) \left(1 - \frac{\lambda k(x_a)^2}{4\sigma(x_a)^2} \right)\left(1 - \frac{\lambda k(y_a)^2}{4\sigma(y_a)^2} \right)\left(1 - \frac{\lambda k(x_b)^2}{4\sigma(x_b)^2} \right)\left(1 - \frac{\lambda k(y_b)^2}{4\sigma(y_b)^2} \right) \times \mathcal{I} \nonumber \\
    &\simeq \left( \prod_q P_0(q) \right) \left[ 1  - \lambda\left( \frac{k(x_a)^2}{4\sigma(x_a)^2} + \frac{k(y_a)^2}{4\sigma(y_a)^2} + \frac{k(x_b)^2}{4\sigma(x_b)^2} + \frac{k(y_b)^2}{4\sigma(y_b)^2}  \right) \right] \times \nonumber \\
    &~~~~~\left[ 1 + \lambda\left( \frac{x_a^2k(x_a)^2}{4\sigma(x_a)^4} + \frac{y_a^2k(y_a)^2}{4\sigma(y_a)^4} + \frac{x_b^2k(x_b)^2}{4\sigma(x_b)^4} + \frac{y_b^2k(y_b)^2}{4\sigma(y_b)^4} \right)  +\lambda \left( \frac{x_ax_bk(x_a)k(x_b)}{2\sigma(x_a)^2\sigma(x_b)^2} + \frac{y_ay_bk(y_a)k(y_b)}{2\sigma(y_a)^2\sigma(y_b)^2} \right) \right] \nonumber \\
    &\simeq \left( \prod_q P_0(q) \right)\Big[ 1 + \lambda\left( \frac{(x_a^2-\sigma(x_a)^2)k(x_a)^2}{4\sigma(x_a)^4} + \frac{(y_a^2-\sigma(y_a)^2)k(y_a)^2}{4\sigma(y_a)^4} + \frac{(x_b^2-\sigma(x_b)^2)k(x_b)^2}{4\sigma(x_b)^4} + \frac{(y_b^2-\sigma(y_b)^2)k(y_b)^2}{4\sigma(y_b)^4} \right) \nonumber \\
    &~~~~~~~~~~~~~~~~~~~~~~~~+ \lambda\left( \frac{x_ax_bk(x_a)k(x_b)}{2\sigma(x_a)^2\sigma(x_b)^2} + \frac{y_ay_bk(y_a)k(y_b)}{2\sigma(y_a)^2\sigma(y_b)^2}\right) \Big]
\end{align}
We can easily verify that the above probability density function is normalized to first order in $\lambda$. It will further prove useful to write the above in a factorized form that yields the same expression to lowest order in $\lambda$, for a more simplified calculation of Fisher information. Note that $P(\bm{z}|\lambda)$ can equivalently be written (to lowest order in $\lambda$) as:
\begin{align}
    P(\bm{z}|\lambda) \simeq  \prod_q \left( P_0(q) \Bigg[ 1 + \lambda \left( \frac{(q^2-\sigma(q)^2)k(q)^2}{4\sigma(q)^4}\right)  \Bigg] \right)\Bigg[ 1 + \lambda\left( \frac{x_ax_bk(x_a)k(x_b)}{2\sigma(x_a)^2\sigma(x_b)^2} + \frac{y_ay_bk(y_a)k(y_b)}{2\sigma(y_a)^2\sigma(y_b)^2}\right) \Bigg]
\end{align}

In possession of the probability density function to lowest order in $\lambda$, we can now calculate the Fisher information with respect to $n$. The standard expression is given by:
\begin{align}
    F_{ab} = \mathbb{E} \left[ \left( \frac{\partial}{\partial \lambda}\log P(\bm{z}|\lambda) \right)^2 \right] = \int d\bm{z}~P(\bm{z}|\lambda) \left( \frac{\partial}{\partial \lambda}\log P(\bm{z}|\lambda) \right)^2
\end{align}
The multiplicative prefactor of $P(\bm{z}|\lambda)$ is independent of $\lambda$, and hence it does not contribute to the expression for Fisher information. We have:
\begin{align}
    \Bigg[ \frac{\partial}{\partial \lambda} \log P(\bm{z}|\lambda) \Bigg]^2\simeq & \Bigg[ \sum_q \left( \frac{(q^2-\sigma(q)^2)k(q)^2}{4\sigma(q)^4}\right) + \left( \frac{x_ax_bk(x_a)k(x_b)}{2\sigma(x_a)^2\sigma(x_b)^2} + \frac{y_ay_bk(y_a)k(y_b)}{2\sigma(y_a)^2\sigma(y_b)^2} \right) \Bigg]^2
\end{align}
Finally we can compute the integral of the above with respect to the probability density function. Squaring the above will lead to several self and cross terms. Fortunately, since the above is already lowest order in $n$, we can drop terms $\propto \lambda$ in $P(\bm{z}|\lambda)$ when computing this integral, namely $P(\bm{z}|\lambda) \approx \prod_q P_0(q)$; the probability density function that remains simply describes a product of uncorrelated Gaussian random variables. Crucially, this means any terms that have only odd number of variables of a given variable will vanish, $\int dq ~P_0(q)q^{2m+1} =0$. We will also use the fact that:
\begin{align}
    \int dq~P_0(q)\left( \frac{(q^2-\sigma(q)^2)k(q)^2}{4\sigma(q)^4}\right) = 0~\forall~q
\end{align}
from the definition of $\sigma(q)^2$. This will lead to cancellation of cross terms from the square of the sum over $q$. The only terms that will survive are then:
\begin{align}
    F_{ab} &\simeq \int d\bm{z} \prod_{q'} P_0(q') \Bigg[ \sum_q \left( \frac{(q^2-\sigma(q)^2)k(q)^2}{4\sigma(q)^4}\right)^2 + \frac{x_a^2x_b^2k(x_a)^2k(x_b)^2}{4\sigma(x_a)^4\sigma(x_b)^4} + \frac{y_a^2y_b^2k(y_a)^2k(y_b)^2}{4\sigma(y_a)^4\sigma(y_b)^4} \Bigg] \nonumber \\
    &= \sum_q \int dq~P_0(q)\frac{(q^4+\sigma(q)^4 - 2q^2\sigma(q)^2)k(q)^4}{16\sigma(q)^8} \nonumber \\
    &~~+ \int dx_adx_b~P_0(x_a)P_0(x_b)\frac{x_a^2x_b^2k(x_a)^2k(x_b)^2}{4\sigma(x_a)^4\sigma(x_b)^4} + \int dy_ady_b~P_0(y_a)P_0(y_b)\frac{y_a^2y_b^2k(y_a)^2k(y_b)^2}{4\sigma(y_a)^4\sigma(y_b)^4} \nonumber \\
    &\simeq \sum_q \frac{(3\sigma(q)^4+\sigma(q)^4 - 2\sigma(q)^4)k(q)^4}{16\sigma(q)^8} + \frac{\sigma(x_a)^2\sigma(x_b)^2k(x_a)^2k(x_b)^2}{4\sigma(x_a)^4\sigma(x_b)^4} + \frac{\sigma(y_a)^2\sigma(y_b)^2k(y_a)^2k(y_b)^2}{4\sigma(y_a)^4\sigma(y_b)^4}
    \label{appeq:Fabderiv}
\end{align}
which finally simplifies to:
\begin{align}
    F_{ab} \simeq \sum_q \frac{k(q)^4}{8\sigma(q)^4} + \frac{k(x_a)^2k(x_b)^2}{4\sigma(x_a)^2\sigma(x_b)^2} + \frac{k(y_a)^2k(y_b)^2}{4\sigma(y_a)^2\sigma(y_b)^2}
\end{align}
Now using the prior expressions for $k(q)$ and $\sigma^2(q)$, we arrive at:
\begin{align}
    F_{ab} \simeq 2\times \frac{4\cosh^4r}{8(n_{\rm th}+1)^2} + 2 \times \frac{4 \sinh^4r}{8} + 2 \times \frac{4\cosh^2r\sinh^2r}{4(n_{\rm th}+1)} = \frac{\cosh^4 r}{(n_{\rm th}+1)^2} + \sinh^4 r + 2 \frac{\cosh^2r \sinh^2 r}{n_{\rm th}+1}
\end{align}
which can compactly be written as the Fisher information for both the idler and signal mode:
\begin{equation}
    F_{ab} = \left(\frac{\cosh^2 r}{(\nth + 1)} + \sinh^2 r\right)^2,
\end{equation}
The Fisher information for the measurement of the idler mode only is:
\begin{equation}
    F_b = \sinh^4 r.
\end{equation}
The latter can be seen immediately by retaining only terms $\propto x_b,y_b$ in Eq.~(\ref{appeq:Fabderiv}). For the comparison in the Main text, we restrict to measurements on the idler mode (as before). For heterodyne measurement, as discussed above, the Fisher information is $n^2$. However, the optimal measurement protocol is single-photon detection. We can therefore use the measurement technique discussed in Appendix~\ref{app:baseline:single_photon_detection}. Here, the intensity of the signal is amplified to $n|\alpha|^2$, for $n = \sinh^2 r$. Therefore, the sensitivity is $\eta = n$. When the dark-count is small, this approach obtains a much larger Fisher information than the heterodyne approach (since the single-photon detection is insensitive to vacuum fluctuations).

On the other hand, our variational approach outperforms this limit in simulation. The sensitivity increases with depth $N$, towards the upper bound of $\eta = 2n + 1$. In Fig.~\ref{fig:fig3_appendix_fisher_info_su11}, we plot the Fisher information for SU(1,1) interferometry at different values of $n$, when assuming a dark count of $P_{\rm DC} = 0.1$.

\subsection{Single-shot displacement classification}
\label{app:baseline:su11:single_shot}

\begin{figure}[h!]
    \centering
    \includegraphics[width=0.7\textwidth]{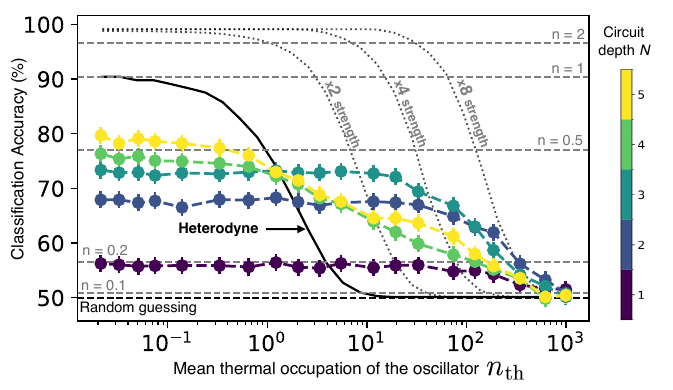}
    \caption{\textbf{Classification accuracy of ideal SU(1,1) interferometry with heterodyne measurement, followed by optimal classical postprocessing.} Copy of Fig.~\ref{fig:main4}c, with performance of SU(1,1) at various values of $n$, which is the photon number in the sensing mode of the probe state, determined at $\nth = 0$.}
    \label{fig:fig4_appendix_fisher_info_su11}
\end{figure}

For classifying displacement in a single-shot, we consider heterodyne measurement at the end of the protocol. This produce a noisy estimate of both quadratures of the displacement, with the noise decreasing with the two-mode squeezing strength $r$. To obtain the highest-achievable classification accuracy, we use maximum-likelihood to assign the optimal choice of class prediction for each measurement outcome. In Fig.~\ref{fig:fig4_appendix_fisher_info_su11}, we plot the classification accuracy of this approach for various values of $n$, for the threshold task in Fig.~\ref{fig:main4}.

\clearpage
\section{Theoretical details of the single ancilla qubit displacement sensing protocol}
\label{app:theory}

In this section, we discuss the performance of our protocol, which involves an ancilla qubit initialized in the ground state, for various displacement sensing tasks considered.

\subsection{Dependence on the initial state of the bosonic sensing mode}
\label{app:theory:gen_initial}

In this subsection, we will show how the general protocol we consider depends on the initial bosonic sensor state. To make the analysis as clear as possible, we consider a slightly simplified version of the protocol than that in the main text:
\begin{align}
    \mathcal{U} = \left( U^{\dagger}D(\alpha)U \right)\ket{\gamma,g},
\end{align}
where the engineered unitary $U$ is given by:
\begin{align}
    U = \left( \prod_{n=1}^N R_n {\rm CD}(\beta_n) \right) R_0 .
\end{align}
Here $R_n$ defines arbitrary qubit rotations, and $N$ is the depth of the protocol. The conditional displacement ${\rm CD}(\beta_n)$ is defined as:
\begin{align}
    {\rm CD}(\beta_n) = D(\beta_n/2)\ket{g}\bra{g}+D(-\beta_n/2)\ket{e}\bra{e},
\end{align}
and we have allowed $\beta_n$ to vary with $n$ for full generality. The protocol differs only slightly from the protocol used in the main text, by a single qubit rotation at the end; however this makes no difference to our discussion below. In what follows, we will require the standard composition and braiding relations respectively for displacement operators:
\begin{align}
    D(\alpha)D(\beta) = e^{(\alpha\beta^*-\alpha^*\beta)/2}D(\alpha+\beta),~ D(\alpha)D(\beta) = e^{\alpha\beta^*-\alpha^*\beta} D(\beta)D(\alpha),
\end{align}
and the overlap of coherent states:
\begin{align}
    \langle \alpha | \beta \rangle = \exp \left\{ -\frac{1}{2}|\alpha|^2 - \frac{1}{2}|\beta|^2 + \alpha^*\beta \right\}.
\end{align}
We are interested in simplifying the form of $\mathcal{U}$. Note that the interferometric nature of this protocol makes the sensing displacement operation $D(\alpha)$ unique. We now rely on the key fact
$D(\alpha)$ will only pick up a braiding phase when commuting past the displacement operators in $U^{\dagger}$. 
\begin{align}
    {\rm CD}^{\dagger}(\beta)D(\alpha) &= \left( D^{\dagger}(\beta/2)\ket{g}\bra{g}+D^{\dagger}(-\beta/2)\ket{e}\bra{e}\right)D(\alpha) \nonumber \\
    &= D^{\dagger}(\beta/2)D(\alpha)\ket{g}\bra{g}+D^{\dagger}(-\beta/2)D(\alpha)\ket{e}\bra{e} \nonumber \\
    &= D(\alpha)e^{i{\rm Im}(\alpha\beta^*)}D^{\dagger}(\beta/2)\ket{g}\bra{g}+D(\alpha)e^{-i{\rm Im}(\alpha\beta^*)}D^{\dagger}(-\beta/2)\ket{e}\bra{e}.  
\end{align}
We therefore see that $D(\alpha)$ can be commuted past ${\rm CD}^{\dagger}(\beta)$ while picking up a relative phase between different qubit state branches. Crucially, we note that the original displacement operators remain intact: no new operator-valued terms are generated. Using this idea, we can commute $D(\alpha)$ past every term in $U^{\dagger}$ and rewrite $\mathcal{U}$ in the form:
\begin{align}
    \mathcal{U} = D(\alpha)\tilde{U}^{\dagger}(\alpha)U,
\end{align}
where $\tilde{U}^{\dagger}$ is another unitary operator on the qubit-cavity Hilbert space. Crucially this operator depends on $\alpha$. While the explicit form of $\tilde{U}^{\dagger}$ is complicated to write down in general, the simple form of the commutation relation between ${\rm CD}^{\dagger}(\beta)$ and $D(\alpha)$ immediately suggests that $\tilde{U}^{\dagger}$ must be an operator that depends on the following displacement operators:
\begin{align}
    \tilde{U}^{\dagger} = O[D^{\dagger}(\pm\beta_1/2),D^{\dagger}(\pm\beta_2/2),\ldots,D^{\dagger}(\pm\beta_N/2)].
\end{align}
We are ultimately interested in the qubit ground state probability,
\begin{align}
    p = \bra{\gamma,g}\left(\mathcal{U}^{\dagger}\ket{g}\bra{g}\mathcal{U}\right)\ket{\gamma,g} = \bra{\gamma}\mathcal{K}_g^{\dagger}\mathcal{K}_g\ket{\gamma},
\end{align}
where we have introduced for convenience the cavity Hilbert space operator $\mathcal{K}_g$:
\begin{align}
    \mathcal{K}_g \equiv \bra{g}\mathcal{U}\ket{g} = D(\alpha)\bra{g}\tilde{U}^{\dagger} U \ket{g} = D(\alpha)\left[ c_0 + \sum_{j} c_j e^{-i\phi_j}D(b_j) \right].
    \label{appeq:Kg}
\end{align}
Here $b_j$ are linear combinations of the conditional displacements $\pm \beta_n$, namely $b_j = \frac{1}{2}\sum_n \sigma^{(j)}_n \beta_n$, where $\sigma^{(j)}_n$ take values $\pm 1$. The term $c_0$ has been extracted out front for the moment as it is independent of any displacement operators. Consider the case where $N=2$. Then $c_0$ will contain terms such as $D^{\dagger}(\beta_1/2)D^{\dagger}(\beta_2/2)D(\beta_2/2)D(\beta_1/2)$. If this was the only such term however, it would be trivial, since terms like this arise entirely via one qubit branch. However $c_0$ will also contain terms like $D^{\dagger}(-\beta_1/2)D^{\dagger}(\beta_2/2)D(\beta_2/2)D(-\beta_1/2)$. The probability of interest is then:
\begin{align}
    p = \bra{\gamma} \left[  \sum_{k} c_k^* e^{+i\phi_k}D^{\dagger}(b_k) \right]D^{\dagger}(\alpha)D(\alpha)\left[  \sum_{j} c_j e^{-i\phi_j}D(b_j) \right]\ket{\gamma}.
\end{align}
The displacement operators with argument $\alpha$ therefore cancel exactly. The remaining product of sums can be separated as follows:
\begin{align}
    p = \sum_{j=k} |c_j|^2 \bra{\gamma}D^{\dagger}(b_j)D(b_j)\ket{\gamma} + \sum_{j\neq k} c_k^*c_j e^{i(\phi_k-\phi_j)} \bra{\gamma}D^{\dagger}(b_k)D(b_j)\ket{\gamma}.
\end{align}
In the first term the displacement operators are collinear and exactly cancel. Simplifying,
\begin{align}
    p = \sum_{j=k} |c_j|^2 \langle \gamma | \gamma \rangle + \sum_{j\neq k} c_k^*c_j e^{i(\phi_k-\phi_j)} \bra{\gamma}D^{\dagger}(b_k)D(b_j)\ket{\gamma}.
\end{align}
The first term therefore becomes entirely independent of the initial state $\ket{\gamma}$ of the bosonic mode. The displacement term can now be simplified by noting:
\begin{align}
    \bra{\gamma}D^{\dagger}(b_k)D(b_j)\ket{\gamma} &= \bra{0}D^{\dagger}(\gamma)D^{\dagger}(b_k)D(b_j)D(\gamma)\ket{0}\nonumber \\
    &= \bra{0}D^{\dagger}(\gamma+b_k)e^{(\gamma b^*_k - \gamma^* b_k)/2}e^{(\gamma^* b_j - \gamma b^*_j)/2}D(\gamma+b_j)\ket{0} \nonumber \\
    & = e^{\gamma^*(b_j-b_k)/2 - \gamma(b_j^*-b_k^*)/2}\langle \gamma + b_k | \gamma + b_j \rangle = e^{\gamma^*(b_j-b_k)/2 - \gamma(b_j^*-b_k^*)/2} e^{-\frac{1}{2}|\gamma+b_j|^2-\frac{1}{2}|\gamma+b_k|^2 + (\gamma^*+b_k^*)(\gamma+b_j) } \nonumber \\
    &= e^{-\frac{1}{2}|b_j-b_k|^2} e^{i{\rm Im}(b_k^*b_j)}e^{ 2i{\rm Im}[\gamma^*(b_j-b_k)]},
\end{align}
where we have used the braiding relation for displacement operators and the overlap of coherent states. Note that the term above is generally complex-valued. the sum in $p$ also has another term $j \leftrightarrow k$ which is exactly the complex conjugate of the above. Combining the two will provide a real-valued result. We therefore see that:
\begin{align}
    p = \sum_{j} |c_j|^2 + \sum_{j\neq k} c_k^*c_j e^{i(\phi_k-\phi_j)} e^{-\frac{1}{2}|b_j-b_k|^2} e^{i{\rm Im}(b_k^*b_j)}e^{ 2i{\rm Im}[\gamma^*(b_j-b_k)]}.
\end{align}
We note that there is a contribution $\sum_j |c_j|^2$ to the qubit probability that is entirely independent of the initial state $\ket{\gamma}$ of the bosonic mode. Of course the precise form of this term, and whether it is nontrivial, relies on the values of $|c_j|^2$, which ultimately relies on the choices of qubit rotations $R_n$. On the other hand, the qubit probability also has contributions that explicitly depend on the initial state $\ket{\gamma}$ in that a $\gamma$-dependent phase is picked up due to the overlap of coherent states with different arguments. More importantly, we see that any such contribution where $b_j \neq b_k$ is suppressed by an overall exponential factor that arises from the same overlap of distinct coherent states.

In this work, we consider the situation we the initial state of the bosonic mode is described by a thermal density matrix. The corresponding Glauber-Sudarshan $P$ function is:
\begin{align}
    P_{\rm th}(\gamma) = \frac{1}{\pi \nth}\exp \left\{ - \frac{|\gamma|^2}{\nth} \right\}.
\end{align}
We define the final qubit probability for the protocol starting in an initial thermal state as $\bar{p}$, where:
\begin{align}
    \bar{p} = {\rm tr}\{\hat{\rho} \ket{g}\bra{g} \} = {\rm tr}\{ \mathcal{U}\hat{\rho}_{\rm th}\otimes \ket{g}\bra{g}\mathcal{U}^{\dagger} \ket{g}\bra{g} \} = \int d^2\gamma~P_{\rm th}(\gamma)~p    .
\end{align}
We can therefore calculate the qubit probability if the initial state was a thermal state by averaging $p$ -- the qubit probability assuming initialization in a coherent state -- over the Gaussian distribution that describes a thermal state. To compute the thermal average of the qubit excitation probability, we note that only the second sum in $p$ has any $\gamma$ dependence, and that too through a single phase factor. We therefore require:
\begin{align}
    \int d^2\gamma~P_{\rm th}(\gamma) e^{ 2i{\rm Im}[\gamma^*(b_j-b_k)] } = \frac{1}{\pi \nth}\int d^2\gamma~e^{-|\gamma|^2/\nth } e^{ 2i{\rm Im}[\gamma^*(b_j-b_k)] } = e^{-\nth|b_j-b_k|^2}
\end{align}
which follows from properties of Gaussian integrals.
Using this result, we can write down:
\begin{align}
    \bar{p} = \sum_{j} |c_j|^2 + \sum_{j\neq k} c_k^*c_j e^{i(\phi_k-\phi_j)} e^{-\left(\nth+\frac{1}{2}\right)|b_j-b_k|^2} e^{i{\rm Im}(b_k^*b_j)} 
\end{align}
We therefore see that for the specific case of a thermal initial state, each term in the second sum is further suppressed by a factor that decreases exponentially as the initial thermal occupation $\nth$ increases. Therefore, for the occupation numbers considered in the main text these contributions will vanish rapidly.

We can use this relation to efficiently compute the expected sensitivity in the limit of $\nth \to \infty$ in simulation (which assume no decoherence during the protocol itself). We do this by noticing that the contribution to this sensitivity arises from the component of the final state of the cavity mode (when simulated assuming initially in the vacuum state) on $\ket{\alpha}$, where $\alpha$ is the sensed displacement. We can measure this overlap by first displacing by $D(-\alpha)$, and considering the qubit probability conditioned on the vacuum state. The resulting performance is plotted in the dashed lines in Figs.~\ref{fig:main2}, ~\ref{fig:main3} and ~\ref{fig:main4}. More details of the simulation of the protocol, which we use to train the protocol, is presented in Appendix~\ref{app:experimental_protocol} and Ref.~\cite{prabhu2026quantum}. 

\subsection{Examples}

We show explicit examples of protocols, one which does not contain any dependence on $\nth$, and one which does.

\subsubsection{Cat-state protocol is independent of the initial state of the bosonic sensing mode}
\label{app:theory:cat}

The cat state sensing protocol is defined as:
\begin{align}
    \mathcal{U} &= {\rm H}~{\rm CD}(-\beta/2)~D(\alpha)~{\rm CD}(\beta/2)~{\rm H} \nonumber \\
    &= 
    \frac{1}{\sqrt{2}}
    \begin{pmatrix}
        1 & 1 \\
        1 & -1
    \end{pmatrix}
    \begin{pmatrix}
        D(-\beta/2) & 0 \\
        0 & D(\beta/2)
    \end{pmatrix}
    \begin{pmatrix}
        D(\alpha) & 0 \\
        0 & D(\alpha)
    \end{pmatrix}
    \begin{pmatrix}
        D(\beta/2) & 0 \\
        0 & D(-\beta/2)
    \end{pmatrix}
    \frac{1}{\sqrt{2}}
    \begin{pmatrix}
        1 & 1 \\
        1 & -1
    \end{pmatrix} \nonumber \\
    &= \frac{1}{2}
    \begin{pmatrix}
        1 & 1 \\
        1 & -1
    \end{pmatrix}
    \begin{pmatrix}
        D(-\beta/2)D(\alpha)D(\beta/2) & 0 \\
        0 & D(\beta/2)D(\alpha)D(-\beta/2)
    \end{pmatrix}
    \begin{pmatrix}
        1 & 1 \\
        1 & -1
    \end{pmatrix},
\end{align}
where we have defined: $i\theta = \beta\alpha^*/4 - \beta^*\alpha/4 = \frac{i}{2} {\rm Im}(\beta\alpha^*)$, to get:
\begin{align}
    \mathcal{U} = \frac{1}{2}
    \begin{pmatrix}
        1 & 1 \\
        1 & -1
    \end{pmatrix}
    \begin{pmatrix}
        e^{-i\theta}D(\alpha) & 0 \\
        0 & e^{i\theta}D(\alpha)
    \end{pmatrix}
    \begin{pmatrix}
        1 & 1 \\
        1 & -1
    \end{pmatrix} = \frac{1}{2}
    \begin{pmatrix}
        1 & 1 \\
        1 & -1
    \end{pmatrix}
    \begin{pmatrix}
        e^{-i\theta}D(\alpha) & e^{-i\theta}D(\alpha) \\
        e^{i\theta}D(\alpha) & -e^{i\theta}D(\alpha)
    \end{pmatrix} = 
    D(\alpha)
    \begin{pmatrix}
        \cos \theta & -i\sin \theta \\
        -i \sin \theta & \cos \theta 
    \end{pmatrix}.
\end{align}
We can immediately obtain the cavity operator $\mathcal{K}_g = \bra{g}\mathcal{U}\ket{g}$ which takes the form:
\begin{align}
    \mathcal{K}_g = D(\alpha)\left[ \cos \theta \right].
\end{align}
We therefore note that there are no terms that depend on displacement operators other than $D(\alpha)$; $c_0 = \cos \theta$, $c_j = 0~\forall~j \geq 1$. The final qubit probability will therefore have no initial state dependent contribution, and hence will be agnostic of the thermal initial state (when decoherence during the protocol is ignored). The resulting qubit probability will simply be $p = \cos^2 \theta = \frac{1}{2} + \frac{1}{2}\cos 2\theta$, which is the standard result for the cat state sensing protocol.

\subsubsection{An example of a protocol that is dependent of the initial state of the bosonic sensing mode}

We now consider a slightly more involved protocol:
\begin{align}
    \mathcal{U} &= {\rm H}~{\rm CD}(-\beta/2)~R_x^{\dagger}~{\rm CD}(-\beta/2)~D(\alpha)~{\rm CD}(\beta/2)~R_x~{\rm CD}(\beta/2)~{\rm H} \nonumber \\
    &= 
    {\rm H}
    \begin{pmatrix}
        D(-\beta/2) & 0 \\
        0 & D(\beta/2)
    \end{pmatrix}
    \begin{pmatrix}
        \cos\phi & i \sin \phi  \\
        i \sin \phi & \cos \phi
    \end{pmatrix}
    \begin{pmatrix}
        e^{-i\theta}D(\alpha) & 0 \\
        0 & e^{i\theta}D(\alpha)
    \end{pmatrix}
    \begin{pmatrix}
        \cos\phi & -i \sin \phi  \\
        -i \sin \phi & \cos \phi
    \end{pmatrix}
    \begin{pmatrix}
        D(\beta/2) & 0 \\
        0 & D(-\beta/2)
    \end{pmatrix}
    {\rm H} \nonumber \\
    &= {\rm H}
    \begin{pmatrix}
        \cos\phi D(-\beta/2) & i\sin \phi D(-\beta/2) \\
        i\sin \phi D(\beta/2) & \cos\phi D(\beta/2)
    \end{pmatrix}
    \begin{pmatrix}
        e^{-i\theta}D(\alpha) & 0 \\
        0 & e^{i\theta}D(\alpha)
    \end{pmatrix}
    \begin{pmatrix}
        \cos\phi D(\beta/2) & -i\sin \phi D(-\beta/2) \\
        -i\sin \phi D(\beta/2) & \cos\phi D(-\beta/2)
    \end{pmatrix}
    {\rm H} \nonumber \\
    &= {\rm H}
    \begin{pmatrix}
        e^{-i\theta}\cos\phi D(-\beta/2)D(\alpha) & ie^{i\theta}\sin \phi D(-\beta/2)D(\alpha) \\
        ie^{-i\theta}\sin \phi D(\beta/2)D(\alpha) & e^{i\theta}\cos\phi D(\beta/2)D(\alpha)
    \end{pmatrix}
    \begin{pmatrix}
        \cos\phi D(\beta/2) & -i\sin \phi D(-\beta/2) \\
        -i\sin \phi D(\beta/2) & \cos\phi D(-\beta/2)
    \end{pmatrix}
    {\rm H} \nonumber \\
    &= {\rm H}
    \begin{pmatrix}
        \left( e^{-i\theta}\cos^2\phi + e^{i\theta}\sin^2\phi \right) D(-\beta/2)D(\alpha)D(\beta/2) & \left( -ie^{-i\theta} + i e^{i\theta}\right)\cos\phi\sin\phi D(-\beta/2)D(\alpha)D(-\beta/2) \\
        \left( ie^{-i\theta} - i e^{i\theta}\right)\cos\phi\sin\phi D(\beta/2)D(\alpha)D(\beta/2) & \left( e^{i\theta}\cos^2\phi + e^{-i\theta}\sin^2\phi \right) D(\beta/2)D(\alpha)D(-\beta/2)
    \end{pmatrix}
    {\rm H} \nonumber \\
    &= 
    {\rm H}
    \begin{pmatrix}
        \left( e^{-i\theta}\cos^2\phi + e^{i\theta}\sin^2\phi \right) e^{-i\theta} D(\alpha) & -2e^{-i\theta}\sin\theta\cos\phi\sin\phi D(\alpha)D(-\beta) \\
        2\sin\theta e^{i\theta}\cos\phi\sin\phi D(\alpha)D(\beta) & \left( e^{i\theta}\cos^2\phi + e^{-i\theta}\sin^2\phi \right) e^{i\theta}D(\alpha)
    \end{pmatrix}
    {\rm H},
\end{align}
To proceed, we introduce for simplicity the quantities:
\begin{align}
    A &= e^{-i\theta}\cos^2\phi + e^{i\theta}\sin^2\phi,  \nonumber \\
    B &= -2e^{-i\theta}\sin\theta\cos\phi\sin\phi,
\end{align}
and directly compute $\mathcal{K}_g = \bra{g}\mathcal{U}\ket{g}$. Making use of the fact that ${\rm H}\ket{g} =\frac{1}{\sqrt{2}}\left(\ket{g}+\ket{e}\right) $,
\begin{align}
    \mathcal{K}_g = \frac{1}{2}
    \begin{pmatrix}
        1 & 1
    \end{pmatrix}
    \begin{pmatrix}
        A D(\alpha) & B D(\alpha)D(-\beta) \\
        -B^* D(\alpha)D(\beta) & A^* D(\alpha)
    \end{pmatrix}
    \begin{pmatrix}
        1 \\ 1
    \end{pmatrix} = \frac{1}{2}\left( A D(\alpha) + B D(\alpha)D(-\beta) -B^* D(\alpha)D(\beta) + A^* D(\alpha) \right),
\end{align}
or, rewriting in our standard form of Eq.~(\ref{appeq:Kg}):
\begin{align}
    \mathcal{K}_g = D(\alpha)\left[ \frac{1}{2}\left( A + A ^* + B D(-\beta) - B^* D(\beta)  \right) \right].
\end{align}
We therefore see that for this protocol, $\mathcal{K}_g$ includes terms with displacement operators other than $D(\alpha)$. Using the general form for $p$, we immediately arrive at: 
\begin{align}
    p =  \frac{|A+A^*|^2 + 2|B|^2}{4} - \frac{e^{-2|\beta|^2}}{4}\left( B^2 e^{4i {\rm Im}(\beta^*\gamma)} + B^{*2} e^{-4i {\rm Im}(\beta^*\gamma)}  \right).
\end{align}
For this simple protocol, we clearly see the terms with no initial state dependence, as well as the terms that do include a dependence on initial state.

\subsection{Dependence on the initial state of the ancilla qubit}
\label{app:theory:qubit_thermal}

We also consider the effect of the ancilla qubit initially in a thermal state. At a finite temperature $T$, the density matrix of the qubit in general mixed. As the temperature increases, the qubit approaches the maximally mixed state. As it does so, it carries less information about the displacement sensed, resulting in a lower Fisher information. Defining the thermal polarization
\begin{equation}
    r = \tanh\!\left(\frac{\hbar\omega}{2k_{\mathrm B}T}\right).
\end{equation}
The initial thermal state can be written as
\begin{equation}
    \rho_T = \frac{1+r}{2}|g\rangle\langle g|
    + \frac{1-r}{2}|e\rangle\langle e|
    = r|g\rangle\langle g|+(1-r)\frac{\mathbb I}{2}.
\end{equation}
We assume that temperature affects only the initial state and that $r$ is independent of the parameter $\theta$ being estimated. Let $p(\theta)$ and $q(\theta)$ denote the probabilities of a given binary measurement outcome for ground-state and maximally mixed initialization, respectively. The thermal outcome probability is
\begin{equation}
    P_T(\theta)=r p(\theta)+(1-r)q(\theta).
\end{equation}
For a protocol that preserves the maximally mixed qubit state, a projective qubit measurement gives $q=1/2$. Under this assumption,
\begin{equation}
    F_T =  \frac{(\partial_\theta p)^2}{p(1-p)}.
\end{equation}
The Fisher information does not interpolate linearly between the two components, since their identities are unobserved. At the midpoint of the measurement fringe, $p = 1/2$,
\begin{equation}
    F_T = r^2 F_0.
\end{equation}
For $p\ll 1$, the corresponding expression is
\begin{equation}
    F_T \simeq
    \frac{4r^2p}{1-r^2+4r^2p}\,F_0.
\end{equation}
Here $F_0$ denotes the situation of zero temperature of the qubit (when it is initialized in its ground state). Therefore, our protocols (and similar to SU(1,1)) are not robust to noise in the ancilla mode which is used to read out information of the displacement sensed. However, it can be experimentally easier to cool an ancilla mode compared to the sensor, since optimizing the sensor for sensitivity and optimizing the sensor for cooling may require competing conditions. Furthermore, cooling the qubit to the ground state can be efficient when techniques such as active reset are available.  

\subsection{Realizing gates that are insensitive to the initial state of the bosonic sensing mode}
\label{app:theory:initial_state}

In this section, we show how the gates we implement are designed to be robust to the initial state of the oscillator. This is obtained through the form of the interaction Hamiltonian and the implementation of the echoed conditional displacement $\mathrm{ECD}$. Indeed, there are multiple possible implementations of the $\mathrm{ECD}$ gate, not all of which will be robust to the initial state of the oscillator. Therefore, the choice of implementation (essentially equivalent to Ref.~\cite{eickbusch2022fast}) is important.

Operationally, we first consider the situation where the initial state of the system is $\ket{\alpha, g}$ -- the oscillator in a coherent state while the qubit is in the ground state. We then seek to show that the response of the protocol is independent of $\alpha$. Via the Glauber-Sudarshan P representation -- since any density matrix can be decomposed in the basis of coherent states --  this then results in the response of the protocol independent to any initial state (or density matrix) of the oscillator, including a thermal state~\cite{carmichael2013statistical}. Since the protocol is composed of single qubit rotations, echoed conditional displacements, and a qubit measurement, we need to show that the unitary associated with each gate is robust to $\alpha$.

\begin{enumerate}
    \item \underline{\emph{Single-qubit rotation}} -- This gate only acts on the qubit subspace of the system, and is therefore inherently independent of the state of the oscillator. Experimentally, however, this is only an approximation due to the cross-Kerr $\chi$ interaction between the two modes. By operating in the low cross-Kerr regime, we minimize the effect of this interaction. To first order of approximation, the assumption breaks when the bandwidth of the qubit rotation pulse is on the order of $\chi \nth$. The latter corresponds roughly to the broadening of the qubit linewidth due to the thermal state of the oscillator. When these two parameters are of similar magnitude, the Gaussian pulse producing a qubit rotation fails to perform an unconditional rotation, resulting in entanglement between the two states. We can reduce this effect by lowering the value of $\chi$ or reducing the duration of the pulse. This effect is noticeable in experiment at the largest value of $\nth$ ($\approx 1400$) considered in this work.

    \item \underline{\emph{Qubit measurement}} -- For all the protocols demonstrated in this work, the output is a qubit measurement, via the readout resonator. The state of the qubit is inferred from dispersive readout, obtained by a cross-Kerr interaction between the qubit and the readout resonator, which is much larger than the $\chi$ between the qubit and the sensing oscillator mode. Higher-order interactions terms in the Hamiltonian involve terms describing the interaction between the oscillator and readout mode. This effect, which is enhanced with $\nth$, can compromise the readout fidelity. In this work, we notice a very slight shift in the frequency of the readout resonator at the largest values of $\nth$, which changes the distribution of ``blobs" associated with the readout. The net effect is a reduction in readout fidelity, plotted in Fig.~\ref{fig:attenation_nth}a. A possible future research direction is to explore how to reduce this effect.

    \item \underline{\emph{Echoed conditional displacement}} -- This gate is most prone to the state of the oscillator since it acts on both the oscillator and qubit modes. Furthermore, this is not a primitive gate, and is composed of several pulses on the oscillator and qubit mode. The fidelity of this gate can only be as much as the fidelity of the constituent pulses (most importantly, the qubit rotation pulse). By implementing an echo (by a qubit $\pi$ pulse) timed at the middle of the gate (and along with the weak cross-Kerr interaction regime), we optimize this gate to be robust to the initial state of the oscillator. We discuss this in detail next.
\end{enumerate}

The $\mathrm{ECD}$ gate can be broken down into three stages. First, an ``out-and-back" on the oscillator. Second, a qubit flip (echo). Third, and finally, another ``out-and-back" with opposite phase~\cite{eickbusch2022fast}. Following the convention of Ref.~\cite{prabhu2026quantum}, we consider the effect of the initial state $\ket{\alpha, g} = D(\alpha)\ket{0, g}$. We can do this by, for each gate, going into the displaced frame at $\alpha$: $\mathrm{ECD(\beta)} \to D^\dagger(\alpha) \mathrm{ECD(\beta)} D(\alpha)$. The dynamics can be effectively captured via the semi-classical trajectories describing the oscillator dynamics, conditioned on the qubit state:
\begin{subequations}
\begin{align}
    \dot{\alpha}_g &= -i \frac{\chi}{2} \alpha_g - i \varepsilon \\
    \dot{\alpha}_e &= +i \frac{\chi}{2} \alpha_e - i \varepsilon.
\end{align}
\end{subequations}
Here $\alpha_g$ denotes the average position of the oscillator state conditioned on ground state in phase space, and $\alpha_e$ similarly conditioned on the excited state. $\varepsilon$ defines a generally time-dependent drive waveform. Along with the trajectories, we also need to keep track of the phases accrued for each qubit manifold. Together, the unitary realized via one ``out-and-back" sequence can be expressed as:
\begin{align}
    |\psi(t)\rangle =  \left[ \hat{D}(\alpha_g(t)) e^{-i\tau\frac{\chi }{2}\hat{a}^{\dagger}\hat{a}}e^{-i\phi_g}\hat{D}^{\dagger}(\alpha_g(t_0)) |g\rangle \langle g| + \hat{D}(\alpha_e(t)) e^{+i\tau\frac{\chi}{2}\hat{a}^{\dagger}\hat{a}}e^{-i\phi_e}\hat{D}^{\dagger}(\alpha_e(t_0))|e\rangle \langle e| \right]  |\psi(t_0)\rangle.
\end{align}
We can solve for each of these analytically by integrating the equation of motion. We define $\varepsilon(\tau) = |\varepsilon|e^{i\phi_{\varepsilon}} f(\tau)$, where $f(\tau)$ is a real-valued temporal waveform. This produces the integral equations, where we have explicitly included the initial displacement $\alpha$, which is the same for both branches.
\begin{subequations}
    \begin{align}
        \alpha_g(t) &=  e^{-i \frac{\chi}{2} t} \left[\alpha + \delta\alpha_g(0) - i|\varepsilon|e^{i\phi_{\varepsilon}} \mathcal{I}_1(t) \right], \\
        \alpha_e(t) &= e^{+i \frac{\chi}{2} t} \left[\alpha + \delta \alpha_e(0) - i|\varepsilon|e^{i\phi_{\varepsilon}} \mathcal{I}_1^*(t) \right],
    \end{align}
\end{subequations}
where we have introduced the integral of the drive waveform as:
\begin{align}
    \mathcal{I}_1(t) = \int_{0}^{t} d\tau \, f(\tau) e^{+i \frac{\chi}{2} \tau}.
\end{align}
In this convention, the initial state positions are $\alpha_g(0) = \alpha + \delta\alpha_g(0)$ and $\alpha_e(0) = \alpha + \delta\alpha_e(0)$. This highlights an advantage of operating in the weak dispersive regime -- the equations of motion are linear. As we will see, this therefore can be canceled out via an echo. Finally, we can also analytically solve for the drive-induced phase~\cite{prabhu2026quantum}:
\begin{align}
    \phi_g(t) &= \int_{0}^t d\tau~\left( \frac{1}{2}\varepsilon^*\alpha_g + \frac{1}{2}\varepsilon\alpha_g^* \right) \nonumber \\
&= \frac{1}{2}|\varepsilon| e^{-i \phi_{\varepsilon}}\alpha_{g}(0)  \int_{0}^{t} d\tau \ f(\tau) e^{-i \frac{\chi}{2} \tau} - \frac{i}{2}|\varepsilon|^2 \int_{0}^{t} d\tau \ f(\tau)\mathcal{I}_1(\tau)e^{-i \frac{\chi}{2} \tau}  + c.c..
\end{align}
We note that the first integral term is simply $\mathcal{I}_1^*(t)$. The second term again depends only on the drive waveform and not on initial conditions, so we can define:
\begin{align}
    \mathcal{I}_2(t) = \int_{0}^{t} d\tau \ f(\tau)\mathcal{I}_1(\tau)e^{-i \frac{\chi}{2} \tau}  = \int_{0}^{t} d\tau \int_{0}^{\tau} d\tau' \ e^{-i\frac{\chi}{2}(\tau-\tau')} f(\tau)f(\tau').
\end{align}
The accrued phase conditioned on the qubit $\ket{e}$ state can be obtained from the above by making the substitution $g\to e$, $\chi \to -\chi$. We therefore obtain analytic forms of the accrued drive-induced phases:
 \begin{subequations}
    \begin{align}
    \phi_g(t) = \frac{|\varepsilon|}{2} \left( \alpha_g(0) \mathcal{I}_1^*(t)e^{-i\phi_{\varepsilon}} + \alpha_g^*(0) \mathcal{I}_1(t)e^{+i\phi_{\varepsilon}} \right) - \frac{i}{2}|\varepsilon|^2 \left( \mathcal{I}_2(t)-\mathcal{I}_2^*(t) \right),  \\
    \phi_e(t) = \frac{|\varepsilon|}{2} \left( \alpha_e(0) \mathcal{I}_1(t)e^{-i\phi_{\varepsilon}} + \alpha_e^*(0) \mathcal{I}_1^*(t)e^{+i\phi_{\varepsilon}} \right) - \frac{i}{2}|\varepsilon|^2 \left( \mathcal{I}_2^*(t)-\mathcal{I}_2(t) \right).
\end{align}
\end{subequations}
Next, a $\pi$-pulse on the qubit has the effect of mapping $\alpha_g \to \alpha_e$ and vice versa. Then, we implement the second ``out-and-back". The final unitary will be:
\begin{align}
    {\rm ECD}(\varepsilon,\varepsilon') = e^{-i\phi_{ge}}\hat{D}(\alpha_g(t_f))\hat{D}^{\dagger}(\alpha_e(t_0))|g\rangle \langle e| + e^{-i\phi_{eg}}\hat{D}(\alpha_e(t_f)) \hat{D}^{\dagger}(\alpha_g(t_0)) |e\rangle \langle g|,
\end{align}
where $\varepsilon$ denotes the waveform in the first half, and $\varepsilon'$ in the second. $t_0$ represents the time at the start of the gate, and $t_f$ represents the time at the end of the gate. Later, we will use $t_m$, which is the time at the middle, when the echo is applied. The final positions are:
\begin{align}
    \alpha_e(t_f) &=  e^{+i \frac{\chi}{2} t} \left[ e^{-i \frac{\chi}{2} t} \left[\alpha + \delta\alpha_g(0) - i|\varepsilon|e^{i\phi_{\varepsilon}} \mathcal{I}_1(t) \right] - i|\varepsilon'|e^{i\phi_{\varepsilon'}} \mathcal{I}_1'(t) \right] \\ \nonumber
    &= \alpha + \delta\alpha_g(0) - i|\varepsilon|e^{i\phi_{\varepsilon}} \mathcal{I}_1(t)  - ie^{+i \frac{\chi}{2} t}|\varepsilon'|e^{i\phi_{\varepsilon'}} \mathcal{I}_1'(t),
\end{align}
where
\begin{align}
    \mathcal{I}_1'(t) = \int_{0}^{t} d\tau \, f(\tau)' e^{+i \frac{\chi}{2} \tau},
\end{align}
denotes the waveform for the second pulse. Importantly, note how the final position $\alpha_e(t_f)$ has the offset $\alpha$. A similar derivation for $\alpha_g(t_f)$ will reveal the same offset $\alpha$, which is an overall displacement which is removed when we go back to the lab frame. Therefore, there is no dependence on $\alpha$. This property exclusively arises from the echo -- that is -- the duration of the stages before and after the $\pi$ pulse are equivalent. Next we need to also make sure there is no dependence in the phases. Let us first consider $\phi_{eg}$, which includes the phase contribution from $\phi_g$ from the first stage, and $\phi_e$ from the second stage:
\begin{align}
    \phi_{eg} &= \frac{|\varepsilon|}{2} \left( \alpha_g(0) \mathcal{I}_1^*(t_m)e^{-i\phi_{\varepsilon}} + \alpha_g^*(0) \mathcal{I}_1(t_m)e^{+i\phi_{\varepsilon}} \right) - \frac{i}{2}|\varepsilon|^2 \left( \mathcal{I}_2(t_m)-\mathcal{I}_2^*(t_m) \right) \\ \nonumber
    &+\frac{|\varepsilon'|}{2} \left( \alpha_e(t_m) \mathcal{I}_1'(t_f)e^{-i\phi_{\varepsilon'}} + \alpha_e^*(t_m) \mathcal{I}_1'^*(t_f)e^{+i\phi_{\varepsilon'}} \right) - \frac{i}{2}|\varepsilon'|^2 \left( \mathcal{I}_2'^*(t_f)-\mathcal{I}_2'(t_f) \right).
\end{align}
We can make progress by considering the difference in the phases when $\alpha$ is present versus not:
\begin{align}
    \phi_{eg}(\alpha) &= \phi_{eg}(0) + \frac{|\varepsilon|}{2} \left( \alpha \mathcal{I}_1^*(t_m)e^{-i\phi_{\varepsilon}} + \alpha \mathcal{I}_1(t_m)e^{+i\phi_{\varepsilon}} \right) + \frac{|\varepsilon'|}{2} \left(\alpha \mathcal{I}_1'(t_f)e^{-i\phi_{\varepsilon'}} + \alpha \mathcal{I}_1'^*(t_f)e^{+i\phi_{\varepsilon'}} \right).
\end{align}
By considering $\phi_{eg}(\alpha)$, we can eliminate the dependence on $\alpha$ by setting:
\begin{equation}
    |\varepsilon| \mathcal{I}_1(t_m)e^{-i\phi_{\varepsilon}} + |\varepsilon'| \mathcal{I}_1'(t_f)e^{-i\phi_{\varepsilon'}} = 0,
\end{equation}
which we achieve by setting the second ``out-and-back" to be the ``opposite" of the first. Hence $|\varepsilon| = |\varepsilon'|$, $\mathcal{I}_1(t_m) = \mathcal{I}_1'(t_f)$, but $\phi_{\varepsilon} = \phi_{\varepsilon'} + \pi$. Together, this results in an overall offset $\alpha$ not affecting the state of the system. In summary this is achieved by:
\begin{enumerate}
    \item Implementing an echo on the qubit at the middle of the protocol.

    \item Implementing the same displacement waveforms before and after the echo, except for an overall phase flip.
\end{enumerate}
In this derivation, we have made several approximations which fail in experiment for large enough $\nth$ (which produce large enough values of $\alpha$). This primarily arises from a degradation in the fidelity of the qubit rotation (as described earlier). Furthermore, higher-order interaction terms introduce non-linear terms in the dynamics of the semiclassical equations, which introduces dependence on $\alpha$. The effect of these higher-order terms can potentially be suppressed by further echo sequences. Finally, we also note that a similar derivation can be obtained when the initial state of the qubit is $\ket{e}$. Therefore, the action of the protocol (under this specific implementation), is independent of the offset in the state of the cavity for any initial state.

\subsection{Role of decoherence during the protocol}
\label{app:theory:decoherence}

We derive how, in the high-temperature limit ($\nth \gg 1$), the Lindblad master equation of the system can be approximated as a random-displacement channel on the oscillator mode. We first consider the setup of an oscillator coupled to a thermal bath. The master equation describing the evolution of the density matrix of the oscillator $\rho$ can be grouped according to whether the terms are proportional to $\nth$ or not~\cite{carmichael2013statistical}:
\begin{align}
    \dot{\rho} = -i\omega_0[a^\dagger a,\rho] +\frac{\kappa}{2}
    \left([a,\rho a^\dagger] + [a\rho,a^\dagger]\right) +\frac{\kappa \nth}{2}
    \left([a^\dagger,\rho a] + [a^\dagger\rho,a] \right).
\end{align}
We now make the approximation that the duration of the evolution $T$ is much shorter than the timescale of the bare coherence time of the oscillator $\kappa T \ll 1$. Here $\kappa$ is the linewidth of the oscillator, which is inversely proportional to the coherence time. However, we assume the regime $\kappa T \nth \sim \mathcal{O}(1)$, that is, the duration is long enough for thermal effects to be significant. This describes the setup of the experiment. It is simplest to solve this equation in the Glauber–Sudarshan P representation of the density matrix, where it is expanded as a diagonal sum over coherent states,
\begin{equation}
    \hat{\rho} = \int d^2\alpha\ P(\alpha) \ket{\alpha}\!\bra{\alpha}.
\end{equation}
Although the coherent-state basis is over-complete, it allows the master equation to be expressed in terms of a partial differential equation for $P(\alpha)$,
\begin{equation}
    \frac{\partial P}{\partial t}
    =
    \left[
    \left(\frac{\kappa}{2}+i\omega_0\right)
    \frac{\partial}{\partial\alpha}\alpha
    +
    \left(\frac{\kappa}{2}-i\omega_0\right)
    \frac{\partial}{\partial\alpha^*}\alpha^*
    +
    \kappa \nth
    \frac{\partial^2}
    {\partial\alpha\,\partial\alpha^*}
    \right] P.
\end{equation}
This is a Fokker-Planck equation, which has an associated stochastic differential equation for the dynamics of individual trajectories which are described by the probability distribution $P(\alpha)$. We now drop terms not proportional to $\nth$ as part of our approximation. Introducing position and momentum basis $\alpha=x+ip$, the equation becomes
\begin{equation}
    \frac{\partial P}{\partial t}
    =
    D
    \left(
    \frac{\partial^2}{\partial x^2}
    +
    \frac{\partial^2}{\partial p^2}
    \right)
    P,
\end{equation}
where $D= \kappa \nth / 4$. The resulting equation is simply the two-dimensional heat equation, with $D$ denoting the diffusion coefficient. Importantly, we can solve for the Green's function $G(x,p,t;x',p',t')$ for this equation, which provides the solution for the evolution for an arbitrary initial state.
\begin{equation}
    L G(x,p,t;x',p',t') = \delta(x-x') \delta(p-p') \delta(t-t'),
\end{equation}
where $L = \partial_t - D \left( \partial_x^2+\partial_p^2 \right)$. Using separation of variables: $G = X(x,t;x') P(p,t;p')$, one obtains
\begin{equation}
    G(x,p,t;x',p',t')
    =
    \frac{\Theta(t-t')}
    {4\pi D(t-t')}
    \exp
    \left[
    -\frac{(x-x')^2+(p-p')^2}
    {4D(t-t')}
    \right].
\end{equation}
The solution for arbitrary initial conditions is therefore
\begin{equation}
    P(x,p,t)
    =
    \iint
    dx'\,dp'\,
    G(x,p,t;x',p',0)
    P(x',p',0).
\end{equation}
Thus the dynamics correspond to a diffusion process, where $\nth$ determines the rate of diffusion. We use this to find the solution of the density matrix, showing the connection to a random displacement channel.
\begin{align}
    \rho(t) &= \int d^2\alpha P(\alpha,t) \ket{\alpha}\bra{\alpha} \nonumber\\
    &= \int d^2\alpha \ket{\alpha}\bra{\alpha}  \int d^2\beta \frac{1}{4 \pi D t} e^{\frac{-|\alpha - \beta|^2}{4 D t}} P(\beta, 0),
\end{align}
where $\gamma=\alpha-\beta$, and note $\ket{\alpha}\bra{\alpha} = \ket{\gamma + \beta}\bra{\gamma + \beta} = D(\gamma) \ket{\beta}\bra{\beta} D^\dagger(\gamma)$. We can simplify:
\begin{align}
    \rho(t) &= \frac{1}{4 \pi D t}\int d^2\gamma e^{\frac{-|\gamma|^2}{4 D t}} D(\gamma) \int d^2\beta P(\beta, 0) \ket{\beta}\bra{\beta} D^\dagger(\gamma) \nonumber\\
    &= \frac{1}{4 \pi D t}\int d^2\gamma e^{\frac{-|\gamma|^2}{4 D t}} D(\gamma) \rho(0) D^\dagger(\gamma),
\end{align}
which is indeed a displacement channel. Writing $\gamma = \gamma_x + i\gamma_p$, both components can be associated with independent Gaussian random variables:
\begin{equation}
    \gamma_x,\,\gamma_p \sim \mathcal{N}(0,\sigma^2),
\end{equation}
with variance $\sigma^2 = \kappa \nth t / 2$. Therefore the evolved density matrix is simply a statistical
mixture of randomly displaced copies of the initial state. We can reproduce this evolution by averaging over stochastic trajectories. The reason that we are able to derive the solution for a general initial state is that we linearized the differential equation for the $P$ distribution by discarding the ``quantum'' terms that are not proportional to $\nth$.

Finally, this framework can be naturally extended to our system which includes a qubit, since the displacement channel only acts on the oscillator mode. We can simulate this effect by using Trotterized evolution where at each timestep a small random displacement is applied. Due to the cross-Kerr interaction, the trajectories of the oscillator conditioned on the qubit state will slowly start deviating from one another, resulting in entanglement between the two sub-systems. This is how the qubit effectively ``dephases" under the thermal noise. However, since we operate in the weak dispersive regime, this effect is suppressed. The dominant effect occurs during the echoed conditional displacements, where the oscillator experiences large displacements during the ``out-and-back" phase. As discussed in the previous section, the echo in the middle of the protocol mitigates this effect.

\subsection{Exact solution of linear stochastic Schr\"odinger equation during the ECD gate}

In this subsection, we describe the dynamics of the state of the system during the echoed conditional displacement gate when there is no drive on the qubit mode. The master equation for the system is given by:
\begin{align}
    \dot{\hat{\rho}} = -i[H,\hat{\rho}] + \kappa (\nth+1)\mathcal{D}[\hat{a}]\hat{\rho} + \kappa\nth \mathcal{D}[\hat{a}^{\dagger}]\hat{\rho},
    \label{eq:me}
\end{align}
where we have set $\hbar=1$ for convenience, and the system Hamiltonian is composed of two Hamiltonian terms:
\begin{align}
    \hat{H} = \hat{H}_{\varepsilon} + \hat{H}_{\rm int},
\end{align}
where $\hat{H}_{\varepsilon} = \varepsilon(t) \hat{a} + \varepsilon^*(t)\hat{a}^{\dagger}$, and the qubit-cavity interaction Hamiltonian takes the form $\hat{H}_{\rm int} = -\frac{\chi}{2} \hat{a}^{\dagger}\hat{a}\hat{\sigma}_z$. We have written the master equation in the rotating frame of the cavity drive, and in the interaction picture of the qubit. It is straightforward to verify that the above master equation can be unraveled as a linear stochastic Schr\"odinger equation that takes the form:
\begin{align}
    d\ket{\bar{\psi}} = \left[ i\frac{\chi}{2}\hat{a}^{\dagger}\hat{a}\hat{\sigma}_z  -i(\varepsilon^*(t)\hat{a} + \varepsilon(t)\hat{a}^{\dagger})  - \frac{\kappa}{2}(\nth+1)\hat{a}^{\dagger}\hat{a} - \frac{\kappa}{2}\nth\hat{a}\hat{a}^{\dagger} \right]\ket{\bar{\psi}}dt + \left[ \sqrt{\kappa}\hat{a}~d\xi + \sqrt{\kappa}\left(\hat{a}~d\eta^* - \hat{a}^{\dagger}d\eta \right)  \right]\ket{\bar{\psi}}.
    \label{eq:sse}
\end{align}
For a fixed initial state in the bosonic mode-qubit Hilbert space:
\begin{align}
    \ket{\bar{\psi}(0)} = \ket{\alpha_{\sigma}}\ket{\sigma},
\end{align}
where $\sigma \in \{g,e\}$, we propose an exact solution for Eq.~(\ref{eq:sse}):
\begin{align}
    \ket{\bar{\psi}(t)} = e^{N_{\sigma}(t)}\ket{\alpha_{\sigma}(t)}\ket{\sigma},
    \label{eq:ssesol}
\end{align}
where we have:
\begin{align}
    \alpha_{\sigma}(t) = \alpha_{\sigma}(0) e^{-(-i\chi \sigma/2 + \kappa/2)t} - i\int_0^t d\tau~\varepsilon(\tau)e^{-(-i\chi \sigma/2 + \kappa/2)(t-\tau)} - \sqrt{\kappa}\int_0^t ~d\eta(\tau)e^{-(-i\chi \sigma/2 + \kappa/2)(t-\tau)}.
\end{align}
Here $\sigma \in \{+1,-1\}$ corresponding to $\{g,e\}$ respectively. The prefactor is defined by the exponent:
\begin{align}
    N_{\sigma}(t) &= \sqrt{\kappa}\int_0^t d\xi(\tau)\alpha_{\sigma}(\tau) - \frac{\kappa}{2}\int_0^t d\tau~\left( \alpha_{\sigma}^2(\tau) + |\alpha_{\sigma}(\tau)|^2 \right)  \nonumber \\
    & ~~- \frac{i}{2} \int_0^t d\tau~\left[ \varepsilon^*(\tau)\alpha_{\sigma}(\tau) + \varepsilon(\tau)\alpha^*_{\sigma}(\tau) \right] -\frac{\sqrt{\kappa}}{2} \int_0^t \left[ d\eta(\tau)\alpha^*_{\sigma}(\tau) - d\eta^*(\tau)\alpha_{\sigma}(\tau) \right].
\end{align}
Note that the terms on the first line can be real or complex-valued and therefore describe both accrued phases but also changes in normalization of the quantum trajectory. The terms on the second line, on the other hand, are purely imaginary by construction and therefore will not change the norm of the quantum state.  The key observations from this solution are as follows:
\begin{enumerate}
    \item When initialized in a coherent state, the cavity state remains a coherent state under the evolution, even in the presence of coupling to a thermal bath.

    \item Coupling to the finite temperature bath means the coherent state amplitude $\alpha_{\sigma}(t)$ undergoes stochastic evolution due to incident fluctuations from the bath.

    \item The fluctuations lead to a wandering phase (the final term in $N_{\sigma}(t)$). Both these stochastic contributions lead to decoherence under ensemble averaging over multiple noise trajectories.
\end{enumerate}

\clearpage
\section{Experimental details of the single ancilla qubit displacement sensing protocol}
\label{app:experimental_protocol}

\subsection{Single-quadrature displacement estimation}
\label{app:experimental_protocol:single_quadrature}

\begin{figure}[h!]
    \centering
    \includegraphics[width=\textwidth]{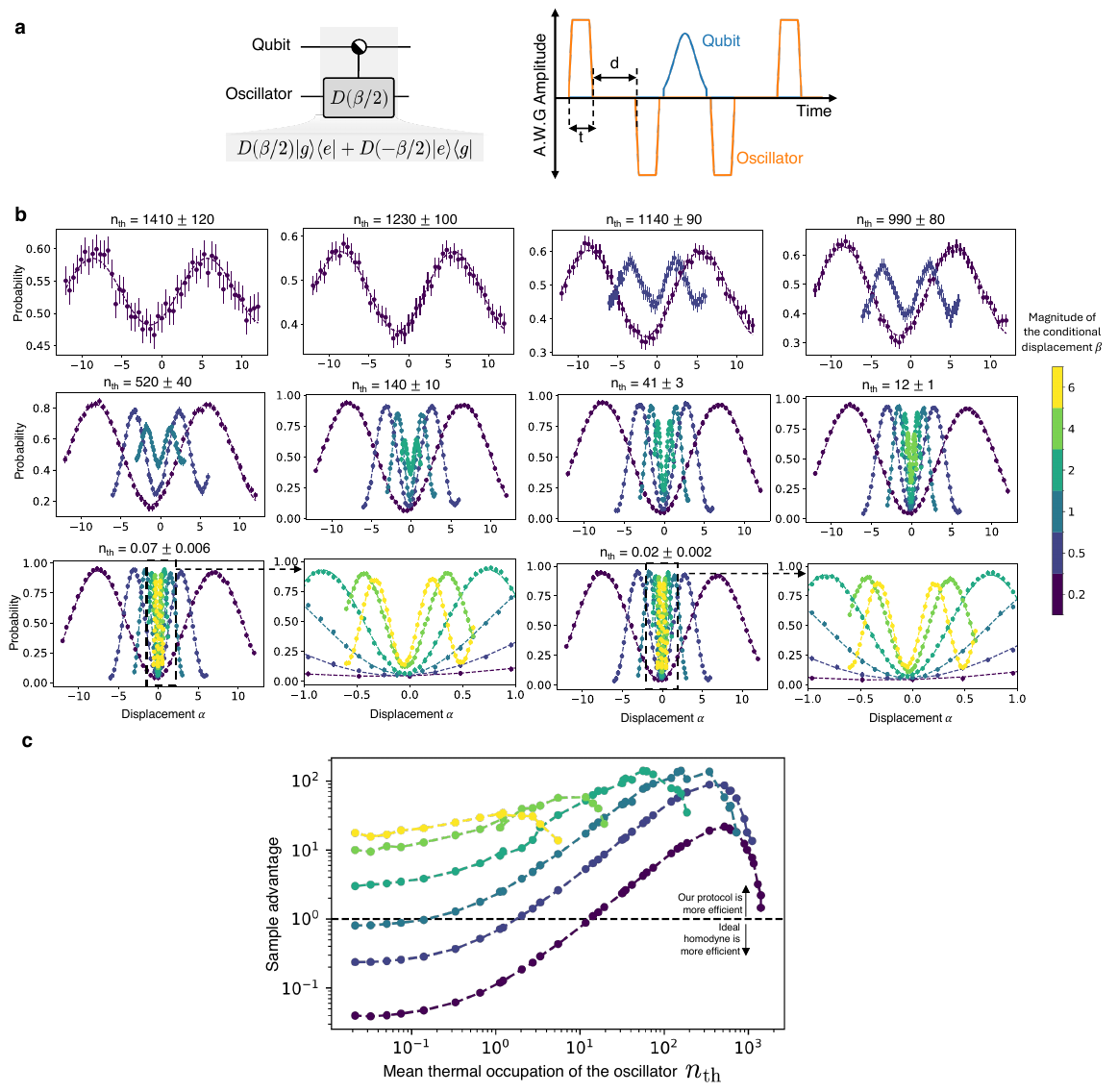}
    \caption{\textbf{Experimental results for single-quadrature displacement sensing.} \textbf{a.} The main component of the cat-state sensing protocol is the $\mathrm{ECD}(\beta)$ gate. \textbf{b.} Plots of the qubit excitation probability as a function of the sensed displacement $\alpha$, for different values of $\nth$, for a range of cat-sizes $\beta$. The Fisher information is estimated from the parameters of the best-fit sinusoidal function. \textbf{c.} Estimated sample advantage, which is defined as ratio of the samples required by a theoretic-ideal homodyne detection protocol compared to our experiment to achieve the same precision in the estimate of the displacement. When this value $>1$, our experiment obtains a larger sensitivity.}
    \label{fig:cat_appendix}
\end{figure}

The experimental sequence involves constructing and measuring in the basis of entangled cat-qubit states. This involves a single qubit rotation, followed by $\mathrm{ECD}(\beta)$ to construct $U$. After sensing a displacement $D(i\alpha_p)$, we implement $U^\dagger$ and measure the qubit. We first discuss the protocol and then the experimental results. Fig.~\ref{fig:cat_appendix}a presents the pulse-sequence to realize the $\mathrm{ECD}(\beta)$ gate. We realize this using the ``out-and-back" protocol introduced in Ref.~\cite{eickbusch2022fast}. To push the robustness of the experiment to the highest values of $\nth$ as possible, we optimize the pulses of the protocol to generate large $\beta$ in as short of a time as possible. We therefore choose a square-shaped pulse, and optimize the timescales $t$ and $d$ for a particular $\beta$. We list the values in Table~\ref{table:ecd_parameters}. The qubit rotations are calibrated for a pulse duration of $50\rm ns$, again optimized for speed.

\begin{table}[h!]
    \centering  
    \setlength{\tabcolsep}{8pt}            % horizontal cell padding (default ≈ 6pt)
    \renewcommand{\arraystretch}{1.2}      % vertical padding (default 1.0)

    \begin{tabular}{|c|c|c|c|c|c|c|}
    \hline
    Parameter & $\beta = 0.2$ & $\beta = 0.5$ & $\beta = 1$ & $\beta = 2$ & $\beta = 4$ & $\beta = 6$ \\  
    \hline\hline % ← double line between header and content

    $t$ (ns) & $50$ & $80$ & $110$ & $110$ & $110$& $110$\\ 
    \hline

    $d$ (ns) & $10$ & $10$ & $10$ & $120$ & $360$& $610$\\ 
    \hline
    
    \end{tabular}
    
    \caption{\textbf{Parameters of the pulses used to realize $\mathrm{ECD}(\beta)$ for different values of $\beta$.}}
    \label{table:ecd_parameters}
\end{table}

To obtain an estimate of $\beta$ the parameters are generating, we perform the sensing experiment itself at $\nth = 0$. From the periodicity of the oscillation of the qubit excitation probability as a function of the sensed displacement, the size of the corresponding cat required to produce that response can be obtained. This further requires the calibration of the displacement produced on the oscillator mode. We calibrate this, for the sensing pulse waveform (of duration $50 \rm ns$ using the technique introduced in Ref.~\cite{prabhu2026quantum}. The values of $t$ and $d$ are fine-tuned until the estimate of $\beta$ is within the listed value to within the next significant digit. We then sweep the sensed displacement, collecting $2^9$ shots at each point. We choose a specific range for each value of $\beta$, such that we measure at least one period of oscillation. For larger $\beta$ values, this corresponds to a smaller displacement interval to accurately resolve the fringes. We then repeat this sweep over $\nth$, obtained by sweeping the values of the attenuation set on the programmable attenuator.

Fig,~\ref{fig:cat_appendix}b plots the results of this sweep. The plots are ordered in descending $\nth$ going from left to right and top to bottom. Across the range of $\nth$, a sinusoidal fit captures the response of the protocol. For the largest values of $\nth$, we only plot the responses for cat sizes which produce a meaningful response beyond the error of the experiment. These correspond to the smallest cat sizes, which are more robust to decoherence in the system. Furthermore, we notice the frequency associated with the response remains mostly independent of $\nth$, with the contrast reducing. This suggests that the protocol is indeed able to produce the same cat size independent of $\nth$, but the fidelity is compromised (for instance, due to decoherence during the protocol).

We characterize the sensitivity of this protocol by the Fisher information. We fit the measured qubit excitation probability $P_e$ to $P_e = A_0 + A_1 \cos (f\alpha_p + \delta)$, where $\alpha_p$ is the displacement sensed and the rest are free parameters which are optimized for the best-fit. The Fisher information is:
\begin{align}
    \mathcal{F}(\alpha_p) &= \frac{(\partial_{\alpha_p} P_e)^2}{P_e(1-P_e)}
    = \frac{A_1^2f^2 \sin^2{(f\alpha_p + \delta)}}{(A_0 + A_1 \cos{(f\alpha_p + \delta)})(1 - A_0 - A_1 \cos{(f\alpha_p + \delta}))}.
\end{align}
When $A_0 = 0.5$, the above expression can be simplified to obtain $\mathcal{F} = 4 A_1^2f^2$. While this approximation is reasonably accurate for our experimental data, we numerically sweep the value of $\delta$ in the above expression to obtain the maximum Fisher information. Physically, this corresponds to operating at the most sensitive point of the response curve. In the ideal limit, the fisher information is $\mathcal{F} = 4\beta^2$, where the number of photons in the probe-state (determined at $\nth = 0$) is $n = \beta^2/4$. Equivalently, $\mathcal{F} = 16n$ (compare this with SU(1,1) interferometry, where the Fisher information is $4n$).

The results are plotted in Fig.~\ref{fig:main2}d. In Fig.~\ref{fig:cat_appendix}c, we plot the sample advantage, defined as the ratio of the number of samples required by the baseline protocol of an ideal homodyne detection on a thermal displaced state to the number of samples required by our experimental protocol to achieve the same error in estimating $\alpha_p$. In the large sample regime, this is equivalent to the ratio of the Fisher information of the experimental protocol to that of the baseline. When this value is $>1$, our experiment is more sensitive. Due to the robustness of the experimental protocol, the advantage tends to increase with $\nth$, with the maximum advantage exceeding more than a factor of $100$. At high enough $\nth$, the advantage reduces, due to the reduction in the Fisher information of the experiment. However, across the range of $\nth$ plotted, there exists a cat size which obtains an advantage over the ideal baseline. Therefore, in a practical implementation, the value of $\beta$ should be optimized to obtain the maximum sensitivity possible, and (as shown) this will in general be dependent on $\nth$.

\subsection{Displacement intensity estimation}
\label{app:experimental_protocol:random_quadrature}

The discussion of single-photon detection motivates the general principle of our protocol (see Appendix~\ref{app:baseline:single_photon_detection}) -- detecting changes of the oscillator by a single photon. However, we want to do this in the basis of the initial state being thermal. A solution is to use the protocol of the previous experiment -- cat-qubit entangled states. Such states will have sensitivity to the component of the random-phase displacement orthogonal to the cat axis. By orienting the cat protocol to have a minimum in the response for weak displacements, the qubit excitation probability will be naturally proportional to the square of the component: $\alpha_p^2$. Averaged over the random direction of the displacement, this protocol will be sensitive to half of the intensity. However, under the resource of photon number in the probe state, this protocol is not optimal. Therefore, we consider a more sophisticated protocol composed of interleaved echoed conditional displacements and qubit rotations. Since there is no analytical solution for this gate set, we train the parameters variationally -- realizing a programmable quantum sensing protocol~\cite{marciniak2022optimal, kaubruegger2021quantum, kaubruegger2019variational}. We optimize the parameters using gradient descent via a simulation of the protocol, discussed in more detail in Ref.~\cite{prabhu2026quantum}. 

We now discuss the reasoning for the choice of the loss function of Eq.~\ref{eq:loss-random-quadrature}. Our goal is to realize a response akin to the SPD: the qubit excitation probability proportional to the intensity $P_e = P_\mathrm{DC} + \eta |\alpha|^2$. We want to minimize $P_\mathrm{DC}$ and maximize $\eta$. The circuit ansatz for a depth of $N$ is:
\begin{equation}
    \ket{\psi} = U^\dagger_N D(\alpha) U_N \ket{0,g}.
\end{equation}
Due to the robustness of the protocol to thermal fluctuations, we directly train on the case where $\nth = 0$, and utilize the same parameters across all thermal photon number. When there is no displacement, $\ket{\psi} = \ket{0,g}$ irrespective of the parameters of $U_N$. Therefore, ideally, the qubit remains in the ground state. This enforces $P_\mathrm{DC} = 0$. Therefore, we can design the loss function to only focus on maximizing $\eta$. Similar to the analysis of SPD, consider the Taylor expansion of the displacement for weak displacements:
\begin{equation}
    \langle \sigma_z \rangle = \bra{0,g} U^\dagger_N (I + (\alpha^* a - \alpha a^\dagger) + \frac{1}{2} (\alpha^* a - \alpha a^\dagger)^2 + \dots) U_N \sigma_z U^\dagger_N (I + (\alpha a^\dagger - \alpha^* a) + \frac{1}{2} (\alpha a^{\dagger} - \alpha^* a)^2 + \dots) U_N \ket{0,g}.
\end{equation}
As before, averaged over the random phase, only terms independent of the phase such as $|\alpha|^2$ survive. Expanding and simplifying, we find:
\begin{align}
    \langle \sigma_z \rangle = \langle \sigma_z \rangle_0 + |\alpha|^2 (&\bra{0,g} U^\dagger_N a U_N \sigma_z U^\dagger_N a^\dagger U_N \ket{0,g} + \bra{0,g} U^\dagger_N a^\dagger U_N \sigma_z U^\dagger_N a U_N \ket{0,g} \nonumber \\
    &- \bra{0,g}\sigma_z U^\dagger_N a^\dagger a U_N \ket{0,g} - \bra{0,g} U^\dagger_N a^\dagger a U_N \sigma_z\ket{0,g}  - \bra{0,g}\sigma_z\ket{0,g} ).
\end{align}
where $\langle \sigma_z \rangle_0 = \bra{0,g} \sigma_z \ket{0,g}$. With the convention that $\sigma_z\ket{g} = +\ket{g}$, the above simplifies to:
\begin{equation}
     \langle \sigma_z \rangle = 1 - |\alpha|^2(2n +  1 - \bra{0,g} U^\dagger_N a U_N \sigma_z U^\dagger_N a^\dagger U_N \ket{0,g} - \bra{0,g} U^\dagger_N a^\dagger U_N \sigma_z U^\dagger_N a U_N \ket{0,g} ).
\end{equation}
where we see that the probe state photon number $n = \bra{0,g} U^\dagger_N a^\dagger a U_N \ket{0,g}$ emerges naturally. If $|\alpha|^2 \to 0$, $\avg{\sigma_z} \to 1$ and the qubit remains in its ground state. For a nonzero received intensity, the final qubit state will deviate from the ground state with a sensitivity determined by the coefficient of $|\alpha|^2$, which is what we define as $\eta$. 

Since we essentially require the loss $\mathcal{L}$ to be the negative of $\eta$, we obtain Eq.~(\ref{eq:loss-random-quadrature}) (after some algebraic manipulation of the previous equation, and omitting the terms proportional to photon number, since they will be determined by the photon number cutoff), repeated for completeness.
\begin{equation}
    \mathcal{L} =  \bra{0,g} \left( U^\dagger_N a U_N \sigma_z U^\dagger_N a^\dagger U_N + U^\dagger_N a^{\dagger} U_N \sigma_z U^\dagger_N a U_N\right)\ket{0,g} + \lambda \mathrm{ReLU}\left(\bra{0, g} U^\dagger_N a^\dagger a U_N  \ket{0,g}- n_{\mathrm{cutoff}} \right),
\end{equation}
where $\mathrm{ReLU}(x) = \mathrm{max}(0, x)$ is the rectified linear unit. We have also included an additional (second) term, which optimizes for photon number efficiency. When the mean photon number of the probe-state $n$ exceeds the hyperparameter $n_{\mathrm{cutoff}}$, the loss significantly jumps. Therefore, the protocol optimizes for detection sensitivity given the constraint of not forming a probe state with more than a certain threshold. We train the parameters for several values of $n_{\mathrm{cutoff}}$ up to $1$ across depths $N$ up to $10$. We set $\lambda = 10$, which is significantly larger than the first term (effectively setting a hard cutoff).

\begin{figure}[h!]
    \centering
    \includegraphics[width=\textwidth]{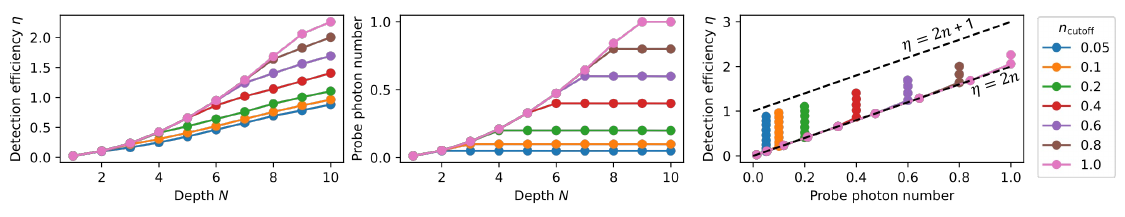}
    \caption{\textbf{Simulation results of the training protocol for different values of $n_{\mathrm{cutoff}}$.} Left: Detection sensitivity $\eta$, which increases with depth and photon number cutoff $n_{\mathrm{cutoff}}$. Middle: Probe-state photon number, which increases with depth until it reaches the maximum cutoff. Right: Data of \textbf{a.} and \textbf{b.}, but now plotted as detection sensitivity $\eta$ as a function of photon number $n$. The lower dashed line corresponds to $\eta = 2n$, which is the performance of the cat-state sensing protocol. The upper dashed line corresponds to the theoretical maximum value of $\eta = 2n + 1$.}
    \label{fig:detection_efficiency_simulation}
\end{figure}

Fig.~\ref{fig:detection_efficiency_simulation} presents the results of the simulation. As expected, the detection sensitivity increases with $n_{\mathrm{cutoff}}$. When the depth is too small to realize states which have a probe state photon number beyond $n_{\mathrm{cutoff}}$ (such that, in principle, the cutoff does not affect the loss), the optimization leads to a cat state protocol. In this regime, the detection sensitivity and photon number increases quadratically (since the size of the cat state increases linearly with depth). In the right plot of Fig.~\ref{fig:detection_efficiency_simulation}, we see that this regime has a detection sensitivity of $\eta = 2n$, for a probe state with $n$ photons. However, for depths beyond this regime, the protocol optimizes the sensitivity further, approaching the theoretical upper limit of $\eta = 2n + 1$ for the task of intensity estimation~\cite{grochowski2025optimal, gorecki2022quantum}. In this regime, the sensitivity monotonically increases with depth while the photon number remains the same.

Experimentally, the main difference between this protocol compared to the previous section on single-quadrature sensing is the choice of the waveforms. Single qubit rotations are implemented using $4\sigma$ Gaussian pulses of $100~\rm ns$. The amount of qubit rotation is controlled by tuning the amplitude of the pulse. We notice systematic phase error which we mitigate via the DRAG scheme where an additional component in the orthogonal phase of the original pulse is added~\cite{krantz2019quantum}. This additional component is proportional to the derivative of the original pulse. Experimentally, we find the optimal correction value $\beta = 0.015$ in minimizing the phase error. We use this pulse shape for all qubit rotations. The echoed conditional gate is composed of large displacements, with a qubit pi-pulse in between. We use a similar implementation to Ref.~\cite{eickbusch2022fast}. Each pulse is a flattop Gaussian pulse-shape, where the flattop region in the middle of the pulse is $70\%$ of the entire pulse duration. This is flanked by the half-profile of a Gaussian pulse, to smoothen the pulse shape. Each half-profile Gaussian pulse extends $2\sigma$ (so that an entire Gaussian pulse stitched together would be $4\sigma$). The entire pulse duration is $55~\rm ns$. We fix the amplitude of this pulse, and only set the phase as a trainable parameter. This forms the building block for the out-and-back implementation of the ECD gate. The pulses are separated by $10~\rm ns$ of idle time. To implement the Hermitian-conjugate of $U$ (i.e. $U^\dagger$), we implement the time-reversed pulse sequence, along with a $\pi$ phase flip for all pulses. This, to a high fidelity, implements $U^\dagger$. Since the protocol is optimized for high-fidelity rather than speed, the effect of decoherence is larger. Therefore, unlike the previous section, the robustness to $\nth$ is reduced, and we consider values of $\nth$ around a hundred. In the next section, we discuss the experimental results of running the protocol with the parameters obtained in simulation.

\begin{figure}[h!]
    \centering
    \includegraphics[width=\textwidth]{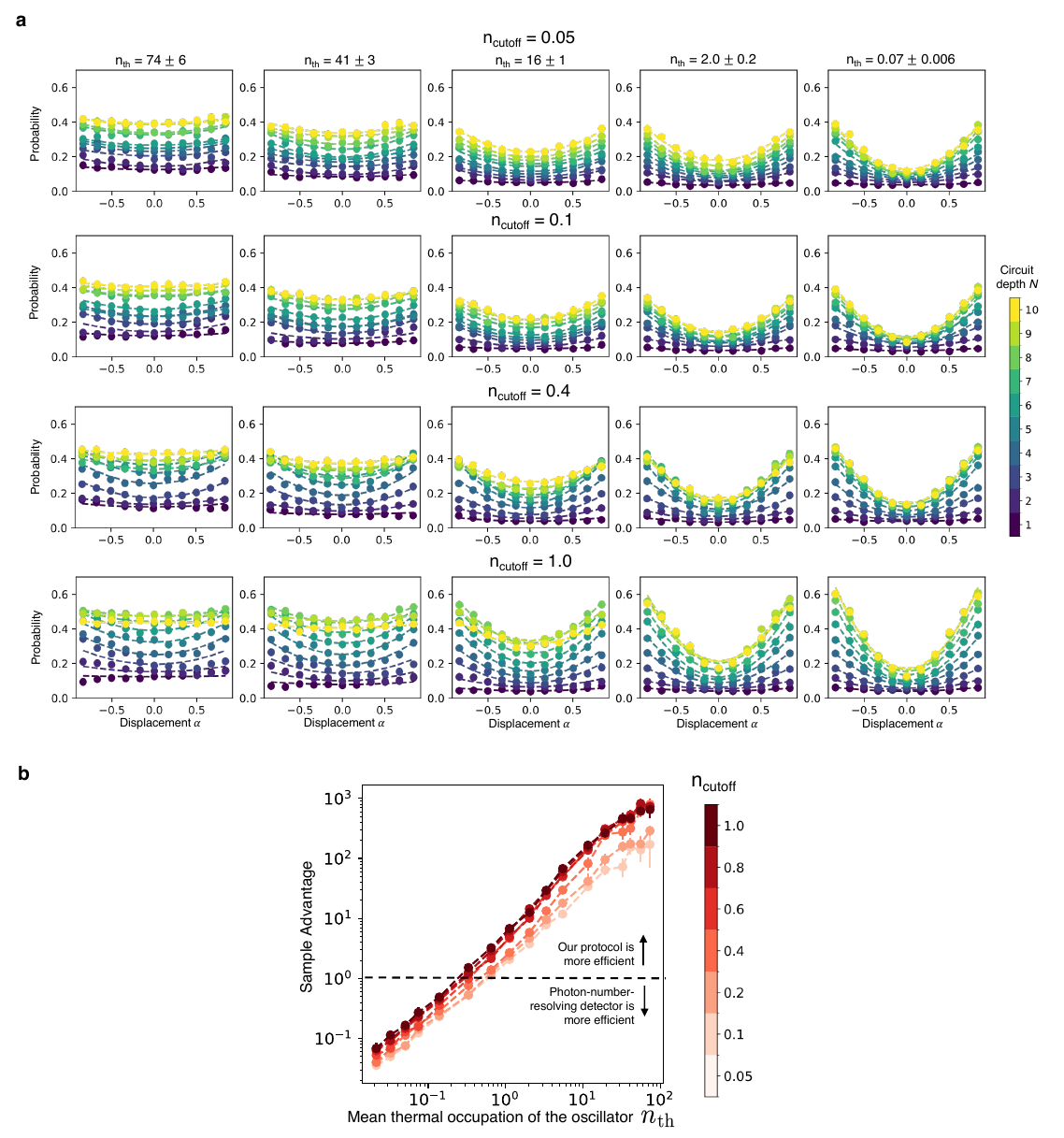}
    \caption{\textbf{Experimental results for random-quadrature displacement sensing.} \textbf{a.} Plots of the qubit excitation probability as a function of the sensed displacement $\alpha$, averaged over the displacement phase, for different values of $\nth$, for a range of protocol depths $N$. From the best-fit quadratic function, the dark-count probability and detection sensitivity can be obtained. \textbf{b.} The maximum sample advantage over the ideal photon-number-resolving detector over all depths considered, as a function of $\nth$ for different values of $n_{\mathrm{cutoff}}$. As $n_{\mathrm{cutoff}}$ increases, the sample advantage tends to increase across the range of $\nth$ considered.}
    \label{fig:fig3_appendix}
\end{figure}

In Fig.~\ref{fig:fig3_appendix} we present the experimental results of the protocol. We measure the qubit probability as a function of displacement for small displacement values near the origin. In Fig.~\ref{fig:fig3_appendix}a, we plot the probability as a function of the displacement range, averaged over phases $0$ to $\pi$ of the displacement for depths up to $10$ (a negative displacement corresponds to phase of $\pi$, therefore sweeping the phase from $0$ to $\pi$ is sufficient to consider the response over the full $2\pi$ phase range). We sweep $11$ points in amplitude and $8$ values of phase, collecting $2^8$ shots per displacement point. From this dataset, we find the best fit quadratic function matching the dataset, averaged over the phase. The best-fit parameters directly provide an estimate of the dark count and detection sensitivity $P_e = P_\mathrm{DC} + \eta |\alpha|^2$, along with the errors of the fit. We repeat this experiment over all the values of $n_{\mathrm{cutoff}}$ considered.

To benchmark our protocol against the ideal photon-number-resolving detector, we compare the ratio of the samples required by the two protocols in the large sample limit (corresponding to low error in the estimate), where can accurately approximate with the central limit theorem. The Fisher information for estimating the intensity is given by:
\begin{equation}
    \mathcal{F} = \frac{\eta^2}{P_\mathrm{DC}(1 - P_\mathrm{DC})}.
\end{equation}
Since the Fisher information scales linearly with samples, the ratio of the fisher information directly provides the ratio of the samples of two protocols to achieve the same sensitivity, which we define as the sample advantage:
\begin{equation}
    \frac{N_{\rm PNR}}{N_{\rm cQED}} = \frac{\mathcal{F_{\rm cQED}}}{\mathcal{F_{\rm PNR}}},
\end{equation}
where $\rm cQED$ denotes our protocol (while the ideal photon-number-resolving detector baseline we consider in labeled $\rm PNR$). In Fig.~\ref{fig:fig3_appendix}b, we plot this ratio as a function of $\nth$, maximized over the the depth $N$ of the protocol, for different values of $n_{\mathrm{cutoff}}$. For small values of $\nth$, this ratio is below $1$ -- the ideal single photon detector achieves a better performance. However, as $\nth$ increases, the sample advantage increases. It crosses approximately around $\nth \approx 1$, after which our protocol is more efficient than the baseline. Furthermore, the advantage consistently improves with increasing $n_{\mathrm{cutoff}}$. At $\nth = 100$, the advantage crosses $500$ for the upper range of $n_{\mathrm{cutoff}}$.

\subsection{Single-shot displacement classification}
\label{app:experimental_protocol:single_shot}

The experiment protocol closely follows that implemented in Appendix~\ref{app:experimental_protocol:random_quadrature}. We obtain the performance of the experiment as a function of the depth $N$ across different values of $\nth$. We train the parameters of the protocol using the same digital simulation as discussed in Appendix~\ref{app:experimental_protocol:random_quadrature}, where we simulate the protocol with the initial state of the oscillator in the vacuum state and do not take into account decoherence during the protocol. The primary difference of this experiment with the experiment for random-quadrature displacement sensing is the choice of the loss function. Here, the loss function is the difference between the qubit excitation probability, averaged over the two classes: $\mathcal{L} = \left( \sum_{A} p_A - \sum_{B} p_B \right)/D$. $p_A$ and $p_B$ are the qubit excitation probabilities for a displacement of class A and B respectively, and $D$ is the (equal) size of the dataset of each class. Minimizing the loss drives $p_A$ towards zero and $p_B$ towards one. This provides the basis of our prediction -- if we measure the qubit in the excited state at the end of the protocol, we predict the displacement to have originated from class B. Consequently, if we measure the qubit in the ground state at the end of the protocol, we predict class A. Similar to the previous section, we minimize the loss and update the parameters via automatic differentiation. For additional details of the training protocol, see Ref.~\cite{prabhu2026quantum}. We now discuss the results of the experiment for the threshold task introduced in Fig.~\ref{fig:main4} and others.

\begin{figure}[h!]
    \centering
    \includegraphics[width=\textwidth]{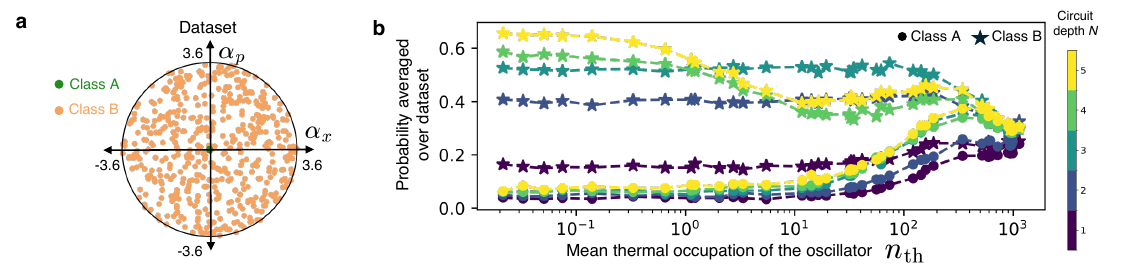}
    \caption{\textbf{Experimental results for single-shot classification of threshold function} \textbf{a.} Dataset of the task. Class A corresponds to the situation of displacements less than $\epsilon = 0.1$, while Class B consists of displacements with equal probability to take on any value with a magnitude between $\epsilon$ and $\alpha_{\rm max} = 3.6$. \textbf{b.} Experimental qubit excitation probability averaged over the entire dataset, for the two classes as a function of $\nth$ for different depths. The classification accuracy is proportional to the difference in the probabilities. The probabilities are roughly independent for $\nth < 10$, highlighting the robustness of the protocol.}
    \label{fig:fig4_appendix_zero}
\end{figure}

In Fig.~\ref{fig:fig4_appendix_zero}, we present additional experimental results for the task of threshold detection presented in Fig.~\ref{fig:main4}. The dataset used to train the protocol is plotted in Fig.~\ref{fig:fig4_appendix_zero}a. The task is similar to that in the previous section, since a detector which is designed to estimate the intensity of a weak-displacement would be effective in predicting whether the sensor has been displaced. However, the key difference is that in this task, the range of displacement (for class B) is large, and doesn't fall within the approximation of the weak-displacement assumption of the previous task. Therefore, the optimal parameters for this task are in general different from that for the task of weak-signal intensity estimation. In Fig.~\ref{fig:fig4_appendix_zero}b, we plot the qubit excitation probability averaged of over the dataset of each class. As the depth increases, the protocol is more effective in separating the probabilities of the two classes, pushing the value for class A towards $0$ and class B towards $1$ (resulting in increasing classification accuracy). However, as $\nth$ increases, the two separation between the probabilities reduce. As expected, the larger depth protocols are more susceptible to thermal noise, owing to their longer experimental protocol duration.

\begin{figure}[h!]
    \centering
    \includegraphics[width=\textwidth]{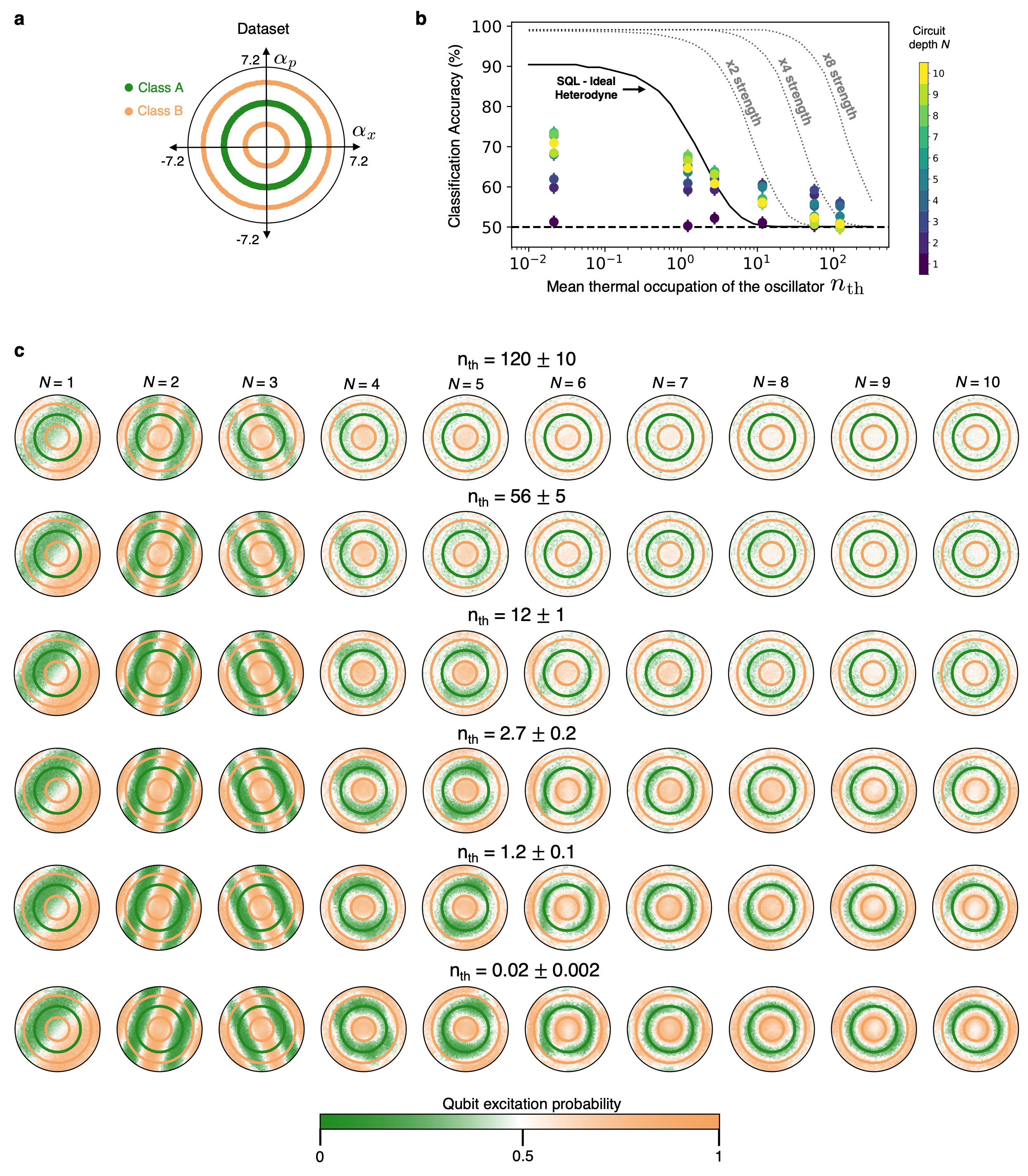}
    \caption{\textbf{Distinguishing displacements originating from rings of different radii.} \textbf{a.} Dataset of the task. \textbf{b.} Experimental classification accuracy as a function of $\nth$, for different values of the circuit depth $N$ of the quantum computational displacement sensing protocol. Lines present the expected accuracy of ideal heterodyne detection for the same task, and one sensing a stronger displacement $D(s\alpha)$, for values of $s=2,4,8$. \textbf{c.} Experimental qubit excitation probability as a function of the sensed displacement, for different depths and values of $\nth$. As $\nth$ increases, the contrast reduces. Larger depths are more susceptible to the decoherence from thermal noise.}
    \label{fig:fig4_appendix_circles2}
\end{figure}

\begin{figure}[h!]
    \centering
    \includegraphics[width=\textwidth]{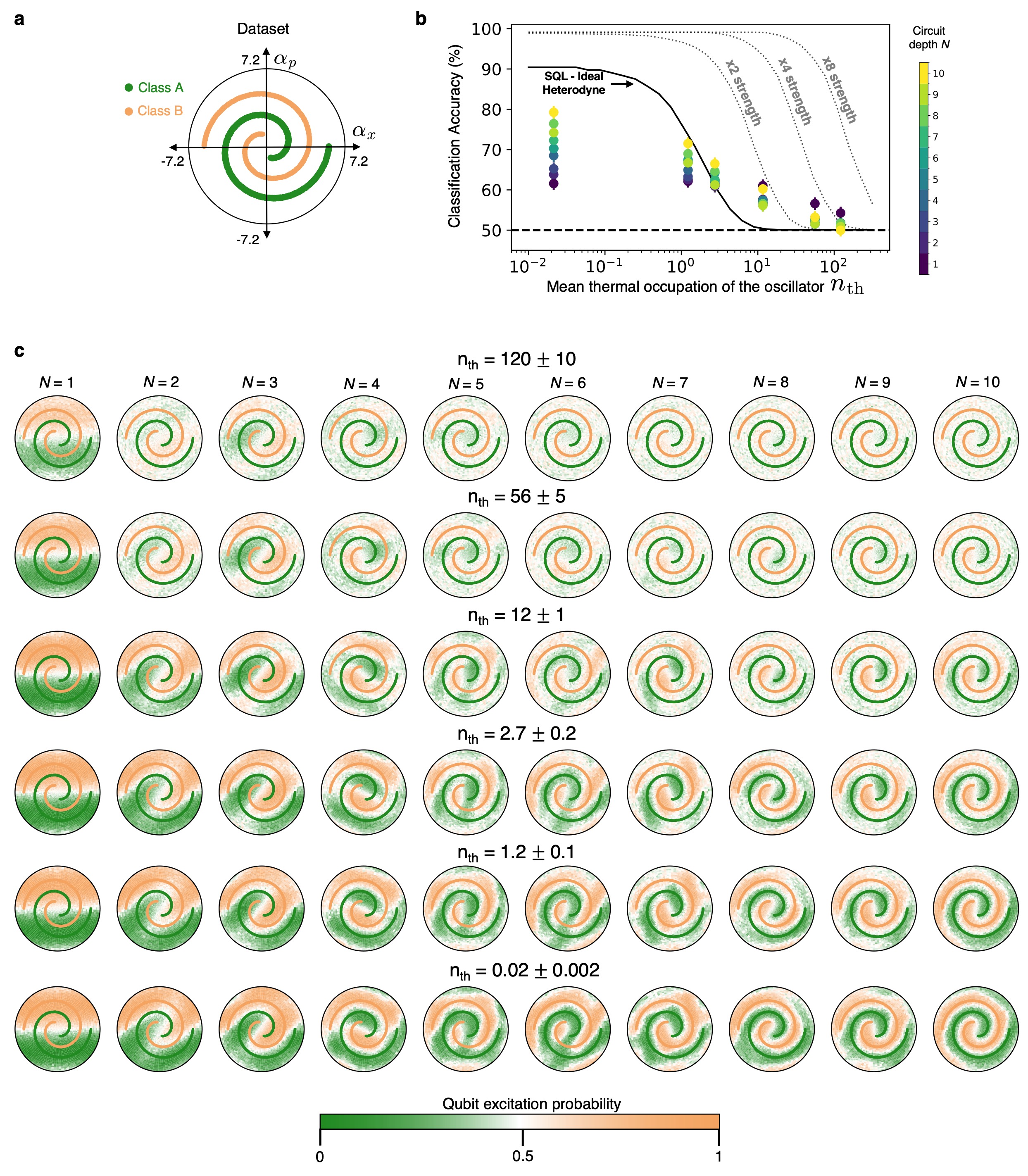}
    \caption{\textbf{Distinguishing displacements originating from different arms of a spiral distribution.} \textbf{a.} Dataset of the task. \textbf{b.} Experimental classification accuracy as a function of $\nth$, for different values of the circuit depth $N$ of the quantum computational displacement sensing protocol. Lines present the expected accuracy of ideal heterodyne detection for the same task, and one sensing a stronger displacement $D(s\alpha)$, for values of $s=2,4,8$. \textbf{c.} Experimental qubit excitation probability as a function of the sensed displacement, for different depths and values of $\nth$. As $\nth$ increases, the contrast reduces. Larger depths are more susceptible to the decoherence from thermal noise.}
    \label{fig:fig4_appendix_spirals2}
\end{figure}

In Figs.~\ref{fig:fig4_appendix_circles2} and~\ref{fig:fig4_appendix_spirals2}, we consider additional tasks with more complicated decision boundaries. In Figs.~\ref{fig:fig4_appendix_circles2}a and~\ref{fig:fig4_appendix_spirals2}a, we plot the corresponding datasets. In Figs.~\ref{fig:fig4_appendix_circles2}b and~\ref{fig:fig4_appendix_spirals2}b, we plot the performance of the protocol, along with the conventional baseline for the corresponding tasks. The sensing advantage is lower than for the threshold task of Fig.~\ref{fig:fig4_appendix_zero} -- the advantage is task-dependent. However, we see the same qualitative trend of our protocol retaining robustness to moderate values of $\nth$, while the performance of the baseline protocols falling drastically with $\nth$ (the exact range of $\nth$ where this drop sharply depends on the dataset and the value of the signal strength $s$). We experimentally measure the qubit excitation probability as a function of the sensed displacement. This is plotted in Figs.~\ref{fig:fig4_appendix_circles2}c and~\ref{fig:fig4_appendix_spirals2}c for the two tasks, which use the same scale as the respective datasets. Overlaid are the datasets. As the depth increases, the protocol has more parameters which can be optimized, allowing it to better approximate the dataset. However, this comes at the cost of increased sensitivity to $\nth$. Visually, this results in the larger depth protocols being ``washed" out at smaller values of $\nth$, as the qubit excitation probabilities tend to the same value. Therefore, the best performing depth generally reduces with $\nth$.

\end{document}